\documentclass[12pt]{article}

\usepackage[utf8]{inputenc}
\usepackage{lmodern,indentfirst}
\usepackage{geometry}
\usepackage{xcolor}
\usepackage{float,placeins}
\usepackage{amsmath,amsthm,amssymb}
\usepackage{graphicx,booktabs,needspace}
\graphicspath{{Figures/}{Results/}}
\usepackage[authoryear]{natbib}

\usepackage{caption}
\usepackage{setspace,url,fullpage}
\usepackage[multiple]{footmisc}

\newtheorem{theorem}{Theorem}[section]

\newtheorem{corollary}[theorem]{Corollary}
\newtheorem{proposition}[theorem]{Proposition}
\newtheorem{definition}[theorem]{Definition}
\newtheorem{lemma}[theorem]{Lemma}

\usepackage[hypertexnames=false,colorlinks=true,linkcolor=blue,filecolor=blue,citecolor=blue,urlcolor=blue]{hyperref}
\usepackage{mathtools,tabularx,multirow,tikz}
\usetikzlibrary{arrows.meta,patterns,calc,positioning}
\usepackage{enumitem}
\DeclareUnicodeCharacter{FF0C}{,}
\numberwithin{equation}{section}
\newcommand{\E}{\mathbb E}
\newcommand{\ind}{\mathbf 1}

\newcommand{\dd}{\,\mathrm d}
\newcommand{\Pp}{\mathbb P}
\newcommand{\Id}{\mathrm{Id}}
\ifdefined\pdfglyphtounicode
  \InputIfFileExists{glyphtounicode-cmex.tex}{}{}
  \begingroup
  \def\bbmap#1{%
    \pdfglyphtounicode{tfm:msbm#1/P}{2119}%
    \pdfglyphtounicode{tfm:msbm#1/Q}{211A}%
    \pdfglyphtounicode{tfm:msbm#1/R}{211D}%
    \pdfglyphtounicode{tfm:msbm#1/Z}{2124}%
    \pdfglyphtounicode{tfm:msbm#1/E}{1D53C}%
    \pdfglyphtounicode{tfm:msbm#1/L}{1D543}}
  \bbmap{10}\bbmap{7}\bbmap{5}
  \endgroup
\fi

\newcommand{\Qq}{\mathbb Q}
\newcommand{\R}{\mathbb R}
\newcommand{\Fset}{\mathcal F}
\newcommand{\Eset}{\mathcal E}

\newcommand{\rdisc}{{r_{\beta}}}
\newcommand{\gam}{\gamma}
\newcommand{\eps}{\varepsilon}

\allowdisplaybreaks[1]

\newcommand{\papertitle}{Ramsey Taxation and the Long-Run\\Distribution of Public Debt}
\newcommand{\authorone}{Weijian Li}
\newcommand{\authortwo}{Haozhe Wu}
\newcommand{\authorthree}{Shenghao Zhu}

\hypersetup{
  pdftitle={Ramsey Taxation and the Long-Run Distribution of Public Debt},
  pdfsubject={December 28, 2026},
  pdfauthor={Weijian Li; Haozhe Wu; Shenghao Zhu},
  pdfkeywords={Ramsey taxation, public debt, fiscal insurance, incomplete markets, commitment, stationary distributions}
}

\begin{document}
\setlength{\parindent}{2em}
\setlength{\parskip}{0pt}
	\newgeometry{margin=1in}
	\begingroup
	\singlespacing
	\hypersetup{urlcolor=black}
	\urlstyle{same}

	\title{\fontsize{17.28}{21}\selectfont\bfseries\papertitle}
	\author{%
		\normalsize
		\begin{tabular}[t]{@{}c@{}}
			\authorone\\
			National School of Development, Peking University\\
			Beijing, China\\[0.3em]
			\authortwo\\
			National School of Development, Peking University\\
			Beijing, China\\[0.3em]
			\authorthree\thanks{\href{mailto:zhushenghao@yahoo.com}{\nolinkurl{zhushenghao@yahoo.com}}}\\
			Department of Economics\\
			University of International Business and Economics\\
			Beijing, China
		\end{tabular}%
	}
	\date{\normalsize December 28, 2026}
	\maketitle
    \vspace{-0.45cm}

	\begin{abstract}
\setlength{\parindent}{2em}\setlength{\itemindent}{2em}\hspace*{.5em}%
Can better forecasts of government purchases change the long-run
distribution of public debt? We study a government that commits
to labor taxes and trades a one-year risk-free bond. In three
economies households have the same preferences and government
purchases follow the same process. Only the accuracy of a public
forecast differs. In one economy debt has a stationary distribution.
In another the government repeatedly returns from large asset
positions and from periods of low private consumption, but the
expected time to return is infinite. In the third, public
assets grow without bound on some histories and consumption
vanishes on others. News about future purchases changes what
households will pay today for a bond. We show when the resulting
variation in bond prices allows the government to keep a constant
labor tax. When no constant tax works, we classify debt dynamics
by how long the government takes to return from each extreme.
We bound the average interest rate under a stationary distribution.
In one economy the government can finance all purchases without
taxes by maintaining a fixed stock of assets. Governments starting
on opposite sides of that stock can never reach it. Even a small
difference in initial wealth changes their long-run returns.
\end{abstract}


    \par\medskip
    \noindent{\small The Online Appendix is available separately under Ancillary files on the arXiv abstract page.\par}
    \restoregeometry
    \endgroup
    \onehalfspacing

\section{Introduction}\label{sec:intro}

Consider three economies with the same preferences and the same
distribution of government purchases. Purchases are independent
from one year to the next. Each year, before households trade bonds, they
receive a public forecast of next year's purchases. Can the
accuracy of that forecast determine whether public debt has a
stationary distribution?

In the first economy the forecast is wrong one year in five on average.
Debt has a stationary distribution. In the second the forecast is wrong about once in forty years. The government
repeatedly accumulates large assets and subsequently draws them
down, yet debt has no stationary distribution. In the third economy
the forecast is wrong once in a hundred years on average.
Starting from the same balance sheet, the government accumulates
assets without bound on some histories. On others the labor tax
eventually absorbs nearly all earnings and private consumption
vanishes. Only the precision of the forecast differs across these economies.

Why should news matter so much for a bond that pays the same
amount in every state? Suppose the government owns bonds and
wants to replace them as they mature. If purchases are unusually
high today and are expected to fall next year, households may
expect consumption to rise. They will then pay less for a good
delivered next year. The government can replace its bonds more
cheaply. In one of our economies the saving pays for the entire
increase in purchases. The government neither raises taxes nor
draws down its assets. For a government issuing debt, the same
fall in price makes borrowing more expensive.

In \citet{source4}, borrowing to smooth taxes gives a temporary
increase in spending lasting effects on debt. The government in
\citet{lucas-stokey-1983} can promise to repay less when spending
is high. With only risk-free debt, the government in the
quasi-linear example of \citet{source3} can accumulate enough
assets to finance peak spending and rebate excess interest income
in other states. Without lump-sum transfers, returning that income
can require distortionary labor subsidies, as \citet*{source10}
show. \citet{bhandari-evans-golosov-sargent-2017} relate the
government's long-run portfolio to the fiscal risks it can hedge.
How much insurance can the price of a single short-term bond
provide?

We study a representative household economy in which public
purchases and signals follow a finite Markov chain. The government
commits at date zero to a plan for labor taxes and one-year real
bonds. It can subsidize labor but cannot make lump-sum transfers
or levy lump-sum taxes. Households must be able to repay their
debts out of labor earnings even along unfavorable spending
histories. An optimal plan exists at every finite initial debt.
We impose no exogenous limits on debt or interest rates.

Consider a government that wants to keep its labor tax constant.
The tax fixes the net wage. For each spending level it determines
how much households work and consume, hence how much the
government collects. The present value of current and future surpluses tells
us how much debt must mature in each state. Since a bond issued
today promises the same payment tomorrow whatever the news,
all possible successors must require the same payment. We call a
wage that passes this test \emph{compatible}. On an irreducible
chain, a compatible wage exists if and only if there is a
stationary distribution of optimal plans with bounded debt.

What if no wage passes? There are spending and signal histories along which
the government builds up arbitrarily large assets. It can also owe very little at a time when private
consumption is so low that households place a high value on every good
the government must deliver. Table~\ref{b:phasetable} classifies economies by
what happens after each of these events. Preferences and the joint process
for purchases and forecasts determine the row and column.

\begin{table}[!htb]
\centering\singlespacing
\captionsetup{position=top,skip=7pt}
\caption{Long-Run Public Debt When No Wage Is Compatible}
\label{b:phasetable}
\small
\setlength{\tabcolsep}{3pt}
\renewcommand{\arraystretch}{1.17}
\begin{tabularx}{\linewidth}{@{}l*{3}{>{\centering\arraybackslash}X}@{}}
\toprule
& \multicolumn{3}{c}{Return from low private consumption}\\
\cmidrule(l){2-4}
Return from large assets & Finite mean & Infinite mean & May never return\\
& $\Lambda<0$ & $\Lambda=0$ & $\Lambda>0$\\
\midrule
Finite mean ($m_*>2$) & Stationary debt & Null recurrence & Consumption vanishes\\
\addlinespace[3pt]
Infinite mean ($0\le m_*\le 2$) & Null recurrence & Null recurrence & Consumption vanishes\\
\addlinespace[3pt]
May never return ($m_*<0$) & Assets grow without bound & Assets grow without bound & Either outcome\\
\bottomrule
\end{tabularx}
\par\smallskip
\noindent\begin{minipage}{\linewidth}\footnotesize
\emph{Notes.} The first two categories on each axis imply eventual
return with probability one. In the bottom right cell both asset accumulation
without bound and vanishing consumption have positive probability.
Outcomes use actual probabilities. Spending varies, all transitions
are possible and the variance of the leading asset innovation is
positive. Theorem~\ref{b:classification} gives the classification.
Section~\ref{sec:tests} defines $m_*$ and $\Lambda$ and describes
when the tests apply.
\end{minipage}
\end{table}

The three economies we began with lie on the diagonal of
Table~\ref{b:phasetable} (Section~\ref{sim:regimes}).
When the expected time to return is finite at both ends, debt
has a stationary distribution even though no finite ceiling
bounds public assets. When the government always comes back but
the expected time away is infinite at either end, it spends a
vanishing fraction of its time in any fixed intermediate range.
We call this null recurrence. In the last economy either extreme
can become permanent. All nine combinations occur. The examples
do not imply that more accurate forecasts always destabilize debt.

Households value a payment more when consumption is low.
Weighting states by their contributions to the bond price
reveals which debt positions are accessible. How long the
government stays there depends on the actual probabilities of
spending and news. In one example escape is certain under the
pricing probabilities, yet the government always returns under
the actual probabilities. Related questions about saving and
the distribution of household wealth arise in \citet{zhu2020}
and \citet*{benhabib-bisin-zhu-2015}.

Households pay a premium for a safe return when tomorrow's
consumption is uncertain. In a stationary economy the mean log
return cannot exceed the discount rate. We bound the shortfall
using preferences, spending levels and the probability of
misforecasting the next state. The bound holds even when mean
debt is infinite.

What does the government inherit? \citet{kydland-prescott-1980}
study which past promises admit an equilibrium continuation.
In \citet{marcet-marimon-2019} multipliers record past commitments.
\citet{debortoli-nunes-yared-2021} study how debt maturity can
discipline future governments. \citet*{jiang-sargent-wang-2027}
use short-term debt and a previously chosen tax to implement a
Ramsey plan. In \citet*{jiang-sargent-wang-2026} past liabilities
are valued at marginal utility. Here a government that inherits
a consumption promise may keep its assets intact forever. Free
to choose initial consumption at the same debt, it may immediately
buy more bonds.

When the income from a fixed stock of assets covers purchases
in every state at zero labor taxes, the government can attain
the first best. If it is sufficiently patient and can choose its
initial promise, it can never reach or cross that stock from
either side. In one example a government with slightly fewer
assets eventually levies a positive tax and earns a negative
average return. With slightly more assets it saves indefinitely.

Section~\ref{a:economy} presents the economy.
Section~\ref{sec:insurance} studies fiscal insurance and interest
rates. Section~\ref{sec:classification} characterizes long-run
debt dynamics. Section~\ref{sec:numerical} examines the annual
economies.

\section{The Economy and the Ramsey Problem}\label{a:economy}

One period is one year. At date zero the government commits to
a plan for financing public purchases at dates $t=0,1,\ldots$.
It taxes labor and trades a one-year risk-free real bond. This
zero-coupon bond pays one unit of the consumption good next year
in every state. Households value that payment differently across
histories, so the price of a new issue depends on the consumption
plan. Flows are annual quantities of goods or labor, and $B_t$
is the face value due at the start of year $t$.

The public state $i_t$ follows a finite Markov chain on $\mathcal I$
with annual transition matrix $P$. Purchases in state $i$ are
$g_i>0$. Public states with identical spending can convey different
news about future purchases. Fix $i_0$ and
write $i^t=(i_0,\ldots,i_t)$ for a history. Throughout, a history is
one of positive probability, and $J_i=\{j:P_{ij}>0\}$ is the set of
possible successors of $i$. We use $\Pp$ for the physical law and
$\E_t$ for expectation under this law conditional on $i^t$. Independent
state draws mean that the rows of $P$ are identical.
A two-state economy has two public states.

\subsection{Households and the Government}\label{a:agents}

There is a unit mass of identical, price-taking households. One unit
of labor produces one unit of output. The pretax wage is one. After
observing $i_t$, a household faces a net wage $w_t=1-\tau_t>0$ and
a bond price $q_t>0$, both finite. A negative labor tax $\tau_t$ is a
subsidy. There are no lump-sum taxes or transfers. The gross bond
return from $t$ to $t+1$ is $1/q_t$. Write $r_t=-\log q_t$ for the
annual log return and $\rdisc=-\log\beta$ for the corresponding
annual discount rate, where $0<\beta<1$. At the benchmark the
continuously compounded annual discount rate is $\rdisc=.05$,
so $\beta=\exp(-.05)$. Where a calculation requires a rational
input we indicate the use of the rounded value $.951229424500714$.
Online Appendix~\ref{app:comparisons} specifies the higher annual rates
in two separate comparisons. The general theory allows any
$0<\beta<1$ unless a result states an additional condition.

Write $(c,h,b)$ for household consumption, hours and bond holdings.
In equilibrium, hours and bond holdings equal $\ell$ and $B$.
The weight on the disutility of work is $\gam$.
Each household enters date zero with a signed face value $b_0=B_0$.
At history $i^t$ it chooses consumption $c_t>0$, labor $h_t\ge0$
and a position $b_{t+1}\in\R$. All choices are finite and
depend only on $i^t$. The position matures after the next draw and
has the same face value at every successor. The household maximizes
\begin{equation}\label{a:utility}
 J(c,h)=\E_0\sum_{t\ge0}\beta^t
 \left[\frac{c_t^{1-\sigma}}{1-\sigma}
             -\frac{\gam}{1+\chi}h_t^{1+\chi}\right],
 \qquad \sigma>1,\quad \chi>0,\quad \gam>0,
\end{equation}
subject at every history to the budget
\begin{equation}\label{a:seq}
 c_t+q_t b_{t+1}\le b_t+w_t h_t
\end{equation}
and to a solvency requirement based on labor earnings.

\Needspace{7\baselineskip}
A household that owes goods today must be able to cover the debt
out of its own planned labor earnings, even along unfavorable spending
histories. For any real number $x$, write $x^\pm=\max\{\pm x,0\}$ and
$D_{t,k}=\prod_{j=0}^{k-1}q_{t+j}$, with $D_{t,0}=1$. Denote by
$\mathcal H_n(i^t)$ the finite set of supported continuations of
length $n$, including the empty continuation for $n=0$. We impose
\begin{equation}\label{a:cover}
 b_t^-\le V_t(h)
   \equiv\sup_{n\ge0}\ \min_{\eta\in\mathcal H_n(i^t)}
    \sum_{k=0}^n D_{t,k}w_{t+k}h_{t+k},
\end{equation}
where prices, wages and labor in the sum are evaluated along $\eta$.

For any positive tolerance a single finite horizon at that
node must cover the debt up to that tolerance on every supported
continuation. The horizon may depend on the node and tolerance.
Hours are unrestricted above. A household may continue to consume
and roll over debt.

Positive $B_t$ denotes a liability of the government due at date $t$.
After the current draw the government sells face value $B_{t+1}$ at
$q_t$. A negative issue is a purchase of assets. The government budget
and the primary surplus in a clearing allocation are
\begin{equation}\label{eq:budget}
 B_t=S_t+q_t B_{t+1},\qquad
 S_t=\tau_t\ell_t-g_{i_t}=c_t-w_t\ell_t .
\end{equation}

\subsection{Competitive Equilibrium and Commitment}\label{a:commitment}

\begin{definition}[Competitive equilibrium]\label{a:ce}
Given $i_0$ and $B_0$, a competitive equilibrium consists of a
contingent tax and debt plan $(\tau_t,B_{t+1})$, prices $q_t$ and
household choices $(c_t,\ell_t,b_{t+1})$, all functions of $i^t$,
with finite welfare in \eqref{a:utility}. The household choices
maximize \eqref{a:utility} at the quoted prices and wages subject
to \eqref{a:seq} and \eqref{a:cover}. The government satisfies
\eqref{eq:budget}, and markets clear at each history,
\[
       \ell_t=c_t+g_{i_t},\qquad b_t=B_t.
\]
\end{definition}

An individual household has measure zero. When it changes labor,
consumption or its bond position, it takes the whole tree of prices
and wages as given. Its choices need not clear markets. In particular,
the labor used in \eqref{a:cover} changes with its plan.

\Needspace{6\baselineskip}
All households make the same choices. The feasible set is convex
because guaranteed earnings are concave in the labor plan at
each finite horizon and remain so in the increasing limit.
Strict concavity of utility and
positive probability of each history preclude two distinct optimal
consumption and labor allocations with finite welfare. Budgets
bind by monotonicity in consumption and then determine the same
bond choices from the common initial position.

The government commits at date zero to the entire contingent plan.
It honors the real face value of its debt. The effects of fiscal
rules on the incentive to default on or devalue government debt,
studied by \citet{dominguez-2010}, are outside this commitment
problem. Write $\lambda_t=c_t^{-\sigma}$ for marginal utility in equilibrium.
We consider two initial conditions. With a \emph{free initial promise},
the government chooses initial consumption along with the rest of
its plan. With an \emph{inherited promise}, the allocation must
deliver a given $\lambda_0\in(0,\infty)$.
A promise restricts only the clearing allocation. A household remains free to
vary its own consumption at that date. Subsequently, a common face
$B_{t+1}$ can be paired with a different promised $\lambda_{t+1,j}$
at each supported successor $j$. These promises are part of the
original plan.

Let $\xi$ specify $(i_0,B_0)$ and, when inherited, $\lambda_0$. Write
$\Eset(\xi)$ for the set of competitive equilibria satisfying the
initial data. The date-zero Ramsey problem is
\begin{equation}\label{a:ramsey}
 V^\infty(\xi)=\sup_{\pi\in\Eset(\xi)}J(c^\pi,\ell^\pi).
\end{equation}
A maximizer is a Ramsey plan. The superscript indicates that the
government can use the entire positive range of promises.
We impose no exogenous bounds on debt or interest rates. Online
Appendix~\ref{oa:limitsK} uses finite histories to test a restriction
on promises, drawing on the approximation methods of
\citet*{judd-yeltekin-conklin-2003}. Such restrictions can create
stationary debt even when they have little effect on discounted
welfare.

\subsection{Fiscal Implementability}\label{a:proofhh}

A promise about next year's consumption affects how much the
government receives for a given issue today. We use marginal
utility to value the issue and the surpluses that back it.
This yields a fiscal relaxation. Household solvency determines
which trees in that relaxation are competitive equilibria.

Given a positive consumption tree, set $\ell_t=c_t+g_{i_t}$ and
calculate wages and bond prices from
\begin{equation}\label{a:pricing}
 \lambda_t=c_t^{-\sigma},\qquad
 w_t=\frac{\gam\ell_t^{\chi}}{\lambda_t},\qquad
 q_t=\beta\frac{\E_t\lambda_{t+1}}{\lambda_t}.
\end{equation}
We will derive these equations for every equilibrium. Suppressing
time subscripts, write
\begin{equation}\label{a:flow}
 \begin{aligned}
 A&=c^{1-\sigma}, & L_i&=\gam(c+g_i)^{1+\chi},\qquad
 a=1/(\sigma-1),\quad d=1/(1+\chi),\\
 H_i&=A-L_i=\lambda S, & U_i&=a A+dL_i,\qquad
 I=\E_0\sum_{t\ge0}\beta^t U_{i_t}(c_t).
 \end{aligned}
\end{equation}
The flow $H_i$ is the primary surplus in marginal utility units,
$U_i$ is the period cost and $I=-J(c,\ell)$. We use a date subscript
to include the realized state. Functions of the current allocation
can also be evaluated at the promise $z=c^{-\sigma}$. Primes on
$H_i$ and $U_i$ denote derivatives in $z$.

Call the consumption tree a \emph{fiscal tree} if $I<\infty$ and
the present values
\begin{equation}\label{a:fiscal}
 X_t=\E_t\sum_{k\ge0}\beta^k H_{t+k},\qquad
 B_t=X_t/\lambda_t
\end{equation}
deliver the prescribed initial face and the same maturing face
at all children of each history. The tree must also deliver any
inherited initial promise. Denote this set by $\Fset(\xi)$.
Finite cost ensures absolute integrability of the discounted sums.
The amount to be financed after current taxes and spending, valued
in marginal utility units, is the \emph{settlement}
\begin{equation}\label{a:settlement}
 Y_t=X_t-H_t=\beta\E_t X_{t+1}
      =\beta B_{t+1}\E_t\lambda_{t+1}.
\end{equation}
Dividing by $\lambda_t$ recovers \eqref{eq:budget} and the clearing
household budget. We identify each fiscal tree with its implied
allocation, fiscal policy and prices.

\Needspace{6\baselineskip}
\begin{theorem}[Household implementation]\label{a:hh}
Under either initial condition,
\[
 \Eset(\xi)=\{\pi\in\Fset(\xi)\colon
         B_t^-\le V_t(\ell)\text{ at every history}\}.
\]
\end{theorem}

The household may change its labor plan as well as its bond
position. At equilibrium, a proportional change on a subtree
recovers the fiscal present value. In the other direction, a
bound on the discounted earnings of any solvent household rules
out a gain from deviating. Appendix~\ref{proof:household} gives the
argument. Denote the pricing law by $\Qq$. Its conditional
probabilities are
\[
 Q_{t,j}=P_{i_tj}\lambda_{t+1,j}/\E_t\lambda_{t+1}.
\]

\begin{corollary}[No residual value]\label{prop:nobubble}
Every fiscal tree, hence every equilibrium, satisfies
\[
 B_t=\E_t\sum_{k\ge0}\frac{\beta^k\lambda_{t+k}}{\lambda_t}S_{t+k},
 \qquad
 \lim_{n\to\infty}\E_t
   \left[\frac{\beta^n\lambda_{t+n}}{\lambda_t}|B_{t+n}|\right]=0.
\]
In addition, $\beta^t|X_t|$ and $\beta^t|Y_t|$ tend to zero
almost surely and in $L^1(\Pp)$.
\end{corollary}
Both limits follow from the integrable discounted surplus in \eqref{a:fiscal}.

\subsection{Existence of a Ramsey Plan}\label{a:unrestricted}

We first minimize cost subject to the fiscal conditions, then
verify household solvency at every minimum. The distinction
matters because the fiscal conditions alone can admit a plan
that a household cannot finance.

The fiscal problem minimizes $I$ over $\Fset(\xi)$ without
imposing the earnings test. Write $I_*$ for its infimum. In
state $i$, let $C_i(y)$ denote the infimum of
$\E_i\sum_{n\ge1}\beta^n U_n$ over fiscal policies that finance
the current settlement $y$. Here $\E_i$ conditions on the
current state. At a current promise $z>0$ and maturing face
$B$, the initial cost and settlement are $U_i(z)$ and
$y=Bz-H_i(z)$. Equation~\eqref{a:settlement} shows why only
$y$ and $i$ enter the future cost.

\Needspace{5\baselineskip}
\begin{proposition}[Fiscal attainment]\label{a:fiscalmin}
For every initial state, every finite $B_0$ and either a free
or a prescribed positive finite initial promise, the fiscal
minimum exists and is finite. Every minimizing sequence has a
subsequence, indexed by $r$, converging to a fiscal minimizer
in the sense that
\[
          \E_0\sum_{t\ge0}\beta^t|H_t^r-\widetilde H_t|\longrightarrow0,
\]
where $\widetilde H$ denotes the limiting surplus in marginal
utility units. The minimum is continuous in the initial data and
primitives at fixed transition support. The optimal graph is
closed there in the topology of convergence on finite histories.
\end{proposition}

\emph{Proof.} Appendix~\ref{a:proofexist},
Sections~\ref{a:costbounds} and~\ref{a:compact}.

To prove attainment we track the discounted sums of $A$ and $L$
separately. Comparisons with two spending levels bound each
conditional sum in the limit by a multiple of its first term.
The remaining discounted amounts then shrink geometrically in
expectation. This gives compactness of minimizing sequences
without an exogenous bound on taxes or debt.

\phantomsection\label{a:insufficient}Fiscal feasibility alone does not ensure solvency. In the example
in Appendix~\ref{proof:cover}, a household must service its debt
even if low spending persists forever. The present value holds
but no finite earnings horizon covers the debt on that history.

Optimality limits how much the government can lend in relation to
the earnings generated by the allocation. This relation lets us
verify \eqref{a:cover}. Write $\mathcal L_t=\E_t\sum_{k\ge0}\beta^k\ell_{t+k}^{1+\chi}$
and write $f\asymp g$ for $C^{-1}g\le f\le Cg$ with some $C\ge1$.

\Needspace{7\baselineskip}
\begin{proposition}[Bounds on fiscal optima]\label{a:bounds}
On every fiscal minimizer, write $s=Y_t/\beta$. Every supported
child satisfies
\begin{equation}\label{a:child}
 c_{t+1,j}\asymp f(s)\equiv
 \begin{cases}
  (1+s)^{-a},&s\ge0,\\
  (1+|s|)^d,&s<0.
 \end{cases}
\end{equation}
At all $t\ge1$, with constants depending only on the primitives,
\begin{align*}
 \mathcal L_t&\le C\ell_t^{1+\chi}, & X_t^-+Y_t^-&\le C\ell_t^{1+\chi},&
 X_t^++Y_t^+&\le C A_t,\\
 B_t^+&\le C,& B_t^-&\le C(1+c_t^{1+\chi+\sigma}),&
 C^{-1}&\le\lambda_{t+1}/\lambda_t\le C .
\end{align*}
For $Y_t=-R\to-\infty$, let $u(R)>0$ solve
$\gam u^{1+\chi}-u^{1-\sigma}=(1-\beta)R/\beta$. Uniformly over children,
\[
 c_{t+1,j}=u(R)+O(1),\quad
 u(-Y_{t+1,j})=u(R)+O(1),\quad
 q_{t+1,j}=\beta+O(1/u(R)).
\]
For fixed initial data, $\ell_{t+n}/\ell_t\le C(1+n)$,
$c_t\le C(1+t)$ and $B_t^-\le C(1+t)^{1+\chi+\sigma}$ on every path,
including date zero.
\end{proposition}

\emph{Proof.} Appendix~\ref{a:proofexist},
Sections~\ref{a:compact} and~\ref{a:negative}.

\begin{theorem}[Existence of a Ramsey plan]\label{a:exist}
For every state $i_0$, every $B_0\in\R$ and either initial
convention, with any $\lambda_0\in(0,\infty)$ when inherited,
\[
 \varnothing\ne\underset{\pi\in\Fset(\xi)}{\arg\min}\ I(\pi)
  =\underset{\pi\in\Eset(\xi)}{\arg\max}\ J(c^\pi,\ell^\pi),
 \qquad V^\infty(\xi)=-I_*.
\]
At each history of every optimum, a finite horizon suffices for
labor earnings to cover the household's debt on all supported
continuations.
\end{theorem}

The key is that at every strict descendant optimal household debt
is bounded by a constant times contemporaneous labor income.
As long as past earnings fall short of the original debt,
each new date must then contribute a uniformly positive amount in
discounted units. Appendix~\ref{proof:cover} proves the result.

The upper bound on new issues leaves room for any finite
inherited liability. Low future consumption can make even a
small issue valuable. On the asset side consumption can grow
without a common ceiling. Appendix~\ref{a:coverage} gives the
corresponding earnings horizons.

\paragraph{Continuation cost.}
For each settlement $y$, the infimum $C_i(y)$ is attained.
Fix any current promise $z>0$ and set $B=[y+H_i(z)]/z$.
The inherited minimum less current cost equals $C_i(y)$ by
\eqref{a:settlement}. At each history of a Ramsey plan the
remaining cost is therefore $C_{i_t}(Y_t)$.

\section{Fiscal Insurance and Stationary Debt}\label{sec:insurance}

Can the government keep its labor tax fixed through every spending
shock with a one-year bond? The same test on the net wage tells us
whether any stationary Ramsey plan, even one with varying taxes,
can keep debt within a bounded range.

Two probability laws connect these questions. The pricing law
$\Qq$ gives greater weight to states where a future good is more
valuable. We use it to identify accessible debt positions. The
physical law $\Pp$ governs spending and defines stationarity.

\subsection{Optimality and Bond Pricing}\label{a:optimality}

Suppose the government owns assets of face value $A^g$ and
wants to keep that position. It receives $A^g$ at maturity
and pays $q_t A^g$ to renew it. The amount available for purchases
is $A^g(1-q_t)$. A fall in the price releases funds even though the
face stays fixed. For a government rolling over a positive liability,
a fall in the price raises the primary surplus it needs.

For example, compare a high-spending state $H$ with a
low-spending state $L$ at the same asset position $A^g$,
renewed in both states. Subtracting the two budgets gives
\begin{equation}\label{a:financing}
 g_H-g_L=(\tau_H\ell_H-\tau_L\ell_L)+A^g(q_L-q_H).
\end{equation}
At a constant tax, revenue can still vary with hours. At a
zero tax, the saving on renewal has to cover the whole spending
difference. Equation~\eqref{a:pricing} shows how variation in
current consumption and expectations of future consumption
can generate the required price difference.

\paragraph{Two ways to weight the same successors.}
Fix a history ending in state $i$. In state $j$ tomorrow the
household will value one good at $\lambda_{t+1,j}$. Its contribution
to today's bond price is $\beta P_{ij}\lambda_{t+1,j}/\lambda_t$.
Dividing each contribution by $q_t$ gives the pricing probabilities
in \eqref{a:kernel}. For any next-period variable $Z$,
\begin{equation}\label{eq:twoexpectations}
 \E_t^\Pp Z=\sum_j P_{ij}Z_j,\qquad
 \E_t^{\Qq}Z=\sum_j Q_{t,j}Z_j
    =\frac{\E_t^\Pp(\lambda_{t+1}Z)}{\E_t^\Pp\lambda_{t+1}} .
\end{equation}
For example, if two states are equally likely and marginal utility
is twice as high in one, that state accounts for two thirds of the
bond price. It still occurs with conditional probability one half.
The weights $Q_{t,j}$ can vary with the history even at a fixed
public state. A superscript gives the probability law and a subscript
the date or conditioning state. We omit $\Pp$ when the law is clear.

\paragraph{The marginal cost of public funds.}
Recall the cost $C_i(y)$ of meeting a settlement $y$ in state $i$.
Changing consumption at a single history affects both the primary
surplus and the price at which its parent issued the bond.
Differentiating in the promise $z=c^{-\sigma}$ gives
\begin{equation}\label{eq:slope}
 H'_i=\frac{c}{\sigma}(\sigma-1+(1+\chi)w),\qquad
 U'_i=\frac{c}{\sigma}(1-w),\qquad
 \mu(w)=\frac{U'_i}{H'_i}=\frac{1-w}{\sigma-1+(1+\chi)w}.
\end{equation}
The slope $\mu$ measures the marginal cost of raising the current
surplus in marginal utility units. It increases strictly with $z$
and belongs to $(-d,a)$. The marginal cost of financing a settlement
also reflects how the government can use future prices.

\begin{theorem}[Optimality under commitment]
Each Ramsey plan\label{a:shadow} has a unique bounded shadow cost $\theta_t\in(-d,a)$
satisfying, with $\mu_t=\mu(w_t)$,
\begin{equation}\label{a:foc}
 \begin{aligned}
 \theta_t&=\E_t^{\Qq}\theta_{t+1}                         &&(t\ge0),\\
 0&=H'_t(\mu_t-\theta_t)+B_t(\theta_t-\theta_{t-1})     &&(t\ge1),\\
 0&=U'_0+(B_0-H'_0)\theta_0                     &&\text{if $\lambda_0$ is free}.
 \end{aligned}
\end{equation}
Every secant slope of $C_i$ lies in $[-d,a]$. The right and left
derivatives at $y$ are, respectively, the smallest and largest
initial shadow costs of optimal futures there. At every reached
settlement from date one on, $C'_{i_t}(Y_t)=\theta_t$. This holds
at a free initial choice as well unless $B_0=H'_0$.
\end{theorem}

The first equation makes the shadow cost a martingale under
the pricing probabilities in
\eqref{a:kernel}. The second applies to each successor separately.
The term in $B_t$ captures the revaluation of the same face as
marginal utility varies across successors. A zero face equates
the two marginal costs. The last equation reflects the single
opportunity to choose the initial promise.

The proof in Appendix~\ref{a:proofshadow} compares two issues
at the same promises for next year. The larger issue raises
every child's settlement. Bounds on the corresponding cost
changes allow joint variations of promises even when the
minimizing continuation is not unique. The estimates in
Proposition~\ref{a:bounds} can be made uniform in the transition
matrix, including when a shock becomes arbitrarily rare
(Online Appendix Proposition~\ref{a:allP}).

\phantomsection\label{b:law}\paragraph{Stationarity under the physical law.}
An \emph{inherited plan} records the public state, the current
finite settlement and the entire chosen optimal continuation.
With settlement $y$ and promises $z_j$ the common issue
is $b=y/(\beta\E_i z_j)$. Draw $j$ selects the prespecified
subtree with settlement $bz_j-H_j(z_j)$. A
\emph{stationary law} $\nu$ is an invariant probability for
this shift under the physical transition matrix $P$. To recover
today's debt and promises, include the incoming edge of the
stationary transition. We use convergence on finite histories
and condition on the chosen plan for next-period expectations
(Online Appendix~\ref{b:topology}).

A martingale under the pricing law can have a drift under the
physical law. Put $\mathcal Z_{t+1}=\lambda_{t+1}/\lambda_t$.
By Proposition~\ref{a:bounds}, this ratio and its reciprocal are
bounded along stationary transitions, even when the promise has
infinite mean. Equation~\eqref{a:foc} implies
\begin{equation}\label{b:change}
 \E_t^\Pp(\theta_{t+1}-\theta_t)=
  -\frac{\operatorname{Cov}_t^\Pp(\mathcal Z_{t+1},\theta_{t+1})}
             {\E_t^\Pp\mathcal Z_{t+1}} .
\end{equation}
If a stationary law $\nu$ exists, let $\bar\theta=\E^{\nu}\theta_t$.
Expanding the squared increment and using stationarity gives
\begin{equation}\label{eq:reversion}
 \E^{\nu}[(\theta_t-\bar\theta)\E_t^\Pp(\theta_{t+1}-\theta_t)]
       =-\tfrac12\E^{\nu}[(\theta_{t+1}-\theta_t)^2].
\end{equation}
When the shadow changes with positive probability, its covariance
with its expected change is strictly negative. The shadow is bounded
even when debt has no first moment. This argument requires an
invariant probability. To establish its existence we will study
return times under $\Pp$.

Equation~\eqref{b:change} identifies the source of this difference.
If a high shadow cost tomorrow tends to coincide with high marginal
utility, its pricing average exceeds its physical average. Even
though the pricing average equals today's shadow cost, the physical
drift is then negative.

\paragraph{How much can the government issue?}
A government can finance a large obligation by eliciting a high
price for a small issue. To bound the size of an optimal issue, put
$g_*=\min_j g_j$ and let
\[
 \mathcal S_i(c)=c-\gam c^\sigma(c+g_i)^{1+\chi},\quad
 B_{\rm L}=\frac{\max_{c>0}\mathcal S_*(c)}{1-\beta},\quad
 K_i=\sum_j[P(\Id-\beta P)^{-1}]_{ij}(g_j/g_*)^{\chi}.
\]
Here $\mathcal S_*$ uses expenditure $g_*$. The benchmark
$B_{\rm L}$ is the value at the constant price $\beta$ of the largest
possible primary surplus repeated forever.

\begin{proposition}[Optimal issuance]\label{prop:expbound}
Write $D=\sigma+\chi$. On every Ramsey plan, at each history in state $i$,
\begin{equation}\label{eq:cap}
 B_{t+1}^+\le K_i^\sigma B_{\rm L}
 \le\frac{K_i^\sigma}{1-\beta}\,
         \frac{D}{D+1}\big[(D+1)\gam\big]^{-1/D} .
\end{equation}
\end{proposition}

Appendix~\ref{app:issuance} compares future labor costs with a plan
that gives all children the same consumption. It also gives an
example in which the government repeatedly issues more than
$B_{\rm L}$. The bound in \eqref{eq:cap} applies to the face sold
today, starting at date zero. The proceeds $q_tB_{t+1}$ depend on
the price, and the liability $B_0$ due at the initial date is
inherited.

\citet{judd-feng-yeltekin-muller-2024} compute the debt and
marginal utility pairs that permit a continuation when public
purchases are a policy choice. With purchases taken as given
here, any finite inherited face and positive promise permit an
equilibrium. The limit on a new issue follows from how an
optimizing government trades off current and future distortions.

\subsection{Long-Run Interest Rates}\label{sec:cap}

How far below the discount rate can the average return fall?
Measure the difference between physical and pricing probabilities by
\[
 \mathcal D_t=\log\E_t\mathcal Z_{t+1}-\E_t\log\mathcal Z_{t+1}
            =\sum_{j\in J_{i_t}}P_{i_tj}\log(P_{i_tj}/Q_{t,j}).
\]
The second equality follows from \eqref{a:kernel}. Dispersion is
large when the states in which marginal utility is high receive
much more weight in bond prices than in physical frequencies.
For an irreducible chain, write $\pi$ for its invariant row vector.

\begin{proposition}[Average returns]\label{a:rates}
Under any stationary law of inherited Ramsey plans the log return is
integrable and
\begin{equation}\label{a:rateid}
             \E^{\nu} r_t=\rdisc-\E^{\nu}\mathcal D_t\le\rdisc .
\end{equation}
Equality holds precisely when the next promise is conditionally
certain almost surely. There is no finite lower bound on this
mean across two-state economies even at fixed $\beta$,
$\sigma=2,\ \chi=1$ and $\gam=1$.

On each Ramsey tree from a finite start write
$\bar r_T=T^{-1}\sum_{t<T}r_t$. Let
$h_t=\lambda_t(a-\theta_t)$ and
$\mathcal D_t^h=\log\E_t h_{t+1}-\E_t\log h_{t+1}$. Then
\begin{equation}\label{a:ratepathmain}
 \bar r_T=\rdisc-\frac1T\sum_{t<T}\mathcal D_t^h+o(1)
 \quad\text{almost surely and in }L^1(\Pp).
\end{equation}
In particular $\limsup_T\bar r_T\le\rdisc$ almost surely and
$\limsup_T\E_0\bar r_T\le\rdisc$. On an irreducible chain,
\begin{equation}\label{a:ratelower}
 \liminf_T\bar r_T\ge
 \rdisc-C\sum_i\pi_i(1-\max_j P_{ij})\quad\text{almost surely},
\end{equation}
also with $\E_0\bar r_T$ in place of $\bar r_T$. The constant
can be chosen independently of the matrix and the initial data.
\end{proposition}
The first identity follows by taking logs of the Euler equation
and truncating log marginal utility before using stationarity.
For paths from a finite start the shadow-adjusted promise $h_t$
prices the same bond and has sublinear log growth. See
Appendix~\ref{proof:rates}.

For the equality case, call a statewise constant-tax plan
with the corresponding inherited faces and promises a
\emph{target} when its faces satisfy the single-bond restriction.
Sections~\ref{sec:secondbest} and~\ref{sec:bounded} construct these plans and establish their optimality.

\Needspace{7\baselineskip}
\begin{corollary}[When does the mean return equal the discount rate?]
\label{a:certainty}
Let $P$ be irreducible. A stationary law gives mean log return
$\rdisc$ precisely when it is a mixture of targets and spending
is known one period ahead in every state. In particular every
stationary law gives a strictly smaller mean if any state admits
two different levels of spending tomorrow.
\end{corollary}

The proof is in Appendix~\ref{proof:rates}.

\paragraph{The two bounds under stationarity.}
Let $u(P)=\sum_i\pi_i(1-\max_j P_{ij})$ be the probability of
an error when forecasting the most likely next state under the
invariant distribution. For an irreducible chain and any stationary
law $\nu$ of inherited Ramsey plans,
\begin{equation}\label{eq:rateband}
 \rdisc-Cu(P)\ \le\ \E^{\nu} r_t
          =\rdisc-\E^{\nu}\mathcal D_t\ \le\ \rdisc .
\end{equation}
The constant $C$ is uniform in $P$ at fixed preferences,
spending levels, discount factor and number of states. The
ergodic theorem gives the same bounds for the almost sure
time average in each ergodic component. At nearly predictable
transitions the average therefore approaches the discount rate.

In the Chamley problem studied by \citet{straub-werning-2020},
a ceiling on capital taxation puts a floor of zero on the
after-tax interest rate. Here households may pay more than one
good for a bond that pays one good tomorrow. The size of the
shortfall in \eqref{a:rateid} depends on how differently they
value consumption across states.

\subsection{Compatible Wages}\label{sec:secondbest}

We now ask when bond prices can absorb spending risk at an
unchanged tax rate. Consider a proposed wage $w$ and hold it fixed
at every future date. The household's labor supply and
Euler equations determine consumption and bond prices. Fiscal
present value then determines the face that must mature in each
state. The government has to choose tomorrow's face before it
observes tomorrow's state.

For $w>0$, let $c_i(w)$ solve
$\gam c_i^\sigma(c_i+g_i)^{\chi}=w$. Compute
\begin{equation}\label{a:target}
 \begin{aligned}
 z_i(w)&=c_i(w)^{-\sigma},&
 x(w)&=(\Id-\beta P)^{-1}\big(H_i(z_i(w))\big)_i,\\
 b_i(w)&=x_i(w)/z_i(w),&
 y_i(w)&=x_i(w)-H_i(z_i(w)).
 \end{aligned}
\end{equation}
Here $\Id$ denotes the identity matrix. The present values force
$b_i(w)$ to be the face due in state $i$ if the tax is always
$1-w$. We call the wage \emph{compatible} if $b_j(w)$ is the same
for all $j\in J_i$ in each row $i$. Denote this common issue by
$f_i(w)$. Then $y_i(w)=\beta f_i(w)(Pz(w))_i$.
When the wage is fixed, we abbreviate the issue to $f_i$.
This test can be applied on a reachable graph or on a closed class.
When $P$ is strictly positive, compatibility requires a constant
face. With missing transitions a constant tax can allow different
faces to mature in different states.

For a positive matrix this test has a useful budget
interpretation. Evaluate $q_i=\beta(Pz)_i/z_i$ and
$S_i=c_i-w(c_i+g_i)$ at the proposed wage. A single face $B$
must satisfy
\begin{equation}\label{eq:budgettarget}
                 S_i=B(1-q_i)\qquad\text{for every }i .
\end{equation}
This test also works at par, where the surplus must be zero.
For a creditor government a fall in $q_i$ releases resources
exactly as in \eqref{a:financing}. At $w=1$ they must finance
all purchases. At other wages the labor tax or subsidy helps
determine the surplus that renewal must cover.

\subsection{Bounded Stationary Debt}\label{sec:bounded}

Compatibility constructs a candidate with a constant tax. Why
would the failure of this test rule out \emph{every} stationary
law with bounded debt, including ones with fluctuating taxes?
The first step uses the martingale under $\Qq$. An interior
limit of the shadow cost forces the tax to approach a constant
and that constant must pass the financing test.

\Needspace{14\baselineskip}
\begin{proposition}[Limits under the pricing law]\label{a:compat}
Under $\Qq$ the shadow cost of every Ramsey plan converges almost
surely. Its limit determines the following outcomes.
\par\smallskip
\noindent\begin{minipage}{\linewidth}
\normalfont\small\singlespacing
\setlength{\tabcolsep}{4pt}\renewcommand{\arraystretch}{1.28}
\begin{tabular*}{\linewidth}{@{\extracolsep{\fill}}lll@{}}
\toprule
Shadow cost & Fiscal outcome & Debt and consumption\\
\midrule
$\theta_\infty=-d$ & Unbounded public assets & $B_t\to-\infty,\quad c_t\to\infty$\\
$-d<\theta_\infty<a$ & A constant tax in the limit & $B_t-b_{i_t}(w_\infty)\to0$\\
$\theta_\infty=a$ & Vanishing private consumption & $B_t\to0^+,\quad c_t\to0$\\
\bottomrule
\end{tabular*}
\end{minipage}
\par\smallskip
At $-d$, $\lambda_t\to0$ and $X_t,Y_t\to-\infty$.
At $a$, $\lambda_t,X_t,Y_t\to+\infty$. The interior wage
$w_\infty=[1-(\sigma-1)\theta_\infty]/(1+(1+\chi)\theta_\infty)$
is compatible on the eventual closed class. In addition to
debt, $(\lambda_t,X_t,Y_t)$ approach their state-specific targets
$(z_{i_t},x_{i_t},y_{i_t})(w_\infty)$.
\end{proposition}
\begin{proof}
The bounded martingale converges. Since $|B_t|/H'_t$ is bounded
from date one on, \eqref{a:foc} implies $\mu_t-\theta_t\to0$
under $\Qq$. At an interior limit the same convergence holds over
all descendants of each fixed depth. The present values then
recover \eqref{a:target}, and each parent has to finance the same
face at all its successors. Appendix~\ref{a:qlimit} gives the
uniform estimates and the two endpoint arguments.
\end{proof}

\begin{corollary}[Necessity of a compatible wage]
Suppose $P$ is irreducible.\label{prop:necessary} If there is no compatible wage, every
stationary law on finite inherited Ramsey plans gives positive
probability to $B<-M$ for every $M>0$.
\end{corollary}
\begin{proof}
Fix a plan. Bounded martingale convergence gives
\begin{equation}\label{b:twolaws}
 \Qq(Y_t\to-\infty)=\frac{a-\theta_0}{a+d}>0,\qquad
 \Qq(Y_t\to+\infty)=\frac{\theta_0+d}{a+d}>0.
\end{equation}
On the first event debt tends to $-\infty$. For some finite
$n\ge1$, the event $B_n<-M$ therefore has positive pricing
probability. It also has positive physical probability since
the two laws have the same finite histories. The date may depend
on the plan. Integrate the probability of the countable union over
the stationary law. It is positive, whereas stationarity would make
it zero if the one-date debt marginal assigned zero probability
to $(-\infty,-M)$.
\end{proof}

This restricts stationary support but leaves the probability of
return open. For the converse, a compatible wage minimizes the
same weighted cost at every date.

\Needspace{7\baselineskip}
\begin{theorem}[A constant tax and bounded stationary debt]\label{prop:opt}
On a finite irreducible public chain the following are equivalent.
\begin{enumerate}[label=\textup{(\roman*)},leftmargin=2.5em]
\item There is a compatible wage.
\item There is a finite-state stationary Ramsey plan with a constant
labor tax at the matching inherited faces and promises.
\item There is a stationary law of inherited Ramsey plans with
bounded debt support.
\end{enumerate}
At each compatible wage its allocation is the unique Ramsey optimum
conditional on the matching inherited data.
\end{theorem}
\begin{proof}
For a compatible wage $w^\circ$, denote the corresponding quantities
in \eqref{a:target} by a superscript $\circ$. They satisfy the
fiscal conditions. Let $\theta^\circ=\mu(w^\circ)$. In state $i$,
\begin{equation}\label{eq:support}
 U_i-\theta^\circ H_i
   =(a-\theta^\circ)c^{1-\sigma}
          +(d+\theta^\circ)\gam(c+g_i)^{1+\chi}
\end{equation}
is strictly convex in consumption and uniquely minimized at
$c_i^\circ$. Discount and sum over the tree. The expected sum of
$H$ is fixed at $\lambda_0 B_0$ for all competing fiscal trees.
The target therefore uniquely minimizes cost. Theorem~\ref{a:exist}
implements that minimum. Starting the chain with its invariant
row $\pi$ gives (ii), with debt law
$\sum_i\pi_i\delta_{b_i^\circ}$. This implies (iii), and
Corollary~\ref{prop:necessary} gives (i).
\end{proof}

On a reducible chain a stationary law with bounded debt exists
if and only if some closed irreducible class admits a compatible
wage. Indeed a stationary state law gives no mass to transient
states and remains stationary conditional on a closed class of
positive mass.

Each compatible wage thus gives a target in the sense of
Corollary~\ref{a:certainty}. At $w^\circ=1$ the target attains
the first best. At any other compatible wage a constant
distortion is optimal for the stated inherited data. A target need not be the
only stationary plan, and a government choosing its initial
promise can miss it.

\subsection{Testing Compatibility from Primitives}\label{sec:which}

Given preferences, spending, the discount factor and the
transition matrix, \eqref{a:target} reduces the search for a
constant tax to a single unknown wage. The number of restrictions
on this wage depends on which states can follow the same history.

For each current state, join any two of its possible successors
by an undirected edge. If the graph on $n$ states has $k$
connected components, a compatible face vector must satisfy
$n-k$ independent equalities. For example, a strictly positive matrix
requires $n-1$ equalities. A single choice of wage need not be
enough to meet them.

\Needspace{7\baselineskip}
\begin{theorem}[Spending and compatibility]\label{prop:spending}
Fix $P$, preferences and the discount factor.
\begin{enumerate}[label=\textup{(\roman*)},leftmargin=2.5em]
\item If $n-k\ge2$, the set of $g\in(0,\infty)^n$ admitting
a compatible wage has Lebesgue measure zero. If the rows of $P$
are identical and assign positive probability to at least three
distinct spending levels, there is no compatible wage.
\item Either the list of compatible wages is finite, possibly
empty, or every wage is compatible. The latter holds precisely
when, within each set $J_i$, the states have the same spending
today and the same expected discounted number of visits to
\emph{each} spending level, including today.
\item With a strictly positive matrix and nonconstant spending
every target has a constant, strictly negative face. Its stationary
mean log return is strictly increasing in the compatible wage.
\end{enumerate}
\end{theorem}

Part~\textup{(iii)} follows from the budget comparison at the
lowest and highest spending levels. At a common wage, higher
spending reduces private consumption and raises hours, so
$S_H<S_L$. At the extremes, $q_H\le\beta\le q_L$. Since
$S_i=B(1-q_i)$ at a common face, these inequalities require
$B<0$. The ordering of returns follows from the dispersion
term in \eqref{a:rateid} (Online Appendix~\ref{syn:disp}).

The identical-row exclusion in part (i) has a simple proof.
At a common wage, $H=z^{1-1/\sigma}-
w^{1+1/\chi}\gam^{-1/\chi}z^{1+1/\chi}$ is strictly concave in
$z$. A common face requires $H=B(z-\beta\E z)$, an affine
function, at each spending level. There can be at most two
intersections. Independent purchases with advance signals need
not have identical transition rows. Online Appendix~\ref{syn:geometry}
proves the general result and gives a first-best example with
three spending levels. At the annual benchmark compatibility
of every wage requires that future purchases be known at
every horizon (Corollary~\ref{syn:deterministic}).

\section{Long-Run Debt Dynamics}\label{sec:classification}

Can the government reach arbitrarily large asset positions and
still have a stationary distribution of debt?

\subsection{From Pricing Probabilities to Actual Debt Dynamics}\label{sec:realized}

On a given optimal tree $Q_{t,j}>0$ exactly when $P_{ij}>0$.
Thus the two laws agree on whether the government can cross
$B_t<-M$ by a given date. Asset escape requires it eventually
to stay below every such threshold. The laws need not agree on
this event. With positive transitions and varying spending they
are mutually singular on infinite histories (Online Appendix
Proposition~\ref{b:singular}).

Consider the three spending levels of M3 in Section~\ref{sim:debt}.
Fix the tax and debt plan at every history and let $E$ be the
event of escape to either end of the settlement line. Then
\[
 E=\{Y_t\to-\infty\}\cup\{Y_t\to+\infty\},\qquad
 \Qq(E)=1,\qquad \Pp(E)=0 .
\]
The pricing probability follows from \eqref{b:twolaws}
because no wage is compatible. Each escape has positive pricing
probability. The physical probability follows from Theorem~\ref{b:classification}
because M3 has $m_*>2$ and $\Lambda<0$. Both excursions have
finite mean return times under $\Pp$, so a stationary law exists
despite unbounded asset support.

\paragraph{Limits under the physical law.}
We study a finite irreducible public chain and use the physical
probabilities throughout this section unless otherwise stated. A
stationary law records the commitments specified in
Section~\ref{b:law}. It is \emph{ergodic} if every invariant event
has probability zero or one. A stationary law may be a mixture
of different ergodic laws. Existence alone implies neither
uniqueness nor convergence from every starting position.
From a fixed start the one-date law
is the distribution of the inherited plan at a given date. The
occupation measure gives weight $1/T$ to each plan visited at
dates $0,\ldots,T-1$, counting repetitions. Its expectation
averages the one-date laws. We use weak convergence for these
measures. Statements from a finite start apply
to each choice of an optimal tree under either initial convention.
This section studies the unrestricted economy.

If spending is constant, every wage is compatible.
For each $Y_t$, the equation $y_{i_t}(w)=Y_t$ has a unique
solution. The strict support in \eqref{eq:support} gives this
constant wage and a constant face from the next date on.
We henceforth take spending to be nonconstant. A \emph{positive}
matrix has $P_{ij}>0$ for every pair $i,j$. We allow missing
transitions unless positivity is specified.

The next result lists the possible limits before we determine
which of them occur. A vanishing face can accompany an exploding
settlement because marginal utility rises as consumption falls.

\begin{proposition}[Debt limits under the physical law]\label{syn:rigid}
Almost surely on each optimal tree the following statements hold.
\begin{enumerate}[label=\textup{(\roman*)},leftmargin=2.5em]
\item A finite nonzero limit of $B_t$ is negative. Exactly one
compatible wage has that limiting face in every state. The future
allocations on every fixed finite subtree approach those of
the corresponding target.
\item $B_t\to0$ if and only if $Y_t\to+\infty$. In this case
the face is eventually positive and consumption tends to zero.
Also $B_t\to-\infty$ if and only if $Y_t\to-\infty$.
\item If there is no compatible wage and neither infinite
settlement limit occurs, then
$\liminf_t B_t=-\infty$ and $\limsup_t B_t>0$.
\end{enumerate}
\end{proposition}

To see the role of the shocks, suppose the realized plan comes
arbitrarily close to some particular continuation infinitely often.
Any prescribed finite sequence of draws possible there has a fixed
positive chance of occurring at each such visit. Hence every finite
descendant of that continuation is also a possible limit along the
realized path. At the smallest limiting shadow cost, no child can
have a smaller shadow. Since the parent is the pricing average of
its children, every child has that same shadow. The same argument
applies at the largest limiting shadow. Thus the lower and upper
limits of the shadow cost must each correspond to a compatible
wage or to one of the two extremes $-d,a$. Online
Appendix~\ref{app:limits} proves these claims, including the
extension to an eventual closed class with nonconstant spending.

\subsection{Economies with Compatible Wages}\label{sec:intervals}

Which targets does the government choose at date zero?
Can debt cross a target, and which targets attract?

\subsubsection{Initial Conditions and Target Selection}\label{sec:entry}

At a given initial face $B_0$, the government must deliver
$Y_0=B_0\lambda_0-H_{i_0}(\lambda_0)$ through its future policy.
An inherited promise fixes both the value of the maturing debt
in marginal utility units and the current surplus in those units.
A government free to choose $\lambda_0$ can change both. As a
result, a face that supports a stationary plan under inherited
promises need not lead to that plan at a free start.

\paragraph{An inherited promise.}

Fix a compatible wage $w$ at which the government is a creditor
in every state. In this subsection write $b_i,f_i,c_i,y_i$ for
the maturing face, issue, consumption and settlement at that wage.
Time subscripts on capitals denote the actual plan.
Entering the target in one period means
setting $Y_0=y_{i_0}$ and following the target from date one
on. The government may levy a different tax today.

\Needspace{7\baselineskip}
\begin{proposition}[An inherited promise]\label{prop:inherit}
For any $B_0\le0$ and current state $i$ there is a unique $\lambda_0>0$
such that
\begin{equation}\label{eq:inherit}
                 B_0 \lambda_0-H_i(\lambda_0)=y_i .
\end{equation}
Given that promise, the unique Ramsey plan issues $f_i$
and enters the target in one period.
\end{proposition}
\begin{proof}
The left side decreases strictly from $+\infty$ to $-\infty$.
The inherited allocation fixes the first period cost. For
subsequent dates the sum of discounted $H$ in expectation is fixed
at $y_i$. Apply \eqref{eq:support} on those dates.
\end{proof}

The settlement also helps predict whether a target can be crossed
later. Write $\theta^\circ=\mu(w)$.

\begin{proposition}[Preservation of asset positions]\label{a:shape}
If $Y_t<y_i$, then $\theta_t<\theta^\circ$,
$B_{t+1}<f_i$ and $Y_{t+1,j}<y_j$ at every
supported child. Equality at the target settlement is absorbing.
The reverse strict inequalities hold above the target if all
settlements in the subtree are nonpositive. Hence every open
interval between two such targets is preserved on all histories.

If $w\ge1/(1+\chi)$, the sign of $\theta_t-\theta^\circ$ always
agrees with that of $Y_t-y_i$. When $Y_t<0$, it then agrees
also with the signs of $B_{t+1}-f_i$ and
$Y_{t+1,j}-y_j$. Even without a compatible wage,
$Y_t\ge0$ implies $\theta_t>0$.
\end{proposition}

The argument in Appendix~\ref{a:proofshape} compares complete
allocations. When the government has a lower settlement than at
the target, it can move sibling promises toward their target values
while keeping the parent settlement fixed. A crossing would allow
a strict reduction in the sum of \eqref{eq:support}. Crossings
from a positive settlement require separate treatment.

\paragraph{A free initial promise.}

Let $c^*=c_i(1)$ denote first-best consumption. Put
$B^{\mathrm{tax}}=(1+\chi/\sigma)c^*$.
The price at date zero responds to both current consumption
and future promises. The government can therefore react to
higher inherited debt by cutting the current tax.

\begin{theorem}[Initial tax and settlement]\label{a:initial}
Fix the initial state $i$ and let the initial promise be free.
The largest optimal $Y_0$ at a lower
face is strictly smaller than the smallest optimal $Y_0$ at a
higher face. Only countably many initial faces can admit distinct
optimal initial consumptions.

For $B_0\ge-g_i$, welfare falls strictly with $B_0$. The initial
tax is positive on $[-g_i,B^{\mathrm{tax}})$, zero at $B^{\mathrm{tax}}$ and negative
above it. If the
first best is compatible, the government subsidizes labor below
the matching face and taxes it strictly between that face and $B^{\mathrm{tax}}$.
\end{theorem}

Theorem~\ref{a:initial} orders the settlement even when
the tax response changes sign. The positive cutoff $B^{\mathrm{tax}}$
governs the current tax. The negative first-best face, when it
exists, governs the side on which a free start lies. A distorted
target can be skipped at date zero even if entry satisfies a
first-order condition. Appendix~\ref{app:entry} proves the ordering
and Online Appendix~\ref{oa:wealth} studies entry and extreme
initial positions.

\subsubsection{Absorption and Separation at the First Best}\label{sec:fb}

For the rest of Section~\ref{sec:intervals} take $P$ strictly
positive. Each compatible wage then implies a constant negative
face by Theorem~\ref{prop:spending}. The first best makes it
particularly easy to distinguish a face that can be maintained
forever from one that can be reached from a different start.

Let $c_i$ solve $\gam c_i^\sigma(c_i+g_i)^{\chi}=1$ and put
$z_i=c_i^{-\sigma}$. A single asset position $A>0$ can finance
zero labor taxes in all states precisely when
\begin{equation}\label{eq:fbhole}
        g_i=A(1-q_i),\qquad q_i=\beta(Pz)_i/z_i
                      \quad\text{for every }i .
\end{equation}
Thus all the prices must fall below par and all ratios
$g_i/(1-q_i)$ must coincide. Equivalently, in the two-state
notation of Section~\ref{sec:binary}, $P_{HL}=b_*$ in
\eqref{eq:cut}. The common face $B^{\mathrm{FB}}=-A$ attains the first best.
At $B_0=B^{\mathrm{FB}}$ even a government free to choose the first promise
keeps that face forever, since every period attains its unconstrained
optimum.

Can a government with fewer assets jump past this position?
Let $c_i^0$ balance the current budget, $H_i(c_i^0)=0$, and
write $L(c)$ for the vector with entries $\gam(c_i+g_i)^{1+\chi}$.
Define $G$ by
\begin{equation}\label{eq:balancetest}
 G=\beta P(\Id-\beta P)^{-1}[L(c)-L(c^0)] .
\end{equation}
Here $c$ is the first-best vector in \eqref{eq:fbhole}. Under a balanced budget the household works less. The vector $G$ values
the resulting future reduction in labor disutility, in units of $L$.

\Needspace{8\baselineskip}
\begin{proposition}[Separation at the first best]\label{prop:separator}
Suppose \eqref{eq:fbhole} holds and the initial promise is free.
If $B_0<B^{\mathrm{FB}}$, then $B_t<B^{\mathrm{FB}}$ on every history. Equality is
absorbing. If in addition $G\ge L(c^0)-L(0)$ componentwise,
then on every supported history
\begin{equation}\label{eq:fbside}
  \operatorname{sgn}(B_t-B^{\mathrm{FB}})=\operatorname{sgn}(B_0-B^{\mathrm{FB}})
             \qquad(t\ge1).
\end{equation}
In particular, for fixed $g,\gam,\sigma,\chi$ the conclusion holds for every positive $P$ satisfying
\eqref{eq:fbhole} whenever
\begin{equation}\label{eq:patientfb}
 \beta\ge\frac{K}{K+\Delta},\qquad
 K=\max_i[L_i(c_i^0)-L_i(0)],\quad
 \Delta=\min_i[L_i(c_i)-L_i(c_i^0)]>0.
\end{equation}
The test in \eqref{m:barrier} is an alternative sufficient condition.
\end{proposition}

This \emph{hole} is a single debt level that cannot be hit or
crossed in finite time from either side. It carries its own
stationary law. Convergence without a hit is possible. No open
gap in the support is implied. With an inherited promise compare
$Y_0$ with $z_i(B^{\mathrm{FB}}+g_i)$ to determine the side from date one.
The financing equations alone settle the lower side. The extra
comparison rules out a jump from a nonnegative settlement
(Appendix~\ref{app:separation}).

\subsubsection{Attraction, Repulsion and Multiple Targets}\label{sec:attraction}

Separation concerns finite histories. Attraction concerns how the
distance to a target changes over many dates. A government that
can never hit a target can still converge to it.

Let $P$ be positive with invariant row $\pi$ and suppose there
is at least one compatible wage. Order the targets by increasing
$\theta^\circ$. The
settlements $y_i^\circ$ then increase strictly in every state.
The faces increase strictly too, since
$B^\circ=y_i^\circ/[\beta(Pz^\circ)_i]$ is negative and
$z^\circ$ increases. Add $-\infty$ and $+\infty$ as exterior
settlements. An open interval consists of pairs $(i,Y)$ between
successive endpoints evaluated in state $i$. It is
\emph{preserved} if all optimal plans starting in it remain
there on every supported history.

Proposition~\ref{a:shape} preserves all intervals with a finite
upper endpoint, including the interval below the lowest target.
A government in one of these intervals cannot enter an endpoint
in finite time.

\paragraph{The local test.}
For a small
settlement gap $E_t=Y_t-y_i^\circ$ in state $i$, write
\begin{equation}\label{m:localmain}
 Y_{t+1,j}-y_j^\circ=M_{ij}E_t+O(|E_t|^{1+\eta}),\qquad
 \psi=\sum_i\pi_i\sum_jP_{ij}\log M_{ij}.
\end{equation}
Here $\psi$ averages the log change in distance using the
physical transition frequencies $\pi_iP_{ij}$. These are the
frequencies relevant for a realized path, even though the shadow
cost is a martingale under $\Qq$. The coefficients $M_{ij}>0$ and $\eta>0$ apply to all choices
of the optimal continuation. Online Appendix~\ref{m:local}
derives them by measuring the least second-order cost of changing
the inherited settlement. In particular it gives a finite system
for $M$ in \eqref{m:dual}--\eqref{m:resp}.

An endpoint attracts if, as the gap shrinks, the probability
of staying nearby and converging tends uniformly to one.
At a returning endpoint, a visit to a sufficiently small
neighborhood ends almost surely. A finite endpoint attracts
when $\psi<0$ and has finite mean return time when $\psi>0$.
At $\psi=0$ a nonconstant first-order shadow response implies
an infinite mean duration. If all responses equal one, higher
orders decide each side (Online Appendix~\ref{m:many}).
For infinite endpoints use Section~\ref{b:ends}, including
Section~\ref{b:graphbody}, with attraction meaning escape.

\Needspace{15\baselineskip}
\begin{theorem}[Dynamics in a preserved interval]\label{m:manyclass}
In a preserved open interval, the two endpoints determine the
long-run outcome under $\Pp$. For a returning endpoint the mean
refers to the time it takes to leave its neighborhood.
\par\smallskip
\noindent\begin{minipage}{\linewidth}
\normalfont\small\singlespacing
\setlength{\tabcolsep}{2pt}\renewcommand{\arraystretch}{1.2}
\begin{tabularx}{\linewidth}{@{}l*{3}{>{\centering\arraybackslash}X}@{}}
\toprule
&\multicolumn{3}{c}{Upper endpoint}\\
\cmidrule(l){2-4}
Lower endpoint & Finite mean & Infinite mean & Attracting\\
\midrule
Finite mean   & Interior stationary law & Null recurrence & To upper end\\
Infinite mean & Null recurrence & Null recurrence & To upper end\\
Attracting    & To lower end & To lower end & Either endpoint\\
\bottomrule
\end{tabularx}
\end{minipage}
\par\smallskip
If either endpoint attracts, the settlement approaches an
attracting endpoint almost surely. Each attracting endpoint has
positive probability from every start. At a finite target,
approach means $Y_t-y_{i_t}^\circ\to0$. At an infinite endpoint
it means escape.

If both ends return, the path visits a compact subset of the
interval and arbitrarily small neighborhoods of both ends
infinitely often almost surely. A stationary probability inside
the interval exists exactly when both means are finite.
Then the one-date laws and expected occupation measures are
tight in the interval, as are realized occupation measures almost
surely. All occupation limits are stationary. Under null recurrence,
the frequency of visits to any compact subset of the interval
tends to zero almost surely and in expectation.
\end{theorem}

A stationary probability in a bounded interval leaves the
constant-tax plans at its boundaries as additional stationary
laws. By Online Appendix Proposition~\ref{m:finiteprice}, debt takes infinitely
many values in every ergodic component in the open interval.
If all intervals are preserved, their interior ergodic laws and
the target laws exhaust the possibilities.

Above the highest target a crossing can occur only once into
a lower interval or onto a target. Thereafter the corresponding
result applies. A sufficient condition for preserving this top
interval is $w^\circ\ge1/(1+\chi)$ at its lower endpoint and the
inequalities in \eqref{m:barrier}. Without preservation the
local tests alone do not establish stationary existence in the
top interval.

\subsubsection{Two-State Economies}\label{sec:binary}

With two public states and two distinct spending levels $g_H>g_L$,
one equation does two jobs. Its roots identify the compatible wages
from Section~\ref{sec:secondbest}. Between roots its sign selects
the endpoint approached under $\Pp$ below the highest target.
Write $G=g_H/g_L$,
$\omega=\chi/\sigma$ and $\kappa=(1-\beta)/\beta$.

At a common wage let $t=\ell_H/\ell_L$. This ratio runs from
$1$ to $G$ as the wage falls from infinity to zero. Thus larger
$t$ corresponds to a larger shadow cost. Put
\begin{equation}\label{m:binaryratio}
 c_H=\frac{g_H-tg_L}{t^{1+\omega}-1},\quad
 c_L=t^\omega c_H,\quad
 u=\frac{t c_H^{1-\sigma}}{\gam(c_H+g_H)^{1+\chi}},\quad
 D_x=\frac{t^x-1}{t-1}.
\end{equation}
The government's two budgets at a common face require
\begin{align}
 F(t)&=S_L(1-q_H)-S_H(1-q_L)
      =\beta(S_L-S_H)[\kappa-T(t)]=0,\label{m:binaryF}\\
 T(t)&=\frac{D_\chi
 [P_{LH} t+P_{HL} t^{-\chi}-u(P_{LH}+P_{HL} t^{\omega-\chi})]}
 {1+uD_\omega}.\nonumber
\end{align}
Here $S_L>S_H$ and $q_L>\beta>q_H$. Thus the root gives the
unique face $B^\circ=S_H/(1-q_H)$ for this wage, even when
$q_L=1$. For an unbounded interval above the highest target,
the index $\Lambda$ defined in \eqref{b:positiveparameter}
measures log growth of large positive settlements.

\Needspace{7\baselineskip}
\begin{theorem}[Two-state classification]\label{m:binarymain}
Let $T_{\max}=\sup_{1<t<G}T(t)$.
\begin{enumerate}[label=\textup{(\roman*)},leftmargin=2.5em]
\item A stationary probability exists precisely if
$\beta>1/(1+T_{\max})$, or if equality holds and the supremum
is attained in $(1,G)$. Each root of $T=\kappa$ gives a
different constant-face ergodic law. Every stationary probability
is a mixture of these laws.
\item On every optimal tree the realized path almost surely
approaches a target or escapes to an infinite settlement.
In an open interval with a finite upper target, $F>0$ selects the lower
end and $F<0$ the upper end almost surely under $\Pp$.
\item If a highest target exists and the interval above it
is preserved, this target attracts from above. Positive escape also has positive
probability from every start in this interval exactly when
$\Lambda>0$.
\end{enumerate}
\end{theorem}

\Needspace{13\baselineskip}
In Theorem~\ref{m:binarymain}(ii) both ends have positive
pricing probability. Only one is selected under $\Pp$.

\par\smallskip
\noindent\begin{minipage}{\linewidth}
\normalfont\small\singlespacing
\setlength{\tabcolsep}{4pt}\renewcommand{\arraystretch}{1.2}
\begin{tabularx}{\linewidth}{@{}llX@{}}
\toprule
Test & Interpretation & Implication under $\Pp$\\
\midrule
$F>0$ & Lower end selected & Asset escape below the first root,
otherwise convergence to the lower target\\
$F<0$ & Upper end selected & Convergence to the upper target\\
\midrule
$F'(t^\circ)>0$ & Rising crossing & Attraction from both sides\\
$F'(t^\circ)<0$ & Falling crossing & Repulsion from both sides\\
$F'(t^\circ)=0$ & Multiple root & Polynomial convergence from an
attracting side if the target is never hit\\
\bottomrule
\end{tabularx}
\end{minipage}
\par\smallskip
At a simple root $\psi$ has the sign opposite to $F'(t^\circ)$.
Online Appendices~\ref{m:local} and~\ref{m:binary} give the proof.

Which sign will the tax have? Let $r_*=z_H(1)/z_L(1)$
and let $w_0$ be the unique wage giving $S_L=0$. Put
\begin{equation}\label{eq:cut}
 b_*=\frac{(G-1)\kappa-GP_{LH}(r_*-1)}{1-1/r_*},\qquad
 b_U=\frac{\kappa(G-1)}{1-G^{-\chi}} .
\end{equation}

\begin{corollary}[The sign of the tax]\label{prop:region}
If $P_{LH}+P_{HL}>\kappa/\chi$, there is a compatible wage at which
the tax has the sign of $P_{HL}-b_*$. If $P_{HL}\ge b_U$, there
is exactly one compatible wage. In this range its tax rises
strictly with $P_{HL}$ if $q_L(w_0)<1$, falls strictly if
$q_L(w_0)>1$ and is constant at equality.
\end{corollary}

\begin{figure}[!t]
\centering\singlespacing
\includegraphics[width=\linewidth]{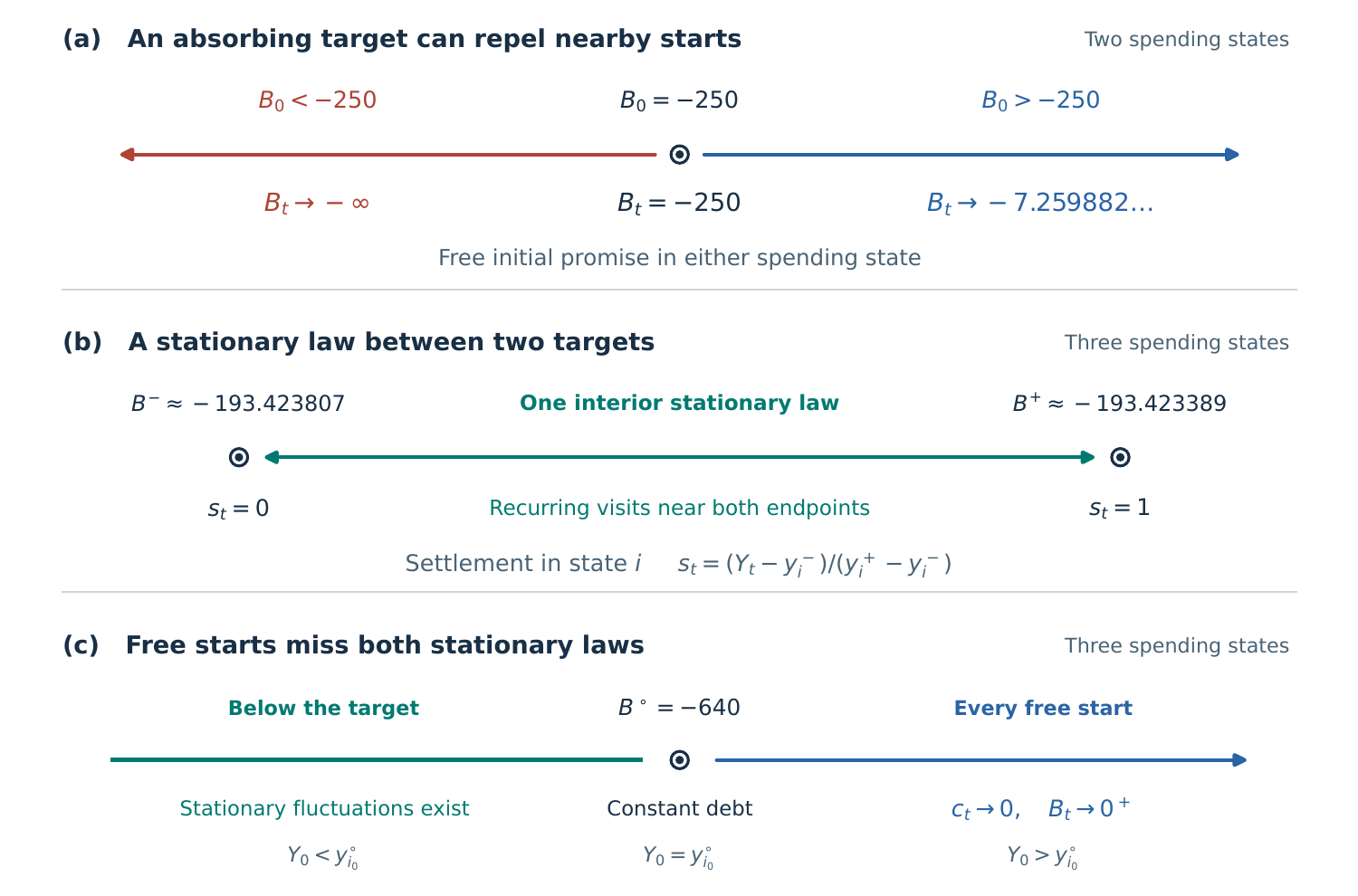}
\captionsetup{font=small}
\caption{Selection and Attraction with Compatible Wages.
The arrows summarize Proposition~\ref{syn:fixed} and Online Appendix Propositions
\ref{prop:band} and~\ref{prop:onewage}, respectively.
Panel (a) varies the initial face with a free promise.
In (b) the numbers at the endpoints are faces. The horizontal
coordinate measures the fraction of the state-specific settlement
interval below $Y_t$. It depicts no density. In (c) inherited
plans can sustain either stationary law, while every free start
lies above the settlement target. The diagrams give theoretical
outcomes without a time scale.}
\label{fig:selection}
\end{figure}

Online Appendix~\ref{oa:cases} gives conditions for uniqueness
and multiplicity and studies the effect of a third spending level.

\phantomsection\label{sec:selection}
\paragraph{Selection from initial debt.}
In Figure~\ref{fig:selection}(a) the government can finance
all purchases without labor taxes at $B^{(1)}=-250$. The other
target, $B^{(2)}\simeq-7.259882$, requires a positive tax.
Even a small change in initial wealth can keep the government
away from the first best.

\begin{proposition}[A change in initial wealth]\label{syn:fixed}
For either initial spending state in \eqref{syn:250}, with a
free initial promise, every Ramsey plan satisfies almost surely
\[
 \begin{array}{lll}
 B_0<-250 &\Longrightarrow& B_t\longrightarrow-\infty,\\
 B_0=-250 &\Longrightarrow& B_t=-250\quad\text{at every date},\\
 B_0>-250 &\Longrightarrow& B_t\longrightarrow B^{(2)}.
 \end{array}
\]
With an inherited promise compare $Y_0$ to $-249$ in the low
state or $-2091$ in the high state. The same three conclusions
hold, with constancy at equality starting at date one.
\end{proposition}

Appendix~\ref{app:selectioncheck} verifies separation. Online
Appendix~\ref{m:thirdlevel} proves the limits. Table~\ref{tab:rates}
reports the corresponding returns.

In panel (b) two constant faces only $.000418$ apart enclose
a unique atomless stationary law. From inside the interval debt
visits both ends arbitrarily closely. In (c) a constant face of
$-640$ coexists with a stationary law of unbounded asset support,
yet $c_t\to0$ and $B_t\to0^+$ almost surely from every free start
(Online Appendix~\ref{oa:cases}).

\subsection{Economies without Compatible Wages}\label{b:ends}
\subsubsection{The Nine Regimes}\label{b:regimes}

Without a compatible wage, \eqref{b:twolaws} gives finite paths
into both tails. Table~\ref{b:phasetable} classifies what happens
after a visit under $\Pp$.

Call $Y_t\to+\infty$ \emph{positive escape}. Then
$X_t,\lambda_t\to+\infty$, $c_t\to0$, $\tau_t\to1$ and
$B_t\to0$ through positive values. On \emph{asset escape},
$Y_t,X_t,B_t\to-\infty$, $c_t\to\infty$, $\lambda_t\to0$,
$\tau_t\to-\infty$ and $q_t\to\beta$.

\Needspace{9\baselineskip}
\begin{theorem}[Long-run outcomes without a compatible wage]
\label{b:classification}
Suppose $P$ is strictly positive, spending is nonconstant,
there is no compatible wage and $V>0$ (equivalently,
$H^-$ is nonconstant).
The following conclusions hold under $\Pp$ for every unrestricted
Ramsey plan from every finite start, whether the initial promise
is free or inherited.
\begin{enumerate}[label=\textup{(\roman*)},leftmargin=2.5em]
\item If $\Lambda>0$ or $m_*<0$, escape occurs almost surely.
Positive escape has positive probability exactly when $\Lambda>0$.
Asset escape has positive probability exactly when $m_*<0$.
\item Otherwise a bounded settlement interval is visited
infinitely often almost surely, as is each remote half-line
at every fixed distance.
\item A stationary probability on finite inherited plans exists
exactly when $\Lambda<0$ and $m_*>2$. Then the one-date laws from
each fixed plan are uniformly tight. Expected and almost surely
realized occupation measures are tight, with only stationary
subsequential limits. In every other case, the fraction of dates
in any bounded settlement interval tends to zero almost surely
and in expectation.
\end{enumerate}
\end{theorem}

At $\Lambda=0$ log settlement still fluctuates. For
$0\le m_*\le2$, spells of large assets can last an infinite
time on average even though each ends almost surely. If both
ends return and either mean is infinite, we call the outcome
\emph{null recurrence}. The proof uses pricing probabilities
to establish access to the tails and physical return times to
control the time spent there (Online Appendices~\ref{b:laws}--\ref{b:occupation}).

Every region of Figure~\ref{b:phasefig} can occur. In fact,
for any prescribed asset index, any sign of $\Lambda$ is
possible, including zero. Proposition~\ref{b:attainable} in
the Online Appendix establishes this with three spending
levels, fixed unconditional probabilities and transition
rows arbitrarily close to independence. Each strict region of
Figure~\ref{b:phasefig} contains an open set of economies.
This holds with $\beta=e^{-.05}$, $\chi=e^{.05}-1$ and
$\sigma\in[2,3]$, including the three spending levels
$(.1,.2,.3)$ in Corollary~\ref{an:phase}.

\subsubsection{The Two Return-Time Tests}\label{sec:tests}

Here $\pi$ is the invariant row of $P$ and $\E_i$ averages
over successors with probabilities $P_{ij}$.

\paragraph{The asset end.}

When the government holds large assets, consumption is
high and its \emph{change} matters. To see how a spending shock affects consumption, put
\[
 D=\sigma+\chi,\quad
 A_0=1+\frac{\sigma}{(1+\chi)(1-\beta)},\quad
 \Xi=\gam (1+\chi)\left[\frac{\beta}{1-\beta}+A_0^2\right].
\]
At a common high wage, how far apart are the statewise faces?
Their leading differences are proportional to the differences
in a vector comparing current with expected discounted spending,
\begin{equation}\label{b:innovation}
 H^-=\frac{\gam\sigma}{D\Xi}
       \left[\frac{\chi}{1-\beta}g-(1+\chi)(\Id-\beta P)^{-1}g\right].
\end{equation}
The superscript on $H^-$ identifies the asset end.
Measure the shadow cost in consumption units by
$s_t=[D/((1+\chi)^2\gam(d+\theta_t))]^{1/D}$. For $t\ge1$ as
$Y_t\to-\infty$, $c_t=s_t+O(1)$ and
\[
 s_{t+1,j}-s_t=H^-_j-(PH^-)_i+o(1),\qquad
 -B_t\sim\frac{\gam}{1-\beta}s_t^{1+\chi+\sigma}.
\]
The leading innovation has zero physical mean. A smaller drift
can still have a large cumulative effect because a visit to
scale $s$ can last of order $s^2$ dates. Define $V$ and $C$,
and when $V>0$ define $m_*$, by
\begin{equation}\label{b:index}
\begin{aligned}
 V&=\sum_i\pi_i\operatorname{Var}_i H^-,\qquad
 C=\sigma\sum_i\pi_i\operatorname{Cov}_i((\chi/D) g-A_0 H^-,H^-),\\
 m_*&=2C/V-D.
\end{aligned}
\end{equation}
The covariance measures how much the relative promises used
for pricing rise with the innovation in $s$. A larger exposure
strengthens the tendency to return. After adjusting for the
current public state, the drift of $s^m$ has leading term
$m(m-m_*)V s^{m-2}/2$ when this coefficient is nonzero.

With strictly positive transitions, $V>0$ is equivalent to
nonconstant $H^-$. In that case the logarithm of the asset
scale has drift of sign opposite to $m_*$ when $m_*\ne0$,
whereas the drift of the squared scale changes sign at $2$,
after correcting for the current public state. The first threshold governs
escape and the second governs the mean time away
(Online Appendix Proposition~\ref{b:assettest}).

\paragraph{The low-consumption end.}

At a large positive settlement $Y_t=y$, the government issues
a positive face. In successor state $j$, consumption absorbs
a fraction of that face which tends to $t_{ij}\in(0,1)$.
To compute the fractions, put $f_j=(a+d)\gam (1+\chi) g_j^{\chi}$ and
$G(t)=t^{1+a}(1-t)^{-a}$. Form the row means
\[
 A_i^+=\E_i t_{ij}^{-\sigma},\qquad
 J_i^+=\E_i[f_j t_{ij}+\xi_jG(t_{ij})].
\]
The shares and weights are the unique solution with
$0<t_{ij}<1$ and $\xi_i>0$ to
\begin{align}
 \xi_i&=\beta^{1+a}(A_i^+)^a J_i^+,\label{b:contactmain}\\
 f_j t_{ij}+\xi_jG(t_{ij})\left(1+\frac{a}{1-t_{ij}}\right)
   &=(1+a)t_{ij}^{-\sigma}J_i^+/A_i^+.\nonumber
\end{align}
The weight $\xi_i$ measures the extra cost of producing goods
for private consumption when the government must already
produce $g_j$ in each state. At large $y$ this discounted
excess, in the units of \eqref{b:totalexcess}, is approximately
$\xi_i y^{-a}$. To see how the settlement changes, set
\begin{equation}\label{b:positiveparameter}
 r_{ij}^+=\frac{t_{ij}^{-\sigma}}{A_i^+},\qquad
 R_{ij}=\frac{r_{ij}^+(1-t_{ij})}{\beta},\qquad
 \Lambda=\sum_i\pi_i\E_i\log R_{ij}.
\end{equation}
The relative promise $\lambda_{t+1,j}/\E_t\lambda_{t+1}$
tends to $r_{ij}^+$. After deducting the share used for
consumption, the ratio $Y_{t+1,j}/Y_t$ tends to $R_{ij}$.
Thus $\Lambda$ measures average log growth near this end.
A positive value favors further declines in consumption.

\Needspace{11\baselineskip}
The tests below select the row and column of
Table~\ref{b:phasetable}. Return means leaving a sufficiently
remote tail under $\Pp$.

\par\smallskip
\noindent\begin{minipage}{\linewidth}
\normalfont\small\singlespacing
\setlength{\tabcolsep}{3pt}\renewcommand{\arraystretch}{1.25}
\begin{tabular*}{\linewidth}{@{\extracolsep{\fill}}lcc@{}}
\toprule
Outcome at the indicated end & Large assets & Low consumption\\
\midrule
Certain return, finite mean time   & $m_*>2$ & $\Lambda<0$\\
Certain return, infinite mean time & $0\le m_*\le2$ & $\Lambda=0$\\
Positive probability of escape & $m_*<0$ & $\Lambda>0$\\
\bottomrule
\end{tabular*}
\end{minipage}
\par\smallskip
In the last row the probability of escape through that end
approaches one as the initial settlement moves farther into
the tail. At $\Lambda=0$, positive transitions and nonconstant
spending ensure that log increments still vary after removing
the public state effect (Online Appendix Lemma~\ref{b:variation}
and Proposition~\ref{b:positive}).

\phantomsection\label{b:graphbody}With no compatible wage the
return-time criterion holds on every finite irreducible chain,
including periodic chains. If $V=0$, $m_*$ is undefined.
With missing transitions, $\Lambda=0$ can permit even two-way
escape. Online Appendix~\ref{oa:returntests} gives the alternative
tests, examples and a shortcut for two-state and independent draws.

\subsubsection{Stationary Distributions and Their Moments}\label{sec:moments}

The upper left cell of Table~\ref{b:phasetable} is the only
stationary region under Theorem~\ref{b:classification}. A finite
mean duration of excursions does not ensure that their sizes
have finite means. How much debt risk can a stationary law carry?

\begin{proposition}[Fluctuations and moment cutoffs]
In the stationary region\label{b:stationary} of Theorem~\ref{b:classification},
every ergodic component gives positive probability to both
\[
 \{B<-M,\ 0<\lambda<1/M\}\quad\text{and}\quad
 \{0<B<1/M,\ \lambda>M\}
\]
for every $M>1$. Let $\kappa_+>0$ be the unique positive
exponent at which the matrix $(P_{ij}R_{ij}^{\kappa_+})$
has spectral radius one. In every stationary law the upper
moment cutoffs for $|B|,\lambda$ and period cost $U$ are
respectively
\[
 \frac{m_*-2}{1+\chi+\sigma},\qquad
 \frac{\kappa_+}{1+a},\qquad
 \min\{\kappa_+,(m_*-2)/(1+\chi)\}.
\]
Each positive moment is finite precisely below its cutoff.
\end{proposition}

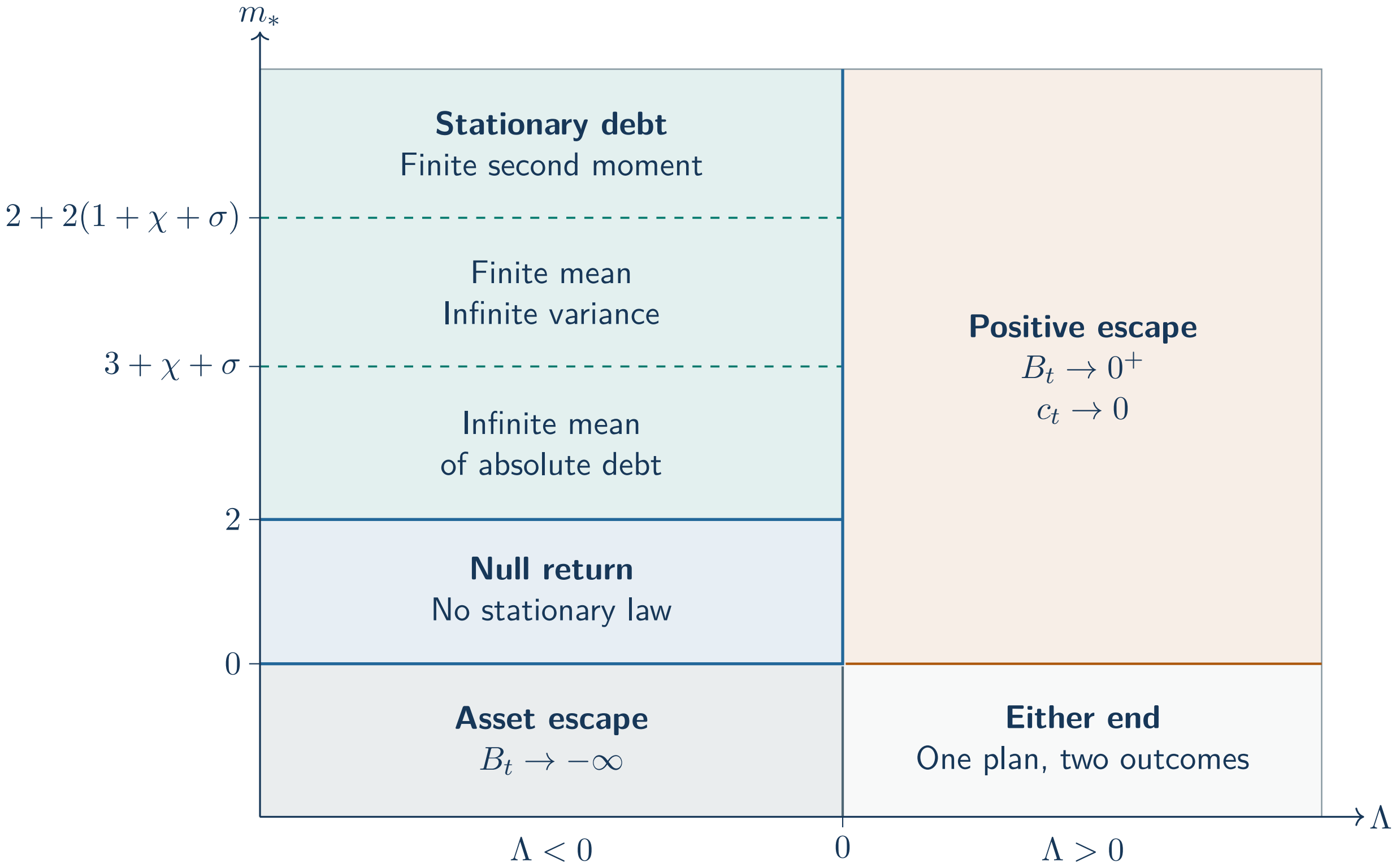
\begin{figure}[!ht]\singlespacing
\centering
\definecolor{phaseNavy}{RGB}{23,55,88}
\definecolor{phaseBlue}{RGB}{34,103,153}
\definecolor{phaseTeal}{RGB}{4,121,109}
\definecolor{phaseGold}{RGB}{172,87,12}
\definecolor{phaseGray}{RGB}{80,103,117}
\begin{tikzpicture}[x=.070\linewidth,y=.062\linewidth,
   every node/.style={font=\small\sffamily,text=phaseNavy,align=center,
                       inner sep=1.5pt}]
 \fill[phaseTeal!11] (0,3.40) rectangle (5.90,8.55);
 \fill[phaseBlue!11] (0,1.75) rectangle (5.90,3.40);
 \fill[phaseGold!10] (5.90,1.75) rectangle (10.75,8.55);
 \fill[phaseGray!12] (0,0) rectangle (5.90,1.75);
 \fill[phaseGray!4] (5.90,0) rectangle (10.75,1.75);
 \draw[phaseGray!70,line width=.45pt] (0,0) rectangle (10.75,8.55);
 \draw[phaseTeal,dashed,line width=.68pt] (0,5.15)--(5.90,5.15);
 \draw[phaseTeal,dashed,line width=.68pt] (0,6.85)--(5.90,6.85);
 \draw[phaseBlue,line width=1pt] (0,3.40)--(5.90,3.40);
 \draw[phaseBlue,line width=1pt] (0,1.75)--(5.90,1.75)--(5.90,8.55);
 \draw[phaseGold,line width=.8pt] (5.93,1.75)--(10.75,1.75);
 \draw[phaseGray,line width=.8pt] (5.90,0)--(5.90,1.72);
 \draw[->,phaseNavy,line width=.6pt] (0,0)--(0,8.98);
 \draw[->,phaseNavy,line width=.6pt] (0,0)--(11.18,0);
 \node[anchor=south] at (0,8.98) {$m_*$};
 \node[anchor=west] at (11.18,0) {$\Lambda$};
 \foreach \y in {1.75,3.40,5.15,6.85}
   \draw[phaseNavy] (-.11,\y)--(0,\y);
 \node[anchor=east] at (-.14,1.75) {$0$};
 \node[anchor=east] at (-.14,3.40) {$2$};
 \node[anchor=east] at (-.14,5.15) {$3+\chi+\sigma$};
 \node[anchor=east] at (-.14,6.85) {$2+2(1+\chi+\sigma)$};
 \draw[phaseNavy] (5.90,-.12)--(5.90,0);
 \node[anchor=north] at (5.90,-.17) {$0$};
 \node[anchor=north] at (2.95,-.17) {$\Lambda<0$};
 \node[anchor=north] at (8.33,-.17) {$\Lambda>0$};
 \node at (2.95,7.7) {\textbf{Stationary debt}\\Finite second moment};
 \node at (2.95,6.0) {Finite mean\\Infinite variance};
 \node at (2.95,4.275) {Infinite mean\\of absolute debt};
 \node at (2.95,2.575) {\textbf{Null return}\\No stationary law};
 \node at (2.95,.875) {\textbf{Asset escape}\\$B_t\to-\infty$};
 \node at (8.33,5.12) {\textbf{Positive escape}\\$B_t\to0^+$\\$c_t\to0$};
 \node at (8.33,.875) {\textbf{Either end}\\One plan, two outcomes};
\end{tikzpicture}
\captionsetup{font=small}
\caption{Long-Run Debt and Stationary Moments. The axes are the
indices in \eqref{b:positiveparameter} and \eqref{b:index} under
the hypotheses of Theorem~\ref{b:classification}. Null return includes
$m_*\in\{0,2\}$ for $\Lambda\le0$ and $\Lambda=0$ for $m_*\ge0$.
At $\Lambda=0$ and $m_*<0$ there is only asset escape.
At $m_*=0$ and $\Lambda>0$ there is only positive escape.
Each dashed threshold belongs to the region below it.
Spacing is schematic.}
\label{b:phasefig}
\end{figure}

The subtraction of two in the first cutoff reflects the duration
of an excursion. Starting from a fixed band at the asset end,
the chance of reaching scale $R$ before leaving the region is
of order $R^{-m_*}$. But after reaching $2R$, the expected
number of dates spent above $R$ is of order $R^2$. The resulting
stationary tail in consumption units is of order $R^{2-m_*}$.
Figure~\ref{b:phasefig} shows where the first two debt moments
cease to exist. With identical rows of $P$ under these hypotheses,
even mean period cost and mean marginal utility are infinite
by Corollary~\ref{b:iidmoments} in the Online Appendix. From any
fixed finite starting condition the expected discounted cost
is still finite.

Online Appendix Corollary~\ref{b:coverstationary} gives the
coverage horizon an exponential tail even when mean household
debt is infinite.

\paragraph{Uniqueness.}
Theorem~\ref{b:classification} leaves open the number of
components. A sufficient condition for uniqueness
in the stationary region is that each $(i,Y)$ has a unique
optimal continuation and each successor settlement is
nondecreasing in $Y$. Then the one-date laws converge weakly
from any fixed start and the sample occupation measures converge
almost surely. Strictly increasing settlement maps additionally
give an atomless settlement distribution. The proof in Online
Appendix~\ref{b:unique} runs the public chain backward and
uses the order of the maps to identify the stationary
distribution function. The same argument applies inside a
preserved interval under the conditions of
Theorem~\ref{b:uniquethm}. Theorem~\ref{b:nearthm} verifies
strict order in a neighborhood of constant spending. The
annual example in Online Appendix~\ref{an:draws} verifies uniqueness
even with large shocks.

\paragraph{What a long sample can reveal outside the stationary region.}
The absence of a stationary law has implications even for
averages of bounded variables. Let $n_t$ be the shortest horizon
for which the minimum in \eqref{a:cover} covers $B_t^-$.
Let $F_T$ be the fraction of
dates $0\le t<T$ with $Y_t>0$. Write
$\overline{\mathcal D}^{+}=-\sum_i\pi_i\E_i\log r^+_{ij}$,
the limiting average dispersion at low consumption.

\Needspace{6\baselineskip}
\begin{proposition}[Returns and earnings coverage in long samples]
\label{b:longsample}
Under Theorem~\ref{b:classification}, suppose there is no stationary
probability. On every optimal tree, almost surely under $\Pp$,
for every fixed horizon $n\ge0$,
\begin{equation}\label{b:sampleprice}
 \frac1T\sum_{t<T}\ind_{\{n_t\le n\}}=F_T+o(1),\qquad
 \bar r_T=\rdisc-
 [\overline{\mathcal D}^{+}+(1+a)\Lambda]F_T+o(1).
\end{equation}
On escape $F_T$ tends to one at the positive end and zero at
the asset end. Under null return,
\[
 \begin{array}{c|c}
  \Lambda<0\ \text{or}\ (\Lambda=0,\ m_*<1) & F_T\to0\\
  \Lambda=0,\ m_*>1 & F_T\to1\\
  \Lambda=0,\ m_*=1 & \liminf F_T=0,\quad\limsup F_T=1 .
 \end{array}
\]
\end{proposition}

Under null return a plan visits both extremes infinitely often.
Yet at $\Lambda=0$ and $m_*<1$, almost all dates in a long
sample require more than any given number of paychecks for
coverage. The average log return tends to $\rdisc$. For $m_*>1$
at the same $\Lambda$, current earnings suffice at almost all
dates and the average return is strictly lower. At equality
the average return has every limit point between these two
values. Online Appendix~\ref{b:nullfull} compares the lengths
of visits to the two ends.

\subsection{Public Information and Fiscal Outcomes}\label{sec:prices}

The wage test in Section~\ref{sec:which} and both return-time
tests in Section~\ref{sec:tests} use the transition
matrix of public \emph{states}. Can we replace it with a forecast
of future \emph{purchases}? Two states with the same purchases
can imply different future signals, hence different promises and
renewal prices. Even with only two spending levels the two-state
result in Theorem~\ref{m:binarymain} can then fail.

\Needspace{5\baselineskip}
\begin{proposition}[Common spending forecasts]\label{sig:main}
For any fixed $n\ge1$, there are economies with the same
preferences, discount factor $\beta=e^{-.05}$, spending vector and invariant
state probabilities in which the joint distribution of the
next $n$ purchases agrees at each public state. From one
common initial state, purchases are independent fair draws of
two values over the entire future in every economy. All
transition matrices are positive. By varying only the transition
probabilities for public signals one can obtain a unique
stationary law, null return, almost sure escape to either
specified end, or positive probabilities of escape to both ends.
\end{proposition}

Signals change which information households will have when
they next price the bond. Theorem~\ref{sig:all} in the Online
Appendix constructs these economies. Allowing discounting to
vary across families makes even the relative differences in
transitions arbitrarily small. Online Appendix~\ref{num:info}
illustrates a single signal in a three-state economy. In
Section~\ref{sim:regimes} we vary forecast precision while
holding the joint law of purchases fixed under a uniform
initial signal.

\paragraph{What recent states leave out.}
Even with finitely many public states, no fixed window of
recent states pins down bond prices in a fluctuating ergodic
law under positive transitions. A finite price support requires
a constant-tax target. With unbounded asset support, prices
can come arbitrarily close to $\beta$ after any feasible
finite sequence of states. Online Appendix~\ref{oa:memory}
gives both results and discusses missing transitions.

\FloatBarrier
\begingroup
\renewcommand{\textfraction}{0.10}
\renewcommand{\floatpagefraction}{0.78}
\captionsetup{font=small}
\section{Numerical Analysis}\label{sec:numerical}

We set the annual discount rate at $5\%$ ($\beta=e^{-.05}$)
and impose \eqref{a:cover} without exogenous bounds on debt,
prices or promises. We simulate under $\Pp$ and price under
$\Qq$. Online Appendix~\ref{oa:experiments} reports the methods
and numerical checks.

\subsection{Identifying Compatible Wages}\label{sim:identify}

Set $\sigma=3$, $\chi=1$ and $\gam=.5$. Each year, with equal
probabilities, we keep the state or redraw it from the invariant
row $\pi$. Thus $P=(\Id+\ind\pi)/2$. The two economies have
\[
\begin{aligned}
 \mathrm{M2}\qquad &g=(.26,.30),        &\pi&=(.5,.5),\\
 \mathrm{M3}\qquad &g=(.255,.28,.305),  &\pi&=(.32,.36,.32).
\end{aligned}
\]
At a proposed net wage $w$, solve $\gam c_i^\sigma(c_i+g_i)^{\chi}=w$
and set $z_i=c_i^{-\sigma}$, $q_i=\beta(Pz)_i/z_i$ and
$S_i=c_i-w(c_i+g_i)$. A positive transition matrix requires the
same face in every state. Since the highest spending state $H$ has
the largest $z_i$, we have $q_H<1$. Its budget pins down the face
$B=S_H/(1-q_H)$. All remaining budgets must hold at that face, so
we test for a common zero of
\[
     F_i(w)=S_i(1-q_H)-S_H(1-q_i),\qquad i\ne H .
\]

\begin{figure}[!htbp]
\centering\singlespacing
\includegraphics[width=\linewidth]{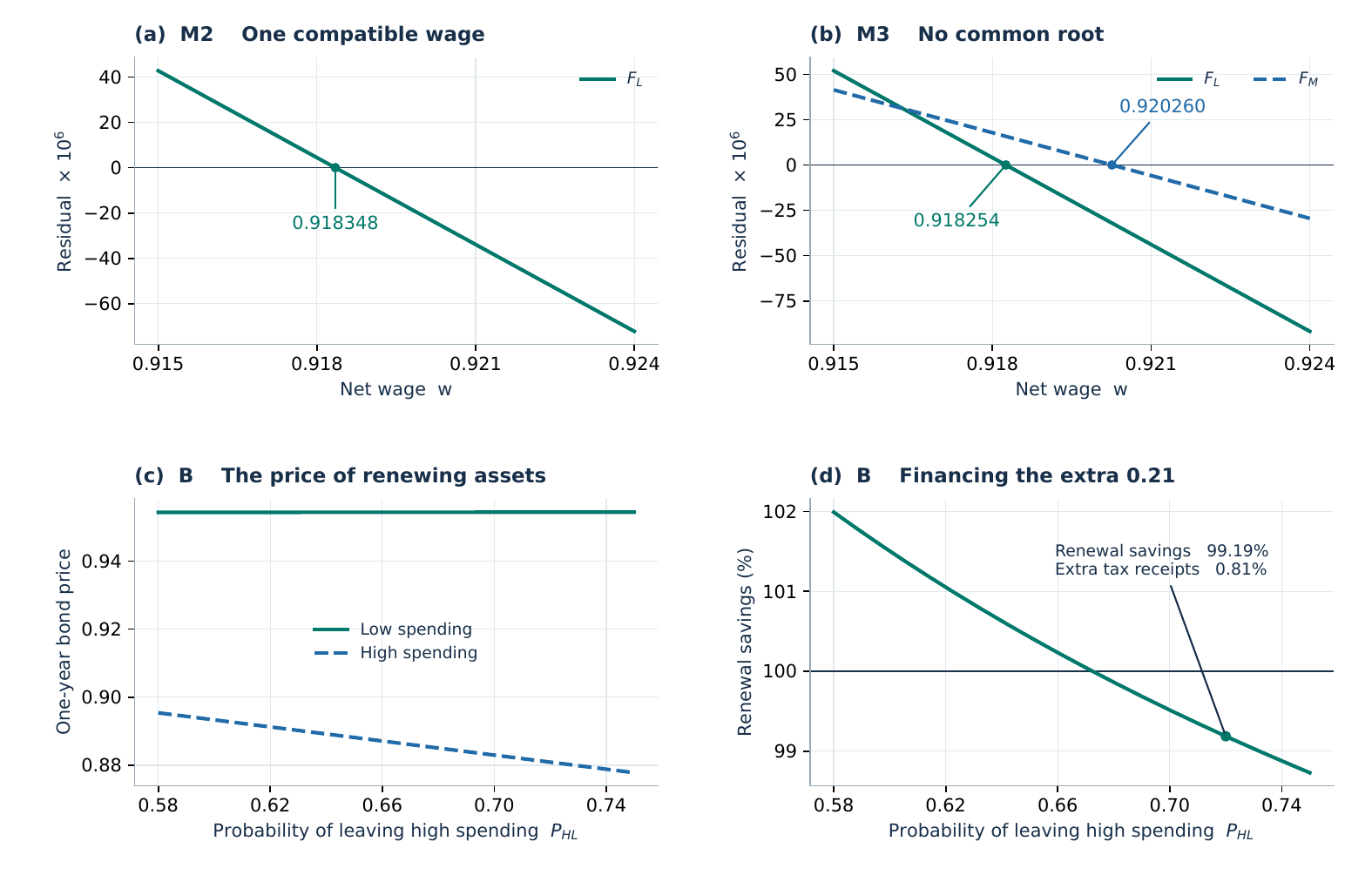}
\caption{Compatible Wages and Fiscal Insurance. Panels (a) and (b)
plot the budget residuals at low and, in M3, middle spending
against the net wage. Panels (c) and (d) use a separate family,
B, with $\sigma=1.5$, $\chi=.72$, $\gam\simeq1.41893$,
$g=(.14,.35)$ and $P_{LH}\simeq.02864436$. We recompute the
compatible plan at each $P_{HL}$. Panel (d) divides the saving on
asset renewal by the extra $.21$ of spending.}
\label{sim:compatfig}
\end{figure}

In Figure~\ref{sim:compatfig}(a) the M2 residual crosses zero
near $.918348$. Corollary~\ref{prop:region} gives
uniqueness since $P_{HL}=.25>b_U\simeq.05916$. In M3 the two
zeros in panel (b) are near $.918254$ and $.920260$. A global
argument rules out a common zero outside the plotted range as well.
The rows of $P$ differ, so the independent-draw test does not apply.
Here the budgets multiplied by $z_i$ would require
\[
 z_i^{2/3}-(w^2/\gam)z_i^2
     = B\big[(1-\beta/2)z_i-(\beta/2)\pi z\big]
\]
at three distinct promises. The strictly concave left side can
meet that line at most twice. This argument uses the particular
transition matrix of M3 (Online Appendix~\ref{oa:match}).

How much insurance does a constant tax provide? Panels (c) and (d)
vary the probability of leaving high spending in the B family of
Table~\ref{num:parameters}. The government receives the same
$A^g=-B^\circ$ goods in either state. It renews this position
more cheaply in the high state, when marginal utility is high
relative to its expected value next year. At $P_{HL}=.72$,
$A^g\simeq2.83605$ and $q_L-q_H\simeq.07344$. Equation
\eqref{a:financing} gives
\[
 g_H-g_L
   =\underbrace{(q_L-q_H)A^g}_{.20829}
    +\underbrace{\tau^\circ(\ell_H-\ell_L)}_{.00171}
   =.21 .
\]
Renewal savings pay for $99.19\%$ of the increase. Extra labor
tax receipts cover $0.81\%$ because hours rise at the same tax
rate. When the rate is negative, a larger subsidy bill can push
the renewal share above $100\%$. In economy A of
Table~\ref{num:parameters}, the labor tax is zero and assets
finance all purchases in each state.

\subsection{Debt Dynamics with and without Compatible Wages}\label{sim:debt}

M2 and M3 have the same stationary mean $.28$, standard deviation
$.02$ and third central moment zero. Centered purchases are an
eigenvector of either transition matrix with eigenvalue $1/2$, so
every lag-$h$ autocorrelation is $2^{-h}$. Yet the two spending
distributions have different supports. Figure~\ref{sim:matchfig}
shows why the difference is hard to detect from the initial debt
response.

\begin{figure}[!htbp]
\centering\singlespacing
\includegraphics[width=\linewidth]{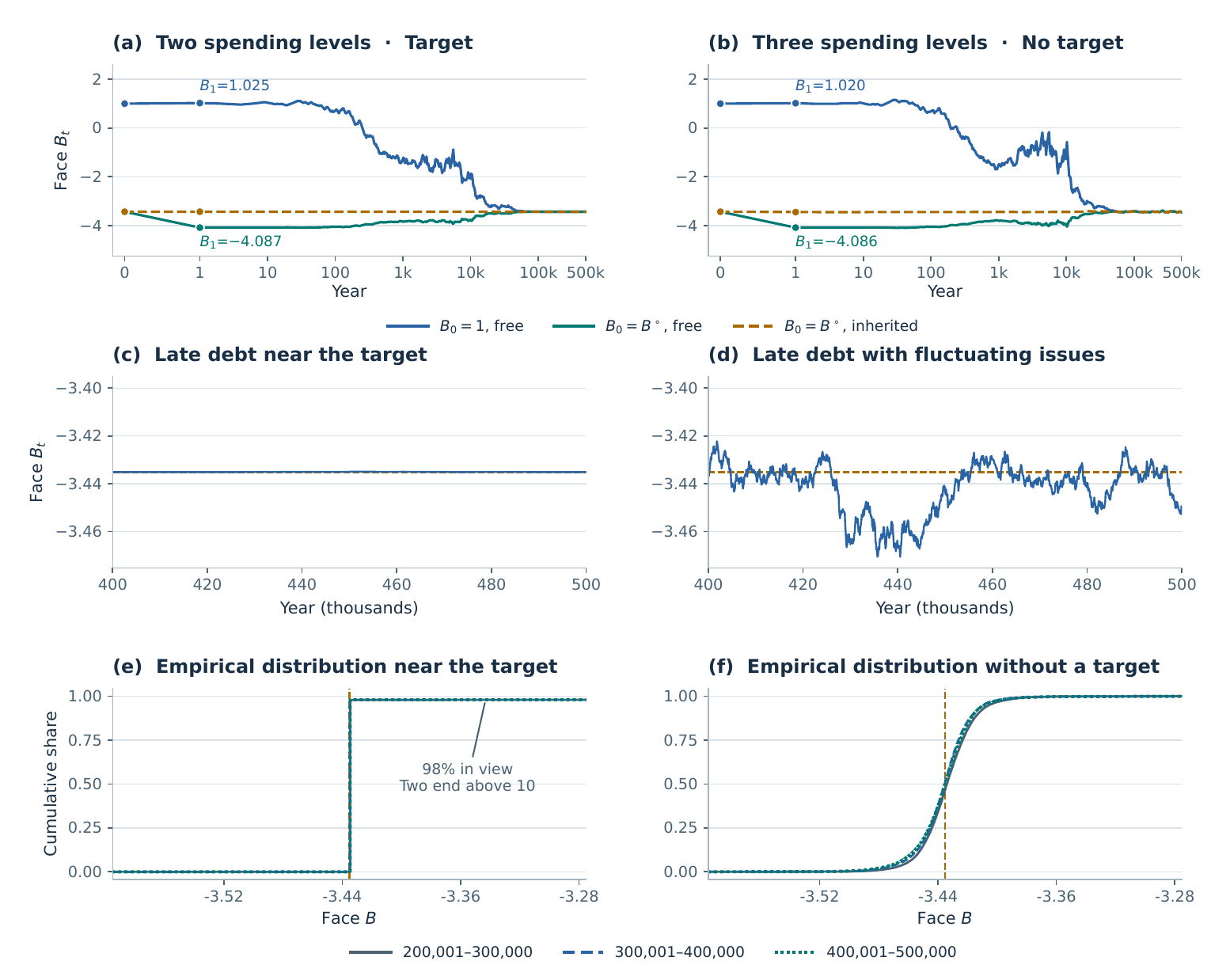}
\caption{Initial Promises and Debt Adjustment in M2 and M3. M2 is on
the left and M3 on the right. Panels (a) and (b) start at low
spending on prespecified history 0. Circles mark $B_0$ and $B_1$.
Time is logarithmic after year one. Both inherited runs use the
M2 target face and low-state promise. Panels (c)--(f) use a free
promise and $B_0=1$. The middle row samples history 0 every 100
years. Each empirical distribution in the last row pools all
annual faces from 100 histories over the indicated window. The
dashed reference in both lower rows is the M2 target.}
\label{sim:matchfig}
\end{figure}

As in Section~\ref{sec:entry}, compare two starts. In M2, inheriting both $B^\circ\simeq-3.43514$ and
$\lambda_0\simeq.74275249$ at low spending keeps the government
at the target by Theorem~\ref{prop:opt}. With the same face and a
free initial promise, the fitted initial tax rises from $8.17\%$ to
$19.97\%$, the bond price falls from $.95674$ to $.84167$ and the
government buys more assets, issuing $B_1\simeq-4.08677$.
Under the same free choice in M3, the issue is almost identical,
$-4.08571$, even though there is no target.

In M2 the sign test gives attraction from below and
$\Lambda\simeq-2.88434\times10^{-6}$ rules out escape above the
unique target. Debt converges almost surely by
Theorem~\ref{m:binarymain}, yet two of the 100 free starts at
$B_0=1$ still have $B>10$ after 500,000 years. Panel (e) retains
both histories (Online Appendix~\ref{oa:match}).

In M3, $V>0$, $m_*\simeq51.826$ and $10^6\Lambda\simeq-2.885$.
Theorem~\ref{b:classification} gives a stationary law with
unbounded asset support despite the narrow distribution in
panel (f). In the final 100,000 years the median within-history
standard deviations of debt are $.0000244$ in M2 and $.01313$
in M3. The small M2 dispersion is sensitive to the grid.

\subsection{Mapping the Nine Regimes}\label{sim:regimes}

To reproduce the three economies in the introduction and the
other six cells of Table~\ref{b:phasetable}, we keep $\chi=1$, $\gam=.5$ and $g=(.02,.08,1)$ throughout
a family denoted S, with $0<\eps<1$. The public state $(i,s)$ records the
current spending level and a forecast of next year's level.
The annual transition probabilities are
\[
 P_{(i,s),(j,k)}=\tfrac13\big[(1-\eps)\ind_{\{s=j\}}+\eps/3\big].
\]
A fresh signal $k$ is uniform. A random redraw of purchases can
agree with the forecast, so the forecast error rate is $2\eps/3$.
With a uniform initial signal, all future spending draws are
independent and uniform for every $\eps$. What changes is the
conditional distribution at the time of trade.

At a common wage, fixing $i$ fixes the primary surplus and the
promise. Changing $s$ changes the bond price, since the three
next-year promises differ. Thus a common face would have to be
zero. This would require zero surplus at three distinct spending
levels, impossible by Theorem~\ref{prop:spending}. All nine points
have strictly positive transitions and $V>0$. We can therefore
use the two tests in \eqref{b:index} and \eqref{b:positiveparameter}.

\begin{table}[!htbp]
\centering\singlespacing
\captionsetup{position=top,skip=7pt}
\caption{Parameterization of the Nine Regimes}
\label{sim:cells}
\small
\setlength{\tabcolsep}{4pt}
\renewcommand{\arraystretch}{1.21}
\begin{tabular*}{\linewidth}{@{\extracolsep{\fill}}lrrrrl@{}}
\toprule
\textbf{Cell} & $\sigma$ & $\eps$ & $m_*$ & $10^6\Lambda$
 & \textbf{Long-run outcome}\\
\midrule
S11 & $3$   & $.30000000$ & $25.441$ & $-112.922$ & Stationarity\\
S12$^\dagger$ & $2.5$ & $.04467684$ & $5.200$ & $0$ & Null recurrence\\
S13 & $2$   & $.12000000$ & $11.514$ & $10.604$ & Vanishing consumption\\
\addlinespace[3pt]
S21 & $4$   & $.03930000$ & $1.277$ & $-4.762$ & Null recurrence\\
S22$^\dagger$ & $3$   & $.03687227$ & $1.165$ & $0$ & Null recurrence\\
S23 & $2.5$ & $.03400000$ & $.609$ & $5.498$ & Vanishing consumption\\
\addlinespace[3pt]
S31 & $5$   & $.03960000$ & $-.346$ & $-4.887$ & Asset escape\\
S32$^\dagger$ & $5$   & $.03695285$ & $-4.793$ & $0$ & Asset escape\\
S33 & $3$   & $.01500000$ & $-29.255$ & $23.207$ & Either end\\
\bottomrule
\end{tabular*}
\par\smallskip
\noindent\begin{minipage}{\linewidth}\footnotesize
\emph{Notes.} The first digit indicates $m_*>2$, $0\le m_*\le2$
or $m_*<0$, in that order. The second indicates $\Lambda<0$,
$\Lambda=0$ or $\Lambda>0$. Outcomes follow from
Theorem~\ref{b:classification}. In S33 each direction has positive
probability. $\dagger$ marks an exact zero of $\Lambda$ with
$\eps$ rounded for display. Online Appendix Table~\ref{oa:brackets}
gives the enclosing intervals and the inputs for the simulations.
\end{minipage}
\end{table}

At $\sigma=3$, the diagonal of Table~\ref{sim:cells} gives the
three forecast error rates in the introduction, $20\%$, about
$2.46\%$ and $1\%$. The comparison implies no global monotonicity
in precision. S11 and M3 share a regime but differ in both indices.

The signal shifts the timing of the news that households use to
price bonds. Forecasts explain a fraction $(1-\eps)^2$ of the
variance of next year's purchases. More precise signals leave less
to learn about those purchases next year, when households also
receive a new forecast. The surprise in current spending and news
about future spending enter the asset test with different weights
(Online Appendix~\ref{oa:signals}).

\begin{figure}[!htbp]
\centering\singlespacing
\includegraphics[width=\linewidth]{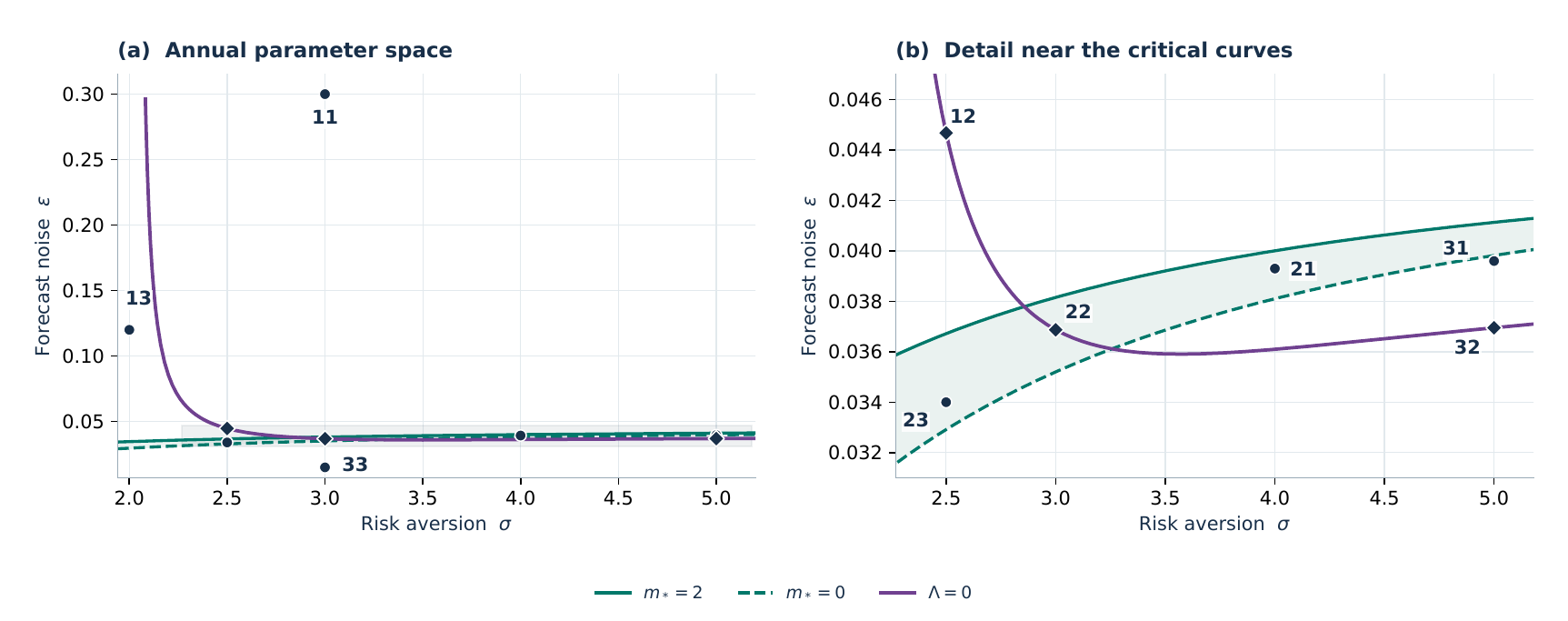}
\caption{The Nine Cases in the Space of Preferences and Public Information. Numbers
omit the S prefix in Table~\ref{sim:cells}. Panel (b) enlarges
the highlighted rectangle in (a). The green band lies between
$m_*=0$ and $m_*=2$. Diamonds mark critical cases on the
numerically traced branch of $\Lambda=0$, followed from
$\sigma=5.2$ to $2.082$. The vertical axis gives the probability
of a redraw.}
\label{sim:phasefig}
\end{figure}

\FloatBarrier
For each diamond, $\Lambda$ has opposite signs at the ends of
an interval of width $2\times10^{-16}$ in $\eps$ within one asset
row. Continuity establishes a root. The figure traces one branch
without assuming uniqueness. Simulations use rounded inputs.

\subsection{Debt, Settlement, and Consumption}\label{sim:quantities}

How can the burden of debt rise as its face falls? Compare
settlements in Figure~\ref{sim:pathsfig} with debt on the same
histories in Online Appendix Figure~\ref{oa:faces}.

\begin{figure}[!htbp]
\centering\singlespacing
\includegraphics[width=\linewidth]{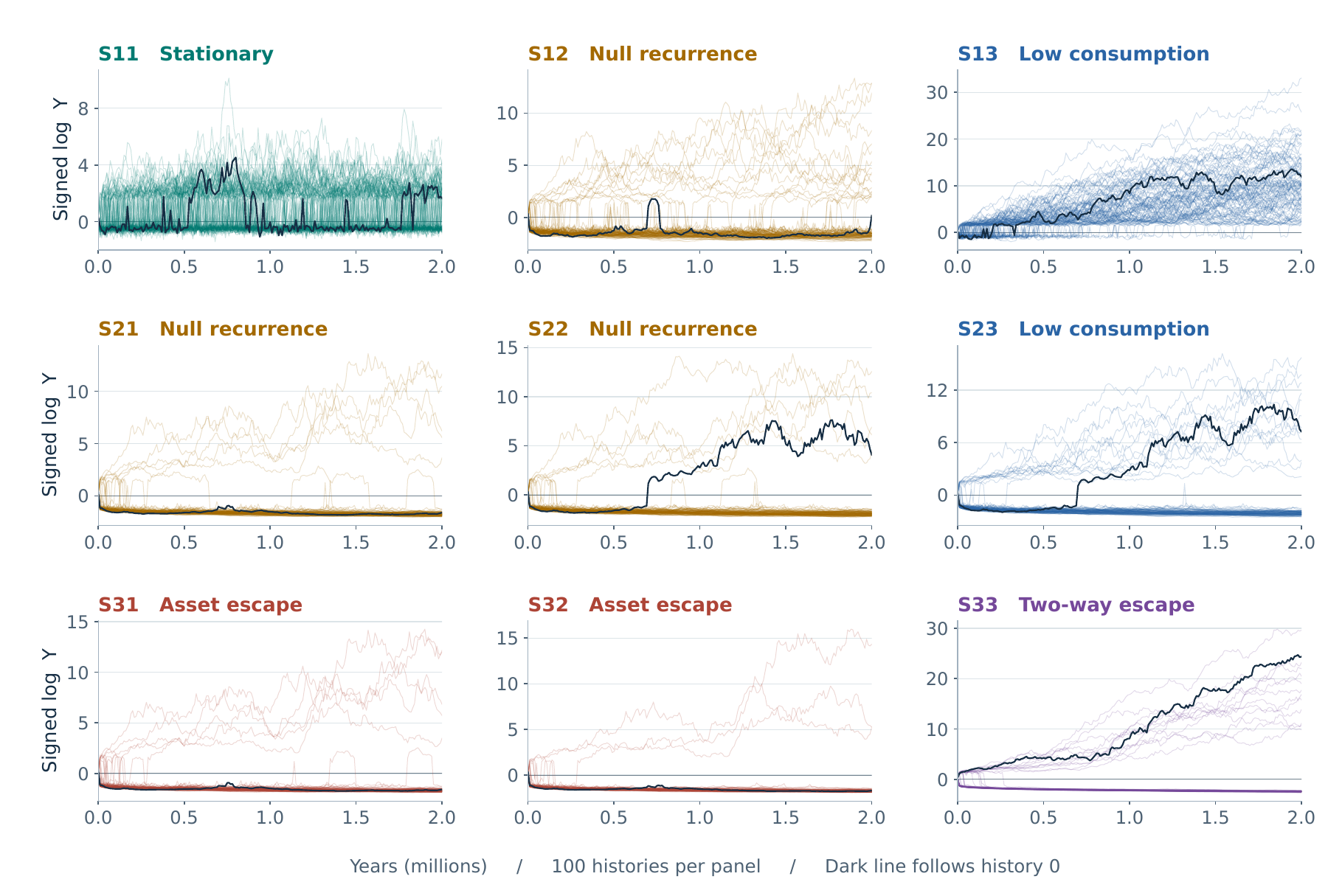}
\caption{Settlements under the Nine Fitted Policies. S$ij$ denotes
cell $ij$ of Table~\ref{sim:cells}. Each panel follows 100
histories over two million years from $B_0=1$, purchases of $.08$,
a uniform initial signal and a free promise. We use common spending
draws across panels and highlight history 0 chosen in advance.
The ordinate is $\operatorname{sgn}(Y)\log_{10}(1+|Y|)$ with
panel-specific scales. Lines connect year one and observations
every $10{,}000$ years. Titles give the theoretical classification.}
\label{sim:pathsfig}
\end{figure}

Consider S13 in Figure~\ref{fig:joint}. At two million years the
respective sample medians across the 100 histories are
\[
 B_t=6.70\times10^{-8},\qquad
 Y_t=9.86\times10^{9},\qquad
 c_t=3.34\times10^{-9}.
\]
These are separate medians. The government owes almost no goods,
yet an extra unit of consumption would be extraordinarily valuable
to households. Since the wage is $\gam c_t^\sigma(c_t+g_{i_t})^{\chi}$,
vanishing consumption drives the net wage to zero. A government
can approach zero debt while taxing away nearly all labor income.

\begin{figure}[!htbp]
\centering\singlespacing
\includegraphics[width=\linewidth,trim=0 5 0 15,clip]{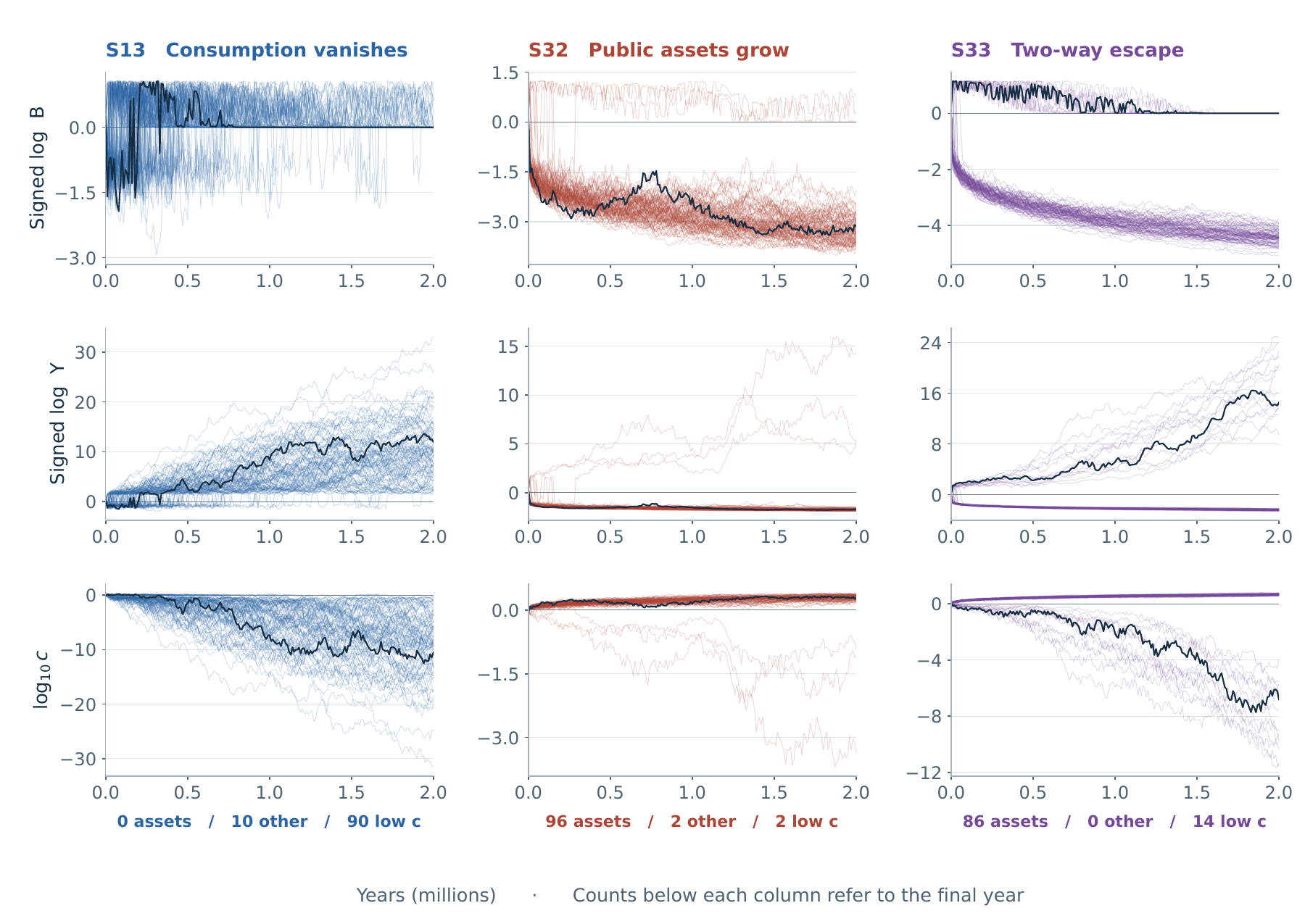}
\caption{Debt, Settlement, and Consumption. Each column follows 100
histories of a fitted policy from Table~\ref{sim:cells} for two
million years. All start freely at $B_0=1$ and $g_0=.08$.
S13 and S32 use the uniform initial signals of Figure~\ref{sim:pathsfig}.
S33 uses a separate sample conditional on the middle initial signal.
Navy traces history 0, chosen in advance. Rows show
$\operatorname{sgn}(x)\log_{10}(1+|x|)$ for $B_t$ and $Y_t$, then
$\log_{10}c_t$. Lines join year one and multiples of 10,000.
Terminal counts use the criteria in Section~\ref{sim:initial}.
They measure positions at the cutoff.}
\label{fig:joint}\label{oa:jointpaths}
\end{figure}

Two S32 histories remain at low consumption at the cutoff despite
almost sure asset escape. In S33 both limits have positive
probability even from the same initial state.

\subsection{Stationarity, Null Recurrence, and Escape}\label{sim:evidence}

\paragraph{Stationary fluctuations.}
The $90$th percentile of S11 debt is $9.89$, $9.83$ and $10.07$
in three successive windows (Figure~\ref{sim:diagnostics}a).
The moment cutoff $(m_*-2)/(1+\chi+\sigma)\simeq4.69$ in
Proposition~\ref{b:stationary} guarantees a finite second moment
in every S11 stationary law. For S11 and M3, uniqueness and
convergence from every start remain open.

In $W_5$, purchases are independent, equally likely draws from
$\{.010,.036,.062\}$ and $(\sigma,\chi,\gam)=(3,1,.5)$.
Proposition~\ref{an:unique} gives a unique plan from each finite
start under either initial convention. One-date laws converge
weakly to the unique stationary law, as do empirical measures
almost surely. Debt has no atoms, unbounded asset support and
a finite second moment (cutoff $5.135$).

\begin{figure}[!htbp]
\centering\singlespacing
\includegraphics[width=\linewidth,trim=0 5 0 4,clip]{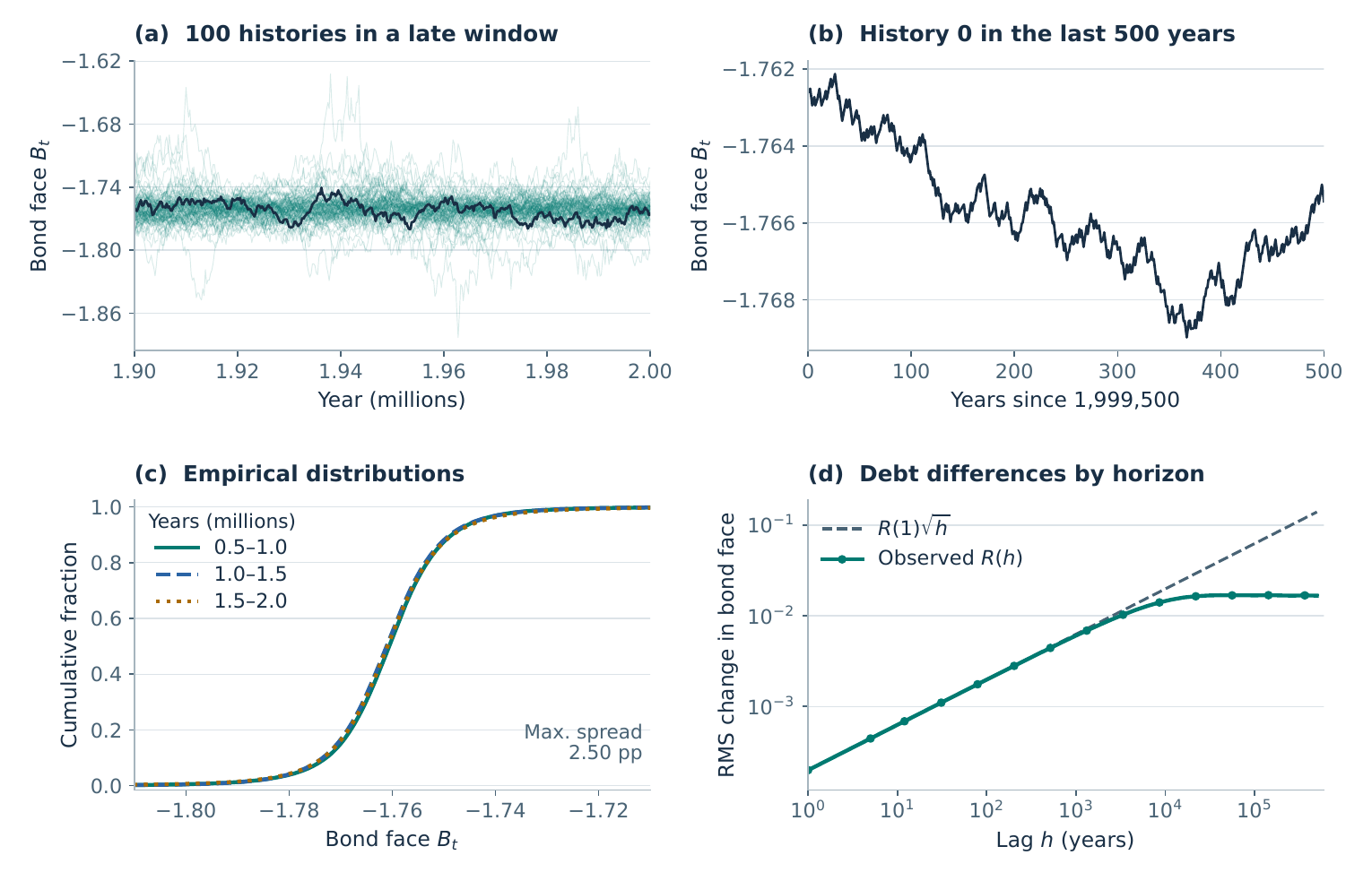}
\caption{Stationary Debt Fluctuations and Long-Horizon Variation.
In $W_5$, 100 histories start at $B_0=1$, $g_0=.036$ and a free
promise. Panel (a) samples debt every 250 years over the last
100,000 years of a two-million-year simulation. Panel (b) shows
annual observations on the preselected history 0, dark in (a).
Panel (c) pools all annual faces in three disjoint half-million-year
windows after year 500,000. Panel (d) uses all within-history pairs
$h$ years apart after that date. The dashed curve is a random-walk
benchmark. Stationarity follows from Proposition~\ref{an:unique}.}
\label{fig:variation}\label{oa:unique}
\end{figure}

In Figure~\ref{fig:variation}, debt keeps moving even as the
pooled distributions nearly coincide. Under stationarity with a
finite second moment, the root mean square change $R(h)$ satisfies

\[
 R(h)^2=\E^{\nu}[(B_{t+h}-B_t)^2]
     =2\operatorname{Var}^{\nu}(B_t)-2\operatorname{Cov}^{\nu}(B_t,B_{t+h}).
\]
By Cauchy--Schwarz, $R(h)$ never exceeds twice the standard
deviation of debt, regardless of whether covariance converges.
For a random walk with i.i.d.\ mean-zero increments of finite
variance, cross products vanish and $R(h)=R(1)\sqrt h$.

Over 31 years the fitted policy and the random-walk benchmark
of \citet{source4} look much alike ($.001101$ versus $.001103$).
Over 500,000 years the gap widens ($.01668$ versus $.14002$).
In this economy tax smoothing masks the bound on long-run variation
over conventional sample lengths.

\paragraph{Repeated visits with vanishing frequency.}

Between years $10{,}000$ and two million in S12, S21 and S22,
the mean cumulative numbers of returns rise from $2.24$ to
$20.42$, $2.32$ to $6.09$ and $2.07$ to $4.34$, respectively.
Meanwhile the mean shares of years spent in $|Y|\le2$ fall from
more than $3.6\%$ to $.102\%$, $.040\%$ and $.029\%$.
Repeated visits coexist with vanishing occupation of every bounded
interval. In S22, $m_*\simeq1.165>1$, so the
fraction of dates with $Y>0$ converges to one by
Proposition~\ref{b:longsample}. Its sample average after two
million years is still only about $6\%$.

\begin{figure}[!htbp]
\centering\singlespacing
\includegraphics[width=\linewidth]{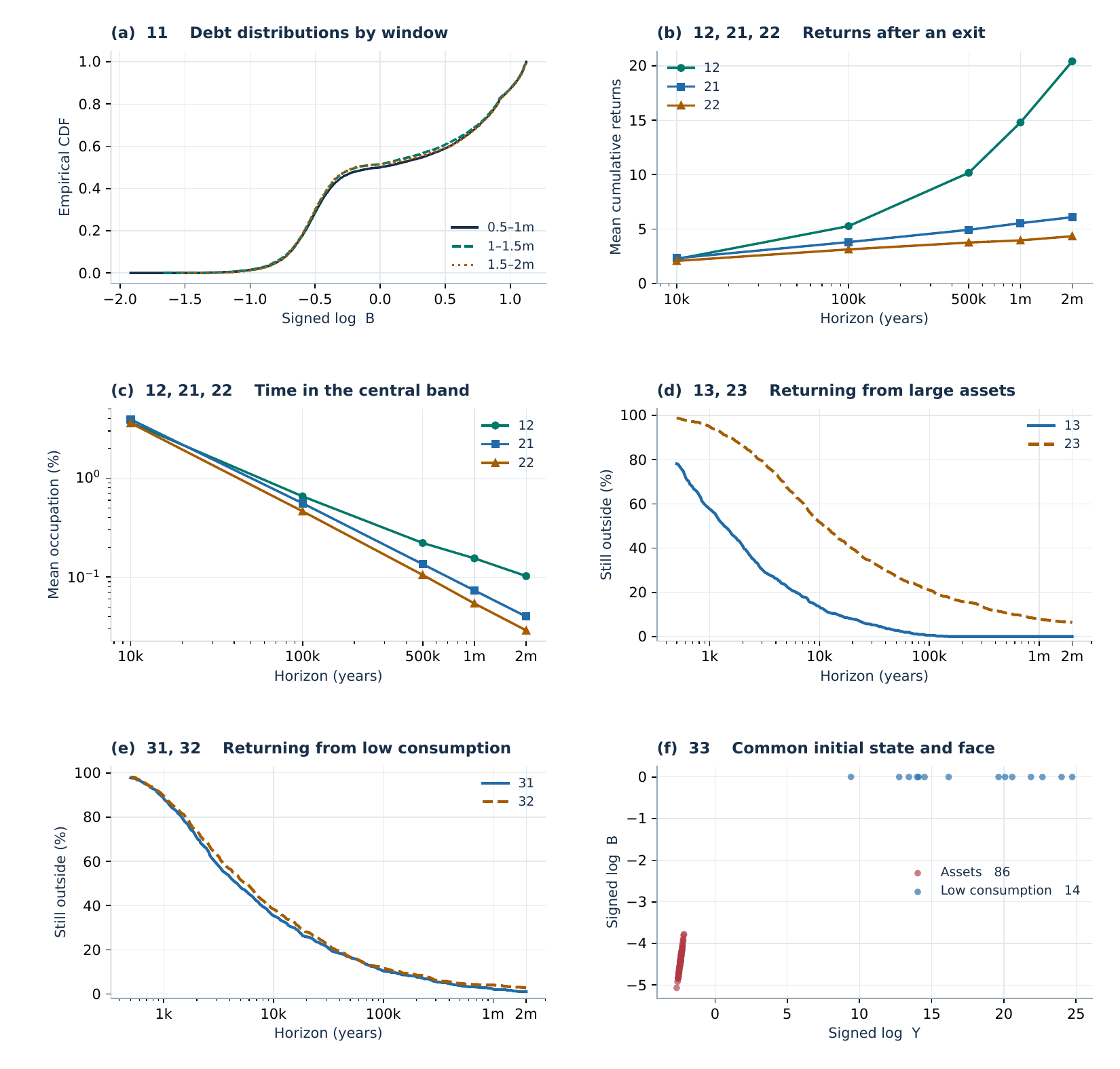}
\caption{Returns, Time in the Center, and Terminal Positions. Numbers
identify S cases. Panel (a) pools all 100 histories every
$5{,}000$ years in each half-million-year window. Panels (b) and (c)
average cumulative returns and occupation over all histories at five
horizons. A return requires $|Y|>5$ followed by $|Y|\le2$.
Lines between markers guide the eye. Panels (d) and (e) retain
all $1{,}024$ histories per curve, including those still outside
at two million years. The first passages are from $-100$ to
$Y\ge-95$ and from $10^{22}$ to $Y\le5\times10^{21}$,
respectively. Panel (f) fixes the middle initial signal in S33
and plots all 100 terminal observations. Signed logs use base ten
as in Figure~\ref{sim:pathsfig}.}
\label{sim:diagnostics}
\end{figure}

\paragraph{Excursions before escape.}
S13 and S23 both lead to vanishing consumption. The mean
time to return from large assets is finite in S13 and infinite
in S23. S31 and S32 both lead to asset accumulation, with the
same contrast at low consumption. Figure~\ref{sim:diagnostics}(d)--(e)
shows the waits. Online Appendix Table~\ref{oa:durations} reports
the truncated means and censoring counts.

With the same initial debt, purchases and middle signal, S33
still gives 86 large-asset and 14 low-consumption histories in
panel (f). An independent repeat gives 87 and 13. We next vary
initial debt under uniform signals.

\FloatBarrier
\subsection{Initial Debt and Finite-Horizon Evidence}\label{sim:initial}

Can terminal positions distinguish certain consumption collapse
in S23 from two possible directions of escape in S33?

\begin{figure}[!htbp]
\centering\singlespacing
\includegraphics[width=\linewidth]{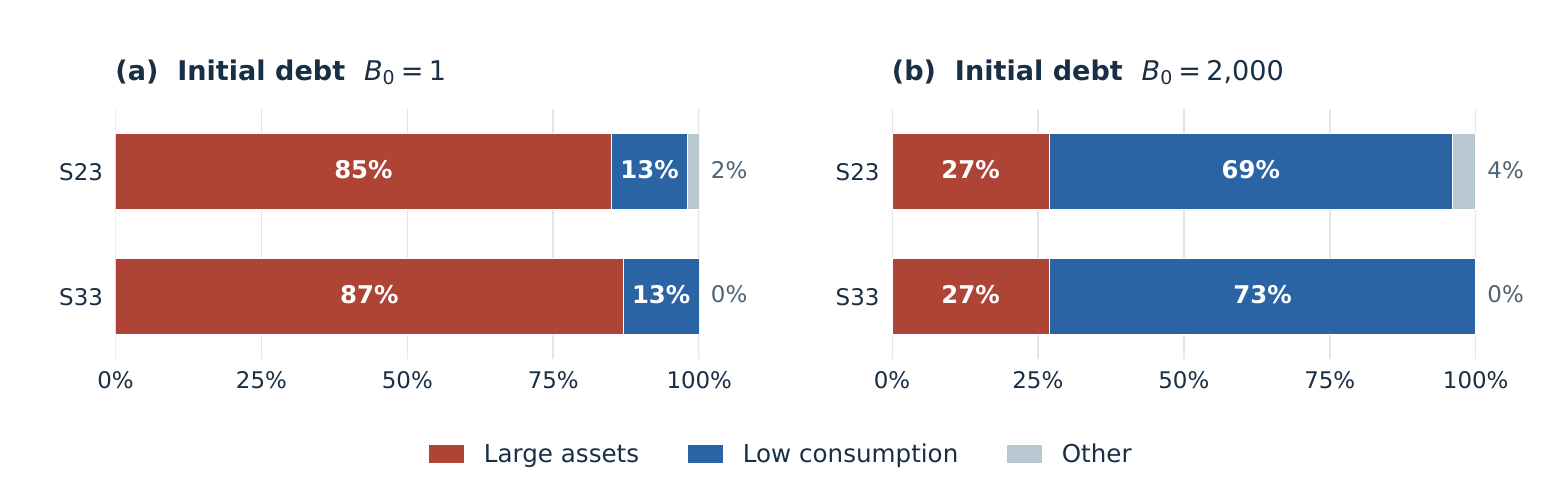}
\caption{Initial Debt and the Identification of Long-Run Escape.
Bars report shares at year two million, with 100 histories per
bar, a free promise, $g_0=.08$ and a uniform initial signal.
The two initial faces use the same draws within each economy.
Large assets require $Y<-30$ and $B<-100$. Low consumption
requires $Y>1{,}000$, $c<.1$ and $B>0$. The percentage to the
right includes all other histories. In the limit, consumption
vanishes almost surely in S23. In S33 either escape has positive
probability. The bars measure finite-date outcomes only.}
\label{fig:initialdebt}
\end{figure}

Raising initial debt from 1 to 2,000 reduces the share holding
large assets from $85\%$ in S23 and $87\%$ in S33 to $27\%$
in both. In S23 the government returns from large asset positions
almost surely, but the mean wait is infinite. In S33 it may
never return. Even two million years of data can obscure the
difference. Figure~\ref{fig:initialdebt} averages over signals,
whereas Figure~\ref{fig:joint} fixes the initial signal in S33.

\FloatBarrier
\subsection{Initial Wealth and Long-Run Interest Rates}\label{sim:rates}

Table~\ref{tab:rates} links initial wealth to returns in
Proposition~\ref{syn:fixed}.

\begin{table}[!htbp]
\centering\singlespacing
\captionsetup{position=top}
\caption{Initial Debt, Limiting Debt and Mean Annual Log Returns}
\label{tab:rates}
\def\RateRows{%
$B_0<-250$ & $-\infty$ & $0.951229$ & $0.951229$ & $5.000$\\
$B_0=-250$ & $-250$ & $0.996000$ & $0.929333$ & $1.683$\\
$B_0>-250$ & $-7.259882$ & $1.026236$ & $0.928307$ & $-0.733$\\
}

\small
\begin{tabular*}{\linewidth}{@{\extracolsep{\fill}}lrrrr@{}}
\toprule
Initial face & $\lim B_t$ & $q_L$ & $q_H$ & Mean log return (\%)\\
\midrule
\RateRows
\bottomrule
\end{tabular*}
\par\smallskip
\noindent\begin{minipage}{\linewidth}\footnotesize
\emph{Notes.} The initial promise is free in either state of
\eqref{syn:250}. Prices are limiting state-specific prices.
The last column is $100\lim_{T\to\infty}T^{-1}\sum_{t<T}(-\log q_t)$
almost surely. Only the last two rows describe stationary targets.
\end{minipage}
\end{table}

On asset escape, Proposition~\ref{a:bounds} gives $q_t\to\beta$.
In the other rows Propositions~\ref{syn:fixed} and~\ref{syn:rigid}
and the Euler equation imply $q_t-q_{i_t}\to0$.
The ergodic theorem then gives the mean $-\sum_i\pi_i\log q_i$,
where $\pi_L=P_{HL}/(P_{LH}+P_{HL})$ and $\pi_H=1-\pi_L$.
Thus the last two averages are also the respective stationary
means in \eqref{a:rateid} of Section~\ref{sec:cap}, although the annual rate still varies.

Low spending occurs in $81.49\%$ of years at either target.
At the first best both bond prices lie below par. At the taxed
target the low-state log return of $-2.590\%$ outweighs the
occasional $7.439\%$ return in the high state. An arbitrarily
small increase in debt above the first-best face therefore
lowers the long-run mean by about $2.42$ percentage points.

\FloatBarrier
\endgroup

\section{Conclusion}\label{sec:conclusion}

A government that holds one-year bonds can afford to spend more
when replacing those bonds costs less. In one of our economies
the saving finances the entire increase in purchases. Households
still pay for public spending by consuming less and working more.
They can do so without a tax on labor.

Even a complete history of purchases may tell us little about
the long-run behavior of debt. In our three forecast economies,
an observer who sees only purchases cannot tell which economy
has a stationary distribution. The news households receive before they
trade affects the price at which the government can borrow or
reinvest. It also affects how long the government takes to draw
down large assets and how long households endure low consumption. A government can return from both extremes
every time and still spend almost all its time away from
intermediate positions.

Initial wealth can matter just as much as information.
A government with enough assets to finance the first best can
keep them forever. In our example a small shortfall eventually
leaves it earning a negative average return. A small
surplus leads it to accumulate assets indefinitely. How much
of the variation in borrowing costs across governments reflects
differences in the wealth they inherited and the information
available when they issued debt?

\clearpage
\begingroup
\small\singlespacing
\setlength{\bibsep}{8pt plus 1pt minus 1pt}

\endgroup

\clearpage
\appendix
\numberwithin{table}{section}
\numberwithin{figure}{section}
\setstretch{1.08}
\phantomsection
\pdfbookmark[1]{Appendices}{core-appendices}
\begin{center}
{\Large\bfseries Appendices}
\end{center}
\noindent\hspace*{\parindent}Appendix~\ref{a:proofexist} proves household implementation and fiscal
attainment. Appendix~\ref{a:proofshadow} derives optimality on the
history tree. Appendix~\ref{app:target} proves the pricing limits and
return bounds in Section~\ref{sec:insurance} and the target
comparisons in Section~\ref{sec:entry}. Appendix~\ref{app:entry}
proves initial ordering and first-best separation. References beginning with O
lead to the online appendix.
\section{Fiscal attainment and endogenous bounds}\label{a:proofexist}

\subsection{Household implementation and present values}\label{proof:household}
\textit{Theorem~\ref{a:hh}.}
\begin{proof}
First take any private plan $(c,h,b)$ at given prices. The guaranteed earnings
over a finite horizon increase weakly with its length. Since there
are only finitely many children, the limit commutes with their
minimum, including when it is infinite. Thus
\begin{equation}\label{a:recurN}
 V_t(h)=w_t h_t+
      q_t\min_{j\in J_{i_t}}V_{t+1,j}(h).
\end{equation}
In fact $V_t$ equals the minimum of total discounted earnings
over infinite continuations whose every finite prefix is
supported. Each continuation gives at least $V_t$. For the
reverse inequality, take minimizing prefixes of increasing
length and pass to a subsequence agreeing eventually at each
fixed depth. Every partial sum along the resulting continuation
is at most $V_t$ by nonnegativity. Thus even a single infinite
continuation of probability zero can affect the test.

All children inherit the same face. If \eqref{a:cover} holds at
each child, then $b_{t+1}+\min_j V_{t+1,j}(h)\ge0$.
The current budget then gives
\begin{equation}\label{a:slack}
       b_t+V_t(h)\ge c_t>0.
\end{equation}
This implies \eqref{a:cover} at the current node. In fact, the
strict slack in \eqref{a:slack} ensures coverage at some
finite horizon, even if the supremum is infinite. The argument
applies to any feasible private choice. Replacing a feasible
continuation by another with the same inherited position
therefore preserves solvency at all ancestors. A conditional
gain at any one history would be a gain at date zero, since that
history has positive probability.

In equilibrium the household can vary labor by a small amount
$\delta$ of either sign and consumption by $w_t\delta$, since
clearing labor and consumption are positive. It can also buy a face
$\delta$ of either sign, reduce current consumption by $q_t\delta$
and add $\delta$ to consumption at each child. Apply
\eqref{a:slack} successively from the last affected date. Both
variations are feasible, so
$\lambda_tw_t-\gam\ell_t^{\chi}=0$ and
$-q_t\lambda_t+\beta\E_t\lambda_{t+1}=0$.
These are precisely \eqref{a:pricing}.

To recover the present value, hold $B_t$ fixed at an arbitrary
history and multiply labor and all newly chosen positions on the
subtree by $k>0$. Multiply consumption at all strict descendants
by $k$ and set current consumption to $kc_t+(1-k)B_t$. This
preserves the budgets. At strict descendants \eqref{a:cover} is
homogeneous, and \eqref{a:slack} applies at the node and above
it for $k$ near one. Conditional welfare is finite and both future
power sums scale exactly. The derivative at $k=1$ gives
\[
   0=\lambda_t(c_t-B_t)-\gam\ell_t^{1+\chi}+
                    \E_t\sum_{n\ge1}\beta^n H_{t+n}.
\]
This proves \eqref{a:fiscal} at every history. The clearing household
itself must satisfy \eqref{a:cover}.

Conversely, take a fiscal tree satisfying the stated coverage test.
Define the pricing law $\Qq$ by its transitions and finite-history
density relative to $\Pp$,
\begin{equation}\label{a:kernel}
 Q_{t,j}=\frac{P_{i_tj}\lambda_{t+1,j}}{\E_t\lambda_{t+1}},
 \qquad M_t=\prod_{s<t}\frac{\lambda_{s+1}}{\E_s\lambda_{s+1}},
 \qquad D_{0,t}=\frac{\beta^t\lambda_t}{\lambda_0 M_t}.
\end{equation}
These transitions define a law on infinite histories. The density
$M_t$ is a positive $\Pp$-martingale with $M_0=1$.
At every finite horizon the minimum in \eqref{a:cover} is at most
the conditional expectation under $\Qq$. For each term,
$D_{t,k}M_{t+k}/M_t=\beta^k\lambda_{t+k}/\lambda_t$.
Pricing each finite sum this way and using monotone convergence
under $\Pp$ gives, for any feasible deviation $(\tilde c,h,b)$,
\begin{equation}\label{a:repayment}
 \lambda_t b_t^-\le \lambda_t V_t(h)
 \le \gam\E_t\sum_{k\ge0}\beta^k\ell_{t+k}^{\chi}h_{t+k}.
\end{equation}
This argument uses the density only at finite dates.

A deviation with welfare $-\infty$ cannot improve on the allocation.
For a finite-welfare deviation, write
$F_t(v)=\E_0\sum_{s\ge t}\beta^s v_s^{1+\chi}$. H\"older's inequality yields
\begin{equation}\label{a:devtail}
 \beta^t\E_0[\lambda_t b_t^-]
 \le \gam F_t(\ell)^{\chi/(1+\chi)}F_t(h)^{1/(1+\chi)}\longrightarrow0.
\end{equation}
The same estimate applied to $V_t(h)$ in
\eqref{a:repayment} makes coverage finite at every history
for such a deviation at these prices. The bound vanishes uniformly over all
deviations offering at least the proposed welfare, since then
$F_t(h)\le (1+\chi) I/\gam$.

By concavity, the budgets and \eqref{a:pricing}, the expected
discounted welfare gain through date $T-1$ is at most
\[
 \E_0\sum_{t<T}\beta^t\lambda_t
   [b_t-B_t-q_t(b_{t+1}-B_{t+1})]
   =\beta^T\E_0[\lambda_T(B_T-b_T)] .
\]
The initial positions agree. By \eqref{a:fiscal},
$\beta^T\E_0|X_T|\le\E_0\sum_{s\ge T}\beta^s|H_s|\to0$.
Together with \eqref{a:devtail}, this rules out any gain.
\end{proof}

\textit{Corollary~\ref{prop:nobubble}.}
\begin{proof}
The same tail bound applies conditionally at any node. Put
$W_t=\sum_{s<t}\beta^s|H_s|$. Both discounted amounts are bounded
by $\E_t W_\infty-W_t$, which tends to zero by conditional
expectation convergence and integrability.
\end{proof}

\subsection{Financing costs at high and low spending}\label{a:costbounds}

Write $g_*=\min_i g_i$, $G=\max_i g_i$ and
$\pi_*=\min_{P_{ij}>0}P_{ij}$. At a node of state $i$ put
$y=\lambda B-H_i$ and $s=y/\beta$.
Given the vector of child promises $(z_j)_{j\in J_i}$,
the issue $b$, price $q$ and child settlements obey
\begin{equation}\label{a:forward}
 m=\sum_{j\in J_i}P_{ij}z_j,\qquad b=\frac{s}{m},\qquad
 q=\frac{\beta m}{\lambda},\qquad Y_j=bz_j-H_j(z_j).
\end{equation}

We first bound the labor and consumption costs of two fiscal
policies. Throughout this calculation $A(x)$ and $L_j(x)$
are evaluated at consumption $x$.
Fix a reference expenditure $g=g_*$ or $g=G$ throughout the
continuation. Let $c_g(s)>0$ solve
$c^{1-\sigma}-\gam(c+g)^{1+\chi}=(1-\beta)s$. The left side decreases
strictly from $+\infty$ to $-\infty$. At each node assign the
common consumption $c=c_g(s)$ to all its children. By
\eqref{a:forward}, the issue and the next values of $s$ are
\begin{equation}\label{a:explicit}
 b=s c^\sigma,\qquad
 s'_j=s+\frac{\gam}{\beta}\big[(c+g_j)^{1+\chi}-(c+g)^{1+\chi}\big].
\end{equation}
The scale $s$ never decreases with the low reference and never
increases with the high reference. The defining equation gives
$c\le C(1+|s|)^{1/(1+\chi)}$. Hence $|s'_j-s|\le C(1+|s|)^{\chi/(1+\chi)}$
and $(1+|s|)^{1/(1+\chi)}$ grows at most linearly in elapsed time by
concavity. Consequently $A,L,|X|$ have pathwise polynomial bounds
uniform over the continuations of a fixed node. Summing budgets
and letting the terminal date increase gives \eqref{a:fiscal}
and finite cost. In particular $I_*<\infty$ for every finite
initial face and every prescribed positive promise. The same
holds at a free initial date by trying $c_0=1$.

Write $I_{\rm fut}=\E_i\sum_{n\ge1}\beta^n U_n$ for the cost after the
current node and $\nu=\sum_{n\ge1}\beta^{n-1}P^n$ for discounted
visits. The identities
\begin{equation}\label{a:decompose}
 U=aH+(a+d)L=-dH+(a+d)A
\end{equation}
give $I_{\rm fut}\ge\max\{ay+\beta(a+d)\sum_j\nu_{ij}\gam g_j^{1+\chi},-dy\}$
for any fiscal continuation. With the low reference
every subsequent consumption is at most $c_{g_*}(s)$. With the high
reference it is at least $c_G(s)$. The respective upper bounds on
$I_{\rm fut}$ are therefore
\[
 ay+\beta(a+d)\sum_j\nu_{ij}L_j(c_{g_*}(s)),
 \qquad
 -dy+\frac{\beta(a+d)}{1-\beta}A(c_G(s)).
\]
Since $c_g$ is decreasing, using
the first estimate at $s\ge0$ and the second at $s<0$ gives
\begin{equation}\label{a:costgap}
 \begin{aligned}
 0&\le C_i(y)-ay\le C_0 &&(y\ge0),\\
 0&\le C_i(y)+dy\le C_0 &&(y<0),
 \end{aligned}
 \qquad
 C_0=\frac{\beta(a+d)}{1-\beta}
   \max\{L_G(c_{g_*}(0)),A(c_G(0))\}.
\end{equation}
Here $L_G$ uses expenditure $G$. The bound is independent of $P$.

\subsection{Compactness of minimizing sequences}\label{a:compact}

Take a fiscal minimizing sequence with cost errors
$\varepsilon_r\to0$. At a history $h$ of date $t$ and probability
$p_h>0$, record
\[
 \bar R_h^r=\E_h\sum_{n\ge1}\beta^{n-1}R_{t+n}^r
 \quad(R=A,L),\qquad s_h^r=\bar A_h^r-\bar L_h^r=Y_h^r/\beta.
\]
Since $p_h>0$, bounded cost bounds both records at this history.
Consumption stays in a compact positive interval since both powers
enter cost.
A diagonal subsequence converges in all these coordinates at every
history. Write $hj$ for a child of $h$. The limiting records satisfy
\begin{equation}\label{a:book}
 \bar R_h=\sum_jP_{ij}(R_{hj}+\beta\bar R_{hj}),\qquad R=A,L.
\end{equation}
We still have to show that these records are the actual conditional
sums of the limiting allocation.

At $h$ the future cost exceeds its conditional infimum by
at most $\varepsilon_r/(\beta^t p_h)$. Indeed a larger saving
at fixed $Y_h^r$ would contradict the date-zero cost bound.
Since $\bar A_h^r-\bar L_h^r=s_h^r$, a unit reduction in one
record reduces the other by a unit as well. The two spending
comparisons in Section~\ref{a:costbounds} therefore give
\begin{align*}
 \bar L_h^r&\le\sum_j\nu_{ij}L_j(c_{g_*}(s_h^r))+
          \frac{\varepsilon_r}{(a+d)\beta^{t+1}p_h},\\
 \bar A_h^r&\le\frac{A(c_G(s_h^r))}{1-\beta}+
          \frac{\varepsilon_r}{(a+d)\beta^{t+1}p_h}.
\end{align*}
Take the sequence limit at this fixed history before increasing
the depth of the tree.

\begin{lemma}[Consumption at successive dates]\label{a:tail}
For the limiting records, each supported child satisfies
\[
 c_{hj}\asymp f(s_h),\qquad
 f(s)=\begin{cases}(1+s)^{-a},&s\ge0,\\(1+|s|)^d,&s<0.
       \end{cases}
\]
The comparison holds for all descendants of any fixed depth with
depth-dependent constants. For both $R=A,L$ there is a constant
$C_1>1$ depending only on primitives such that
$\bar R_h\le C_1 R_{hj}$ for every child.
\end{lemma}

\begin{proof}
Write $s=s_h$ and $\bar L_i^0=\sum_j\nu_{ij}\gam g_j^{1+\chi}$.
For $s\ge0$, $A(c_{g_*}(s))\ge(1-\beta)s+\gam g_*^{1+\chi}$,
so $c_{g_*}(s)\le C f(s)$. The low-reference bound and the
mean value theorem give
\[
 \bar L_h-\bar L_i^0\le C f(s),\qquad
 \bar A_h=s+\bar L_h\le C(1+s).
\]
Both the labor excess $L_j(c)-\gam g_j^{1+\chi}\ge\gam (1+\chi) g_*^{\chi}c$
and $A(c)$ are nonnegative. Each child contributes at least
$\pi_*$ times its level to the corresponding sum. These inequalities
hold first on the original trees and then in the limit. They give,
respectively, $c_{hj}\le C f(s)$ and $c_{hj}\ge C^{-1}f(s)$.

For $s<0$, $c_G(s)\ge c_G(0)>0$ and
$\gam(c_G(s)+G)^{1+\chi}\ge(1-\beta)|s|$, hence
$c_G(s)\ge C^{-1}f(s)$. The high-reference bound gives
\[
 \bar A_h\le C(1+|s|)^{-(\sigma-1)/(1+\chi)},\qquad
 \bar L_h=|s|+\bar A_h\le C(1+|s|).
\]
Now $\pi_* A(c_{hj})\le\bar A_h$ and
$\pi_*\gam c_{hj}^{1+\chi}\le\bar L_h$ give the lower and upper
consumption bounds. Substitution yields $\bar R_h\le C_1 R_{hj}$
in both regions, using $\ell\ge g_*$ for $s\ge0$. For depth $n$,
replace $\pi_*$ by $\beta^{n-1}\pi_*^n$ in the contribution of a
single descendant.
\end{proof}

\begin{proof}[Proof of Proposition~\ref{a:fiscalmin}]
By the lemma and \eqref{a:book},
$\beta\E_h\bar R_{hj}\le(1-1/C_1)\bar R_h$. Iteration removes
the remaining records in \eqref{a:book} geometrically in discounted
expectation. The limiting records therefore equal the conditional
sums. Since $X_h=H_h+\beta s_h$, the present values and face
restrictions pass to the limit, as do any prescribed initial data.
Both expected discounted power sums converge. Their nonnegative
terms converge coordinatewise. Splitting the sums at a large
finite date therefore gives discounted $L^1$ convergence of $A$
and $L$, hence of $H$. This proves attainment. It also gives
attainment of $C_i(y)$ by fixing a current promise and using
the corresponding inherited face.

For continuity, index the primitives by $\alpha$ and write the
conditional minimum as $C_i^\alpha(y)$. Consider converging
primitives at fixed transition support. On compact parameter sets
the supported probabilities are bounded away from zero. Along
any converging sequence of initial data, the two record bounds
above and Lemma~\ref{a:tail} apply with uniform constants.
Indeed initial costs are bounded by \eqref{a:costgap}, using
$c_0=1$ at a free start. The same diagonal argument then gives
a fiscal limit of minimizers along a subsequence, with convergence
of costs. This proves lower semicontinuity of the minimum, also
for $C_i^\alpha(y)$ by fixing the current promise at one.

To prove upper semicontinuity fix $\alpha$. At a given $y$ take
the child promises of a minimizing policy and write $Y_j$ as in
\eqref{a:forward}. At these promises,
\begin{equation}\label{a:rowcost}
 C_i^\alpha(y)=\beta\sum_{j\in J_i}P_{ij}
                    [U_j(z_j)+C_j^\alpha(Y_j)] .
\end{equation}
For any other positive vector of child promises the right side
is an upper bound, with the issue and settlements computed from
that vector. Indeed, each child inherits the same issue, and at
its given promise a fiscal minimum exists for that inherited face.
Let
\[
 d_i(y)=\limsup_{(\alpha',v)\to(\alpha,y)}
      [C_i^{\alpha'}(v)-C_i^\alpha(y)],\qquad
 \Delta=\max\{0,\sup_{i,y} d_i(y)\}.
\]
By \eqref{a:costgap} and continuity of $a,d$ in the primitives,
$0\le\Delta<\infty$. At nearby data use the same minimizing vector
of child promises as at $(\alpha,y)$. Its implied settlements
converge to the $Y_j$. The upper bound in \eqref{a:rowcost}
therefore gives $d_i(y)\le\beta\sum_j P_{ij}d_j(Y_j)\le\beta\Delta$.
Taking the supremum gives $\Delta=0$. Thus the conditional cost is
continuous. Adding the current cost proves continuity at an
inherited root. At a free root the minimizing current promise
stays in a compact positive interval by coercivity, so minimizing
there preserves continuity. The fiscal limits obtained above
must now be optimal, proving the closed-graph assertion.
\end{proof}

\begin{proof}[Proof of the order bounds in Proposition~\ref{a:bounds}]
Apply the record estimates to a constant sequence at any minimum.
For $t\ge1$,
$\pi_*(R_t+\beta\bar R_t)\le\bar R_{t-1}\le C_1 R_t$.
Thus
\begin{equation}\label{a:moments}
 \E_t\sum_{n\ge0}\beta^n A_{t+n}\le C A_t,\qquad
 \mathcal L_t\le C\ell_t^{1+\chi},\qquad
 X_t^-+Y_t^-\le C\ell_t^{1+\chi},\quad X_t^++Y_t^+\le C A_t.
\end{equation}
In \eqref{a:forward}, $B_t=s_{t-1}/\E_{t-1}\lambda_t$.
For $s_{t-1}\ge0$ its size is at most $C(1+s_{t-1})^{-a}$,
and otherwise at most $C(1+|s_{t-1}|)^{1+\sigma/(1+\chi)}$.
Use the depth-one and depth-two bounds of Lemma~\ref{a:tail}
at the predecessor to obtain
\begin{equation}\label{a:appbounds}
 B_t^+\le C,\qquad B_t^-\le C(1+c_t^{1+\chi+\sigma}),\qquad
 C^{-1}\le\lambda_{t+1}/\lambda_t\le C.
\end{equation}
In particular prices are bounded above and away from zero
after the initial date. Comparing depth two at the parent with
depth one at each child also shows that, as $|Y_t|\to\infty$,
all $Y_{t+1,j}$ have the sign of $Y_t$ and
$|Y_{t+1,j}|\asymp |Y_t|$.
\end{proof}

\subsection{Large public assets}\label{a:negative}

\begin{proof}[Proof of the large-asset and growth bounds in Proposition~\ref{a:bounds}]
Fix $Y=-R<0$ at a node in state $i$. Write $u=u(R)$ as defined in
the proposition. We will show, uniformly over optimal choices and
supported children, that
\begin{equation}\label{a:scale}
 c_j=u+O(1),\qquad
 Y_j=-R+O(u^{\chi}),\qquad
 |u(-Y_j)-u|=O(1).
\end{equation}

First compare with a tree assigning common consumption $c$ to all
children, where
$\sum_jP_{ij}(L_j(c)-A(c))=(1-\beta)R/\beta$.
For large $u$, evaluation at $u-G$ and $u$ puts $c$ between these
two values. Each new $R_j=R/\beta-[L_j(c)-A(c)]$ equals
$R+O(u^{\chi})$. Since $R\asymp u^{1+\chi}$, the mean value theorem
gives $|u(R_j)-u|\le C$ for some uniform $C\ge1$.
Repeat this assignment using each realized scale for
$m=\lfloor u/(2C)\rfloor$ generations. The scales stay between
$u/2$ and $3u/2$. At depth $m$ the conditional minimum is
$O(1+u^{1+\chi})$ by \eqref{a:costgap}.

Keeping the original $u$ fixed, define
\[
 \eta=\frac{(\sigma-1)u^{-\sigma}}
 {\gam (1+\chi) u^{\chi}+(\sigma-1)u^{-\sigma}},\qquad
 F_j(c)=(1-\eta)A(c)+\eta L_j(c).
\]
At fixed $Y=-R$, the cost ranking of fiscal continuations is the
ranking of their discounted sums of $A$ by \eqref{a:decompose}.
Replacing $A$ by $F$ adds $\eta R$ to each sum in current units.
We can also subtract the discounted statewise minima of $F$ since
their expectation depends only on the expenditure process.

The unique minimizer $\tilde c_j$ of $F_j$ satisfies
$\tilde c_j^\sigma(\tilde c_j+g_j)^{\chi}=u^{\sigma+\chi}$, hence
$u-G\le \tilde c_j\le u$. On $[u/3,2u]$ the second derivative in
consumption satisfies $\partial_c^2 F_j(c)\asymp u^{-\sigma-1}$.
At depth $n\le m$ in the comparison tree, consumption differs from
$\tilde c_j$ by $O(1+n)$ and stays in this interval for large $u$.
Taylor's formula, \eqref{a:costgap} and $F\le C' U$ bound the
total excess above the statewise minima by
\[
 O\left(u^{-\sigma-1}\sum_{n\ge1}\beta^n(1+n)^2+
         \beta^m(1+u^{1+\chi})\right)=O(u^{-\sigma-1}).
\]
The same bound holds at the optimum by repeated use of the
cost comparison in \eqref{a:rowcost}.
Every excess is nonnegative, and each supported child has
probability at least $\pi_*$. At either endpoint of $[u/3,2u]$
the excess is at least a positive multiple of $u^{1-\sigma}$.
Convexity therefore excludes any child outside the interval,
and the lower curvature bound within it gives $c_j=\tilde c_j+O(1)$.
Sibling promise ratios are $1+O(1/u)$, so \eqref{a:forward}
yields the remaining claims in \eqref{a:scale}.

Applying the estimate once more at each child gives
$q_{t+1,j}=\beta+O(1/u)$. Extend $u(R)$ to zero by the same
defining equation. Outside the large-asset region, $c_{t+1,j}$
and $Y_{t+1,j}^-$ are uniformly bounded by Lemma~\ref{a:tail}
and \eqref{a:moments}. Thus $u(Y_t^-)$ rises by at most a
constant per period. For $t\ge1$, $u(Y_t^-)\le C\ell_t$ by
\eqref{a:moments}, and $\ell_{t+1}\le C(1+u(Y_t^-))$.
Together with \eqref{a:appbounds}, these give
\begin{equation}\label{a:growth}
 \ell_{t+n}/\ell_t\le C(1+n),\qquad c_t\le C(1+t),\qquad
 B_t^-\le C(1+t)^{1+\chi+\sigma}.
\end{equation}
The constants can include date zero for a fixed initial problem
because initial consumption on the minimizing set is bounded
above and away from zero.
\end{proof}

\subsection{From a fiscal optimum to a Ramsey plan}\label{proof:cover}
\textit{Theorem~\ref{a:exist}.}
\begin{proof}
Take any fiscal minimizer, which exists by
Proposition~\ref{a:fiscalmin}. Put $e_t=w_t\ell_t$. Since
$\lambda_t e_t=\gam\ell_t^{1+\chi}$, Proposition~\ref{a:bounds} implies
$B_t^-\le K_0 e_t$ for $t\ge1$ with $K_0=\max\{2,C/\gam\}$.
This is a consequence of optimality. No such bound is imposed on
private deviations.

Fix any node at date $t$, including $t=0$, with $b=B_t^->0$.
Suppose that along some continuation through $t+n$ total discounted
earnings are less than $b$. At each $1\le k\le n$, the budget
gives a strictly positive outstanding debt with
\[
 D_{t,k} B_{t+k}^-
  = b+\sum_{j<k}D_{t,j}(c_{t+j}-e_{t+j})>c_t .
\]
Thus $D_{t,k}e_{t+k}>c_t/K_0$ at every such date. For
$n=\lceil K_0 b/c_t\rceil$ this is impossible. The argument uses
the earnings bound only at strict descendants, so no bound on the
inherited debt is needed. All fiscal minima satisfy \eqref{a:cover}
and are equilibria by Theorem~\ref{a:hh}. Every equilibrium is
fiscal, proving equality of the optimal sets.
\end{proof}

\paragraph{When present value is insufficient.}
A fiscal tree can violate \eqref{a:cover}, even with independent
spending. Let $\beta=e^{-.05}$, $\sigma=2,\ \chi=1$,
$\gam=1/4$ and $g=(1,2)$, with each draw equally likely. Start
in the low state with $B_0=-26$. Set $c_t=1$ through the first
high draw at date $T_H$, inclusive. Before $T_H$, earnings are
one, $H_t=0$ and $q_t=\beta$. Thus $B_t=-26\beta^{-t}$ through $T_H$.
At that date $H_{T_H}=-5/4$ and $Y_{T_H}=B_{T_H}+5/4$.
After the first high draw use the high-spending rule of
Section~\ref{a:costbounds}. By the estimate there, the future
cost at that date is at most $d|Y_{T_H}|+C_0$, which is uniformly
bounded when discounted to date zero. Since $T_H$ is finite almost surely and
$\beta^{T_H-t}X_{T_H}=-26\beta^{-t}$ at every earlier node,
\eqref{a:fiscal} holds throughout. Yet every finite horizon admits
an all-low continuation. Its discounted earnings are bounded by $1/(1-\beta)<21$,
so \eqref{a:cover} fails at the root.

\subsection{How far ahead must labor earnings cover debt?}\label{a:coverage}

The horizon needed in \eqref{a:cover} depends on whether the
consumption promise was chosen as part of the current plan.
An inherited promise at date zero may fix current consumption
at a level that the government would never choose. From date
one on, all promises were chosen by the same government.

\begin{corollary}[The coverage horizon]\label{a:horizon}
Let $n_t$ be the least integer $n\ge0$ for which the minimum in
\eqref{a:cover} reaches $B_t^-$ under a Ramsey plan. Put
$D=\sigma+\chi$. At every date, including zero, with $R=Y_t^-$,
\begin{equation}\label{a:rootcover}
 n_t=\frac1{\rdisc}
 \log\!\big(1+\min\{R c_t^{\sigma-1},R^{D/(1+\chi)}\}\big)+O(1).
\end{equation}
From date one on this simplifies to
\begin{equation}\label{a:logcover}
 n_t=\frac{D}{(1+\chi+\sigma)\rdisc}
                 \log(1+B_t^-)+O(1).
\end{equation}
Both errors are bounded uniformly over transition matrices
for a fixed number of states and fixed remaining primitives.
Let $n_t(\omega)$ be the first horizon that covers the debt
on the individual continuation $\omega$. For large $R$ these
horizons differ by at most one period. Specifically, let
$u=u(R)$ as in Proposition~\ref{a:bounds} and put
\[
 K_u=\frac{\beta}{1-\beta}u^{1-\sigma},\qquad
 h=\frac1{\rdisc}\log\frac{R+K_u}{c_t^{1-\sigma}+K_u}.
\]
For some uniform $C$, with $\delta=C\log(u)/u$,
\[
 \max\{0,\lceil h-\delta\rceil\}\le n_t(\omega)\le n_t
              \le\max\{0,\lceil h+\delta\rceil\}.
\]
From date one on we can use $h=\log(\beta\gam u^D)/\rdisc$ instead.

At date zero $n_0$ is uniformly bounded over all free initial
choices, faces and transition matrices. With a fixed face $B_0<0$ and
inherited $c_0\downarrow0$, it grows as
$\log(1/c_0)/\rdisc+O(1)$.
\end{corollary}

\begin{proof}
Use the estimates of Proposition~\ref{a:bounds}, which are
uniform in the matrix by Proposition~\ref{a:allP}. Write
$c=c_t$. Current earnings alone cover debt exactly when
$B_t+w_t\ell_t=c+Y_tc^\sigma\ge0$. Thus $n_t=0$ if and only
if $R c^{\sigma-1}\le1$. For bounded $R$ and $Y_t<0$,
\eqref{a:child} gives compact positive bounds on the consumption
of each child. Its incoming face is bounded. Hence the proof
of Theorem~\ref{a:exist} gives a uniform horizon at the
children. Adding one date suffices at the parent by its budget.

For large $R$ each child has consumption
$u+O(1)$. The common issue is
$B_{t+1}=-R u^\sigma[1+O(1/u)]/\beta$ by \eqref{a:forward}.
Take $C_1>D/\rdisc$. By the bounded changes of scale and
the price estimate in Proposition~\ref{a:bounds}, on every
branch for $1\le k\le C_1\log u+1$,
\[
 c_{t+k}=u+O(k),\qquad
 B_{t+k}=B_{t+1}[1+O(k/u)],\qquad
 D_{t,k}=\beta^k c^\sigma u^{-\sigma}[1+O(k/u)] .
\]
Indeed $q_t=\beta c^\sigma u^{-\sigma}[1+O(1/u)]$ even if the
current promise was inherited. Sum the clearing budgets through
$t+n$ and divide by $c^\sigma$. For $0\le n\le C_1\log u$,
\begin{align*}
 c^{-\sigma}\left(B_t+\sum_{k=0}^n D_{t,k}w_{t+k}\ell_{t+k}\right)
 &=c^{1-\sigma}+c^{-\sigma}\sum_{k=1}^n D_{t,k}c_{t+k}
      -c^{-\sigma}D_{t,n+1}|B_{t+n+1}|\\
 &=(c^{1-\sigma}+K_u)[1+O(1/u)]
          -\beta^n(R+K_u)[1+O((1+n)/u)] .
\end{align*}
Here the future consumption terms sum to
$K_u(1-\beta^n)+O(K_u/u)$ since $\sum k\beta^k<\infty$.
The sign gives coverage at or above $h+C(\log u)/u$
and failure below $h-C(\log u)/u$, taking $C$ sufficiently
large. As $h\le D\log(u)/\rdisc+O(1)$, the test includes
the upper date. This proves the rounding bounds. Since
$R\asymp u^{1+\chi}$, we have
$(R+K_u)/(c^{1-\sigma}+K_u)\asymp\min\{R c^{\sigma-1},R^{D/(1+\chi)}\}$,
which gives \eqref{a:rootcover}.

For $t\ge1$, large $R$ implies large $c$ by the settlement
bound in Proposition~\ref{a:bounds}, hence a large negative
preceding settlement by \eqref{a:child}. Applying the scale
estimates at that predecessor gives $c=u+O(1)$ and
$B_t^-\asymp u^{1+\chi+\sigma}$. Since
$R+K_u=\beta\gam u^{1+\chi}/(1-\beta)$, the change in $h$ is $O(1/u)$.
Conversely large $B_t^-$ forces large $c$ and hence large
$R$. This proves \eqref{a:logcover}.

For a free initial promise with $Y_0<0$,
we have $B_0<c_0$. By
\eqref{eq:slope}, \eqref{a:settlement} and the free condition
in \eqref{a:foc},
\begin{align*}
 (d+\theta_0)(H'_0-B_0)&=d[(1+\chi/\sigma)c_0-B_0]>0,\\
 \big[1+(1+\chi+\sigma)\theta_0\big](H'_0-B_0)
   &=(1+\chi/\sigma)c_0+g_{i_0}w_0-Y_0 c_0^\sigma>0 .
\end{align*}
Thus $\theta_0>-1/(1+\chi+\sigma)>-d$. The uniform estimate
\eqref{a:endpoint} bounds $Y_0^-$ independently of the
initial face and the transition matrix.
For a fixed negative face and inherited $c_0\downarrow0$,
$Y_0^-\sim |B_0|c_0^{-\sigma}$, so the first argument of
the minimum in \eqref{a:rootcover} applies. This proves the
last claims.
\end{proof}

\paragraph{A rare history.}\label{a:rarecoverage}
The horizon is lower semicontinuous at any history that retains
positive probability as primitives and the full allocation tree
converge, including the incoming face and promise. If coverage
fails through date $n$ at the limit, some finite continuation
has a strict shortfall. It remains possible and the shortfall
remains strict along the sequence. Losing a transition can,
however, shorten the horizon.

For example set $\chi=1,\ \sigma=2$, $\gam=1$, $\beta=e^{-.05}$.
In state 1 stay with probability $1-\epsilon$ or move to
state 2 with probability $\epsilon$. The other transitions
are $2\to3\to4\to1$. Put $h(v)=v^4-v$ and set
\[
 v_1=v_2=1.05,\qquad v_3=1.002,\qquad
 h(v_4)=\frac{(1+\beta)h(v_1)-h(v_3)}{\beta}.
\]
The last equation has a unique solution above one,
$1.09275814<v_4<1.09275815$, since $h$ is strictly increasing
there. Define $z_i=v_i^2$ and $g_i=z_i-z_i^{-1/2}>0$.
At the first best $c_i=z_i^{-1/2}$, earnings equal $z_i$ and
$H_i=-h(v_i)$. By construction $H_1=H_2$ and
$H_3+\beta H_4=(1+\beta)H_1$. Thus the fiscal values starting
in states 1 and 2 coincide at $H_1/(1-\beta)$. Their common
face is $-A=H_1/[(1-\beta)z_1]$, where $3.07806<A<3.07807$.
All other rows have one successor. The first best is compatible
and optimal in state 1 at that face under either a free or a
matching inherited promise.

Siblings have equal promises, so year $k$ earnings discounted
to the root equal $\beta^k z_{i_k}^2/z_1$. When $\epsilon=0$,
the first two payments total less than $2.152$, while the
first three exceed $3.148$. Thus $n_0=2$. For $0<\epsilon<1$
the chain is irreducible. The history $(1,2,3)$ delivers less
than $2.979$ through year two but more than $4.091$ through
year three. Every other branch covers by year two.
Thus $n_0=3$ although the allocation and bond price along the
surviving histories at $\epsilon=0$ never change.

\paragraph{A sufficient condition without optimality.}
If a fiscal tree has bounded public assets from date one on,
a single finite horizon works at all its nodes. To see this, let
$L=\sup_{t\ge1} B_t^-$ over all histories, and choose $z_*$
with $H_i(z_*)\ge0$ in every state. For $t\ge1$ put
$R_t=(X_t^--Lz_*)^+$. It vanishes for $\lambda_t\le z_*$.
Otherwise $H_t\ge0$, so $R_t\le\beta\E_t R_{t+1}$. Iteration and
Corollary~\ref{prop:nobubble} give $R_t=0$. Since $\ell_t\ge g_*$,
the earnings bound used in Theorem~\ref{a:exist} follows. Also
$B_t^-/c_t\le L\min\{1/c_t,z_* c_t^{\sigma-1}\}$ is bounded,
so the horizon in that proof is uniform from date one onward.
Increase it if necessary to cover the root.

A positive lower bound $m$ on promises suffices for bounded
assets since $X_t^-\le\max_i H_i(m)^-/(1-\beta)$. An upper
bound alone need not give coverage. In the example in
Section~\ref{a:insufficient}, use the high reference at the first
high draw. There
$(1-\beta)s\le-19/4<H_G(1)$, so $c_G(s)>1$ and subsequent
consumption never falls below one. Thus $\lambda_t\le1$ throughout
that fiscal tree.

\section{Optimality on the history tree}\label{a:proofshadow}

\subsection{The cost of changing an issue}

We prove Theorem~\ref{a:shadow}. The first step bounds the cost
of a change in settlement at fixed child promises. We then let
the promises vary jointly.

For functions evaluated in the promise coordinate $z$, put
\begin{equation}\label{a:mustar}
 \begin{aligned} G_i(c)=H'_i(z)&=\frac{c}{\sigma}(\sigma-1+(1+\chi)w_i(c)),\qquad
 U'_i(z)=\frac{c}{\sigma}(1-w_i(c)),\\
 \mu_i(z)&=\frac{1-w_i(c)}{\sigma-1+(1+\chi)w_i(c)} ,\end{aligned}
\end{equation}
where $w_i(c)=\gam c^\sigma(c+g_i)^{\chi}$. The slope $\mu_i$
increases strictly in $z$, ranges over $(-d,a)$ and is the
derivative of $U_i$ in the surplus coordinate $H_i$. Hence the
cost is strictly convex in that coordinate.

\paragraph{Secants of the minimum cost.}
Holding $i$ fixed, the two representations in
\eqref{a:decompose} suggest comparing the minimum discounted
labor cost and the minimum discounted consumption cost. Up to
the common factor $a+d$, these are
\[
 R_i(y)=C_i(y)-ay,\qquad S_i(y)=C_i(y)+dy.
\]
We show that $R_i$ is nonincreasing and $S_i$ is nondecreasing.
Write
\[
 \Gamma_R=\sup_{i,y\le v}[R_i(v)-R_i(y)],\qquad
 \Gamma_S=\sup_{i,y\le v}[S_i(y)-S_i(v)].
\]
Both suprema lie in $[0,C_0]$ by \eqref{a:costgap}. Indeed
$R_i(y)$ differs from $(a+d)y^-$ by a number in $[0,C_0]$,
and $S_i(y)$ differs from $(a+d)y^+$ by the same amount.

For $y\le v$, use the minimizing child promises at $y$ to
price the issue at $v$. By \eqref{a:forward} the settlements
increase by $h_j=(v-y)z_j/(\beta m)\ge0$, with
$\beta\sum_j P_{ij}h_j=v-y$. The immediate child costs are unchanged.
Subtracting $a(v-y)$ in the comparison \eqref{a:rowcost} gives
\[
 R_i(v)-R_i(y)
 \le\beta\sum_jP_{ij}[R_j(Y_j+h_j)-R_j(Y_j)]
 \le\beta\Gamma_R.
\]
Using instead the minimizing promises at $v$ and reducing the
issue gives $S_i(y)-S_i(v)\le\beta\Gamma_S$. Taking suprema
proves $\Gamma_R=\Gamma_S=0$. These two monotonicities give
the stated secant bounds.

\paragraph{Joint variations.}
Write $\delta$ for a change from an optimal policy and recompute
issues by \eqref{a:forward}. At each node the cost comparison
\eqref{a:rowcost} gives
\[
 \delta C_{i_t}(Y_t)\le
 \beta\E_t\big[\delta U_{t+1}+\delta C_{i_{t+1}}(Y_{t+1})\big],
\]
where $\delta C_i(Y)$ is the difference of the two values of
$C_i$. A variation at the initial date must respect any inherited
promise, and $\delta U_0+\delta C_{i_0}(Y_0)\ge0$. Summing the
inequalities through $n$ and using the secant bounds gives
\begin{equation}\label{a:var}
 0\le\delta G_n+\beta^n\E[\varrho_h\,\delta Y_n],
 \qquad G_n=\E\sum_{s=0}^n\beta^sU_s .
\end{equation}
Here $G_n$ with a date subscript denotes the cumulative cost in
this argument. For a change from $y$ to $y'$ and variations of
promises at dates $1,\ldots,n$, the same summation gives
\begin{equation}\label{a:directsecant}
 C_i(y')-C_i(y)\le
 \delta\!\left(\E_i\sum_{s=1}^n\beta^s U_s\right)
       +\beta^n\E_i[\varrho_h\,\delta Y_n].
\end{equation}
In each inequality $\varrho_h$ is the secant slope of the
conditional cost function at history $h$ of date $n$, evaluated
between the two settlements. If they agree take $\varrho_h=0$.
All these slopes belong to $[-d,a]$.

Maximizing over this interval separately at each history and
taking the right directional derivative in \eqref{a:var} along
any vector of promise changes $v$ gives
\[
 0\le \max_{\varrho}
 \{D G_n[v]+\beta^n\E\,\varrho_h D Y_h[v]\},
\]
where $D$ applied to a function denotes its differential.
The coefficient vectors of these linear forms in $v$ form a
compact convex set. If it omitted zero, strict separation would
give a direction with strictly negative maximum. Thus one
vector of terminal slopes makes all the prefix derivatives zero
at once.

To compute coefficients, a change in $y$ in \eqref{a:forward}
contributes $z_j/(\beta m)$ times that change to child $Y_j$
at fixed $z$. A change in $z_j$ holding $y$ fixed changes the
common face by $-bP_{ij}\dd z_j/m$. The chain rule for the
terminal slopes therefore gives the simultaneous equations
\begin{align}
 \theta_t&=\sum_{j\in J_{i_t}}Q_{t,j}\theta_{t+1,j},\qquad
 H'_t(\mu_t-\theta_t)+B_t(\theta_t-\theta_{t-1})=0
                      \quad(t\ge1),\label{a:prooffoc}\\
 0&=U'_0+(B_0-H'_0)\theta_0
                 \qquad\text{if the initial choice is free}.
 \label{a:freefoc}
\end{align}
For clarity, the first equality holds already at $t=0$.
On a prefix it holds up to $n-1$ and the second equality up
to $n$. This computation merely differentiates the budget
identities defining all faces. A diagonal limit over $n$ gives
a bounded adapted process on all histories. Neither endpoint
$-d,a$ can be attained, as a parent at that endpoint would
force all supported children there, and then \eqref{a:prooffoc}
would give a forbidden endpoint for each $\mu_j$.

\paragraph{Uniqueness on a given tree.}
For $t\ge1$ and $s=Y_{t-1}/\beta$,
\[
 \lambda_t H'_t
 =\frac{(\sigma-1)A_t+(1+\chi)\gam c_t(c_t+g_{i_t})^{\chi}}{\sigma}
 \asymp 1+|s|,\qquad
 |X_t|\asymp |s| .
\]
The first comparison is Lemma~\ref{a:tail}. The second is the
common-face budget with bounded sibling ratios. It includes
$X_t=0$ at $s=0$. Thus $|B_t|/H'_t$ is uniformly bounded.
Every bounded solution of \eqref{a:prooffoc} is a uniformly
integrable martingale under the pricing law, so
$\mu_t-\theta_t\to0$ almost surely under that law. In particular
\begin{equation}\label{a:limitmu}
        \theta_t=\E_t^{\Qq}\left[\lim_{n\to\infty}\mu_n\right].
\end{equation}
This proves uniqueness, also after resetting at any live node
with its current promise inherited. Compactness in
Section~\ref{a:compact} and diagonal extraction of the bounded
multipliers show that the joint graph of optimal plans and
multipliers is compact over compact parameter and settlement
sets with fixed support.

An additional estimate follows by multiplying the child
conditions in \eqref{a:prooffoc} by $Q_{t,j}$ and adding. Common
issuance gives the identity
\[
   \sum_j Q_{t,j} H'_j(\mu_j-\theta_j)=0 .
\]
Here $H'_j$ are comparable across siblings. Subtracting the
same endpoint from both sides and using the common sign of
the slacks gives, uniformly over all choices,
\begin{equation}\label{a:endpoint}
 a-\theta_t\asymp Y_t^{-\sigma/(\sigma-1)}
       \quad(Y_t\to+\infty),\qquad
 \theta_t+d\asymp |Y_t|^{-(\sigma+\chi)/(1+\chi)}
       \quad(Y_t\to-\infty).
\end{equation}
Indeed $a-\mu_j$ is comparable to $w_j$ at the positive end
and $d+\mu_j$ to $1/w_j$ at the negative end. Apply
Lemma~\ref{a:tail} to $w_j$.

\subsection{One-sided derivatives of the minimum cost}\label{a:envelope}
Write $\Theta_i(y)$ for the set of root multipliers of all
fiscal optima with that prescribed settlement and future
draws governed by state $i$. The following statements concern
the minimum over \emph{whole} future allocations and yield
\begin{equation}\label{a:onesided}
 C'_{i,+}(y)=\min\Theta_i(y),\qquad
 C'_{i,-}(y)=\max\Theta_i(y).
\end{equation}
To prove this fix one optimal tree at $y$, let $u\in\{-1,1\}$
and let $q$ be any limit along $h\downarrow0$ of
$[C_i(y+hu)-C_i(y)]/h$. At fixed $n$, try the same prefix
with additional changes $hv$ in future promises. By
\eqref{a:directsecant},
\[
             q\le\max_{\varrho}
               \{L_{\varrho}v+u\theta_0(\varrho)\}
                 \quad\text{for every }v .
\]
Here $L_{\varrho}$ is the coefficient row for dates $1,\ldots,n$
and $\theta_0(\varrho)$ is the root coefficient from the same
chain rule. The compact convex set of pairs
$(L_{\varrho},u\theta_0(\varrho))$ intersects
$\{0\}\times[q,\infty)$. Otherwise a separating functional
has nonnegative last coefficient, which cannot be zero since
some $L_{\varrho}$ vanishes, and normalization contradicts
the inequality. Sending $n\to\infty$ by diagonal extraction
gives $q\le u\theta_0$ on this tree by uniqueness.

For the reverse inequality take optimal trees at $y+hu$ and
a subsequence converging on every finite prefix to an optimal
tree at $y$ by Section~\ref{a:compact}. Move back by $-hu$ and
change those prefixes by $hv$. At each fixed depth, smooth
budget differentials converge, and all terminal slopes use
the same interval. The preceding separation yields
$-q\le-u\theta_0$ on the limiting tree. These inequalities give
\eqref{a:onesided}, including actual one-sided limits. At a strict
gap, subtracting a linear function with rational slope between
the two derivatives gives a strict local maximum. Such maxima
are countable, by using intervals with rational endpoints on which
they are unique maxima.

At any optimal child, exchanging its future for another optimum
at the same settlement keeps the total cost fixed. By
\eqref{a:limitmu} each unchanged child retains its own multiplier.
If the exchanged child's multiplier changed by $\delta$ the
parent's would change by $Q_{t,j}\delta$. With positive probability
on another child and a nonzero common face, that other child's
equation in \eqref{a:prooffoc} rules this out. With zero face
or one child the multiplier of the child in question equals
$\mu_j$ directly. Hence every optimally reached child settlement
has a single multiplier and $C'_{i_t}(Y_t)=\theta_t$ for $t\ge1$.
At a freely selected root with $B_0\ne H'_0$ the same
conclusion follows by exchanging the complete future and using
\eqref{a:freefoc}. No differentiability is required at an
arbitrary inherited root.

\section{Bond prices and compatible wages}\label{app:target}

\subsection{Limits under the pricing law}\label{a:qlimit}

\begin{proof}[Proof of Proposition~\ref{a:compat}]
We use the quantities in \eqref{a:target} on the class under
consideration.
Under $\Qq$, $\theta_t$ has a limit $\theta_\infty$ and the
spending path eventually enters a closed irreducible class,
visiting each of its states infinitely often. Indeed each supported
conditional probability exceeds a uniform positive lower bound
$\varepsilon$ by Lemma~\ref{a:tail}. On a finite graph a path
to a closed class exists within a uniform number of steps.
Apply the resulting probability lower bound in successive blocks
and then similarly inside the class. If $\theta_\infty=a$
then \eqref{a:limitmu} gives $c_t\to0$. Lemma~\ref{a:tail}
forces $Y_{t-1}\to+\infty$, $X_t\to+\infty$ and
$B_t\asymp c_t\to0^+$. If $\theta_\infty=-d$, then
$c_t\to\infty$, $Y_{t-1},X_t\to-\infty$ and
$-B_t\asymp c_t^{1+\chi+\sigma}$.

At an interior limit, put
$w_\infty=[1-(\sigma-1)\theta_\infty]/[1+(1+\chi)\theta_\infty]$.
For any fixed depth $m$, the maximum deviation of a descendant
multiplier at that depth from $\theta_t$ is bounded by
\[
 \left[(\E_t^{\Qq}\theta_\infty^2-\theta_t^2)/
                                      \varepsilon^m\right]^{1/2}
 \longrightarrow0 .
\]
The bound follows by conditional Jensen and the lower probability
of each descendant. By \eqref{a:prooffoc} and the uniform ratio
bound on $B/H'$, every positive-depth $\mu$ on this fixed
tree converges to the same limit. At depth zero use the almost sure convergence of $\mu_t$ proved above. Thus consumptions and promises approach
the statewise values for $w_\infty$ uniformly on every fixed
finite subtree. For each such depth, $X$ on its final layer is
eventually bounded by the same path-dependent constant
\emph{independent of $m$}, by \eqref{a:moments} on a compact
positive consumption interval around these finitely many limiting
values. The starting date for the bound may depend on $m$.
Sum the fiscal budgets $m$ steps under $\Pp$ and subtract the
corresponding identities for $x(w_\infty)$ evaluated at this
one fixed limiting wage. The differences in period surpluses vanish
and the remaining absolute error has upper limit at most
$C\beta^m$. Letting $m\to\infty$ yields
\[
 |X_t-x_{i_t}(w_\infty)|+|Y_t-y_{i_t}(w_\infty)|
 +|B_t-b_{i_t}(w_\infty)|\longrightarrow0 .
\]
The same comparison from each supported child proves these
limits simultaneously there. Common issuance at infinitely many
visits to each state now implies compatibility on the eventual class.
\end{proof}
\subsection{Signs relative to a compatible target}\label{a:proofshape}
Let $w^\circ>0$ be compatible on the reachable graph,
with each $b_i^\circ<0$. Superscript $\circ$ denotes evaluation
in \eqref{a:target} at this wage. As in Section~\ref{sec:entry}, the issues satisfy
$f_i<0$ and $y_i^\circ=\beta f_i(Pz^\circ)_i<0$.
Define
\[
 \theta^\circ=\frac{1-w^\circ}{\sigma-1+(1+\chi)w^\circ},\qquad
 e=Y-y_i^\circ,\qquad \delta=\theta-\theta^\circ .
\]
The weighted surplus $H_i(z_i^\circ)$ is allowed either sign.
The signs of interest in Proposition~\ref{a:shape} are
\begin{equation}\label{a:signs}
 \operatorname{sgn}\delta=\operatorname{sgn}e,\qquad
 Y<0\ \Longrightarrow\
 \operatorname{sgn}e=\operatorname{sgn}(b-f_i)
        =\operatorname{sgn}(Y_j-y_j^\circ)\quad(j\in J_i).
\end{equation}

\begin{proposition}[Preservation of negative regions]\label{a:clip}
The signs \eqref{a:signs} hold whenever $Y\le y_i^\circ$.
They also hold if the entire subtree including the current node
has nonpositive settlements. In particular, they apply relative
to \emph{either} boundary of any interval between two such targets.
These claims require no lower bound on the common wage beyond
positivity.
\end{proposition}

\begin{proof}
We first construct a change of a complete fiscal tree.
Choose $\epsilon=-1$ for movements from below the target,
$\epsilon=1$ for movements from above. In the latter case assume
that all settlements are nonpositive. Write
$D=\epsilon(Y-y_i^\circ)$ and use $D_j$ for the child differences.
Starting at $D>0$, a new settlement may be prescribed anywhere
in $0\le\Delta\le D$. We can give all children promises
between their old and target levels and ensure simultaneously
\begin{equation}\label{a:cliprow}
          0\le \Delta_j\le D_j^+\qquad(j\in J_i).
\end{equation}

Here is the row construction. The old face $b$ is nonpositive
because we start below a negative target or impose the
nonpositive-subtree condition. Write $b_0=f_i$,
$r=\epsilon(b-b_0)$, and $v_j=\epsilon(z_j-z_j^\circ)$.
At a proposed nonpositive face $b_0+\epsilon u$ and signed
promise change $v$ from target, the signed child settlement gap is
\[
 d_j(u,v)=u z_j^\circ+(b_0+\epsilon u)v
       -\epsilon[H_j(z_j^\circ+\epsilon v)-H_j(z_j^\circ)] .
\]
It is strictly decreasing in $v$, increasing in $u$, and
$d_j(r,v_j)=D_j$.

If $r\ge0$, move $u$ from $r$ to zero. Take
$\Delta_j=\max\{d_j(u,v_j),0\}$ along this segment.
It lies between $d_j(u,v_j)$ and $d_j(u,0)=u z_j^\circ$
in either order, so the indicated signed change $\nu_j$
exists uniquely between $v_j$ and zero and varies continuously.
This gives \eqref{a:cliprow}. At the start the promise is unchanged
except at $D_j<0$, where $\nu_j<v_j$. At these children
the signed weighted face changes by $b(\nu_j-v_j)\ge0$.

If $r<0$, start instead at $u=0$ and put
$\Delta_j=D_j^+$. For $D_j>0$, $v_j<0$ and
$d_j(0,v_j)>D_j$, so $\nu_j\in(v_j,0)$. For $D_j\le0$
use $\nu_j=0$. The signed weighted face again weakly
increases in every child. For $D_j>0$ this follows from unchanged
settlement and, writing $\zeta_j=z_j^\circ+\epsilon\nu_j$, $\epsilon[H_j(\zeta_j)-H_j(z_j)]>0$.
For $D_j\le0$ the old signed weighted face gap is
\[
  r z_j^\circ+bv_j
     =D_j+\epsilon[H_j(z_j)-H_j(z_j^\circ)]\le0 ,
\]
using the left expression when $v_j\ge0$ and the right one otherwise.

In either construction the initial signed parent gap is therefore
at least $D$ by the common-issue budget. Upon reaching $u=0$,
move the signed promise changes continuously to zero, leaving the
target face fixed. This reduces each remaining $\Delta_j$
to zero while keeping \eqref{a:cliprow}. The parent gap is then
zero. Continuity proves the row claim.

Apply these choices at every history with positive prescribed
gap. Where the new gap is zero use the target throughout the
future. The constructed consumption at each future node is between
the old and target consumptions. Its cost is summably bounded by
the sum of their costs. Its settlement is between the old and
target settlements, so the terminal terms vanish in discounted
conditional mean at every history. Summing the budgets gives a
fiscal tree. At every date the quantity
$U_j-\theta^\circ H_j$ weakly falls by strict convexity in
consumption and its minimum at target.

On an optimal tree prescribe the \emph{unchanged} parent
settlement. If some $D_j<0$, its entire future is replaced by
the target, a strict reduction in the sum just compared because
the old child settlement differed from target. This would strictly
save cost at the prescribed parent settlement. Hence every
$D_j\ge0$. A zero child gap is absorbing by strict support
in Theorem~\ref{prop:opt}. Repeating the comparison at any
descendant proves that no supported path leaves this closed region.

Consequently $\epsilon(\theta_\infty-\theta^\circ)\ge0$ under
$\Qq$ by Proposition~\ref{a:compat}. Indeed an interior limiting
wage gives limiting statewise settlements strictly increasing
in the limiting shadow, since $z_j$ and $H_j$ increase with it
and the matrix $\beta P(I-\beta P)^{-1}$ has positive row sums.
The two endpoint limits send settlements to the respective
infinities. The pricing mean now gives $\epsilon\delta>0$
when $D>0$. Equality would force the shadow constant throughout
the future, hence target promises and settlement by
\eqref{a:prooffoc} and present value.

If $\epsilon(b-b_0)\le0$, $D_j\ge0$ forces
$\epsilon(z_j-z_j^\circ)\le0$ for every child. But at $b\le0$,
\[
 \delta_j=\frac{H'_j(\mu_j-\theta^\circ)-b\delta}
                      {H'_j-b}.
\]
Every $\epsilon\delta_j$ would be strictly below
$\epsilon\delta$, contradicting the pricing mean. We conclude
$\epsilon(b-b_0)>0$. A child with $D_j=0$ would then have
$\epsilon(z_j-z_j^\circ)>0$ and $\epsilon\delta_j>0$ by
the same formula, contrary to absorption. This proves the
strict signs. In particular a start below the upper of two targets
stays below it, so the entire tree has negative settlements and
the argument applies also to the lower boundary.
\end{proof}

\subsection{Crossing zero settlement}

For $w^\circ\ge1/(1+\chi)$ we prove \eqref{a:signs}
\emph{everywhere}, allowing visits to the positive region.
The additional hypothesis is exactly $\theta^\circ\le d\chi/\sigma$.

\paragraph{The local calculation.}
Take any collection of bounded prefix multipliers in $[-d,a]$
satisfying \eqref{a:prooffoc} at the row. Suppose all its children
have $\delta_j\ge0$ if $e_j>0$ and $\delta_j\le0$ if $e_j<0$.
At $e_j=0$ either sign is allowed. For $b<0$ each $\delta_j$ is
a strict convex combination of $\delta$ and $\mu_j-\theta^\circ$,
and $z\mapsto bz-H_j(z)$ is strictly decreasing.

If $f_i<b<0$, a strictly negative minimum child
$\delta_j$ would imply $e_j\le0$ and hence $z_j>z_j^\circ$.
But $\mu_j-\theta^\circ>0$ and $\delta$ averages the child
values, a contradiction to the convex combination. Thus all
$\delta_j\ge0$. A strictly negative $e_j$ would now require
$\delta_j=0$ despite $z_j>z_j^\circ$, again impossible.
Consequently every $e_j\ge0$ and $bz_j>f_i z_j^\circ$.
For $z_j<z_j^\circ$ the latter follows immediately from the
negative faces. Otherwise use
\[
 bz_j-f_i z_j^\circ
       =e_j+[H_j(z_j)-H_j(z_j^\circ)]
\]
and observe that equality would force $b=f_i$.
Averaging gives $e>0$. When $b<f_i$, a strictly
positive maximum child would require $e_j\ge0$, hence
$z_j<z_j^\circ$, contrary to the same convex combination.
Then $e_j\le0$ because $e_j>0$ would force $\delta_j=0$ with
$\mu_j-\theta^\circ<0$. The products satisfy
$bz_j<f_i z_j^\circ$ by the same identity for
$z_j\le z_j^\circ$ and directly otherwise. Hence $e<0$.
At $b=f_i$ the two extremum arguments with weak
comparisons of promises imply $\delta_j=0$ for every child,
forcing $z_j=z_j^\circ$ and $e=0$.

At $b\ge0$ one has $e>0$. If $\delta\le0$, a negative child
$\delta_j$ would imply $e_j\le0$ and
\[
 H_j(z_j)\ge bz_j-y_j^\circ>bz_j,\qquad
 bz_j-y_j^\circ>H_j(z_j^\circ).
\]
Thus $b<c_j$ and $\mu_j>\theta^\circ$.
But the first-order equality would require
\[
 H'_j(\mu_j-\theta^\circ)
                 +(b-H'_j)\delta_j=b\delta\le0 .
\]
Its left side is positive if $b\le H'_j$. Otherwise
$\delta_j\ge-d-\theta^\circ$ gives a lower bound of
$d(1+\chi/\sigma)c_j-(d+\theta^\circ)b>0$, using
$U'_j+d H'_j=d(1+\chi/\sigma)c_j$. Hence no negative child is possible
when $\delta\le0$, proving $\delta\ge0$.
In all cases the weak sign restriction travels from the children
to the parent by algebra alone.

\paragraph{The sign of the marginal cost.}
For the comparison at this wage choose a smooth initial cost
function $D_i^0$. Specifically, define $z_i(v)$ by
\[
 H_i(z_i(v))=H_i(z_i^\circ)+v-y_i^\circ,\qquad
 D_i^0(v)=U_i(z_i(v)).
\]
Here $H_i$ is strictly increasing in the promise and has full
range. The derivative of $D_i^0$ is $\mu_i(z_i(v))$.
It lies in $(-d,a)$ and its difference from $\theta^\circ$
has the sign of $v-y_i^\circ$. Also $D_i^0-C_i$ is bounded.
Indeed $U_i-aH_i$ is bounded at high promises and $U_i+dH_i$
at low promises, so \eqref{a:costgap} applies.

Let $D^{n+1}$ be the minimum in the one-period comparison
\eqref{a:rowcost} with $D^n$ in place of the child costs.
Each minimum exists by continuity, nonnegativity and coercivity
of the current child costs. Evaluating the two objectives at
the same choices gives
$\|D^{n+1}-C\|_\infty\le\beta\|D^n-C\|_\infty$.
Thus $D^n$ converges uniformly to $C$. The secant bounds
$[-d,a]$ carry from $D^n$ to $D^{n+1}$ by holding the child
promises fixed as in Appendix~\ref{a:proofshadow}.

At a differentiability point of $D_i^n$, fix minimizing choices
over the $n$ levels. With issues determined by \eqref{a:forward},
the objective is smooth in the initial settlement and those
promises. Its derivative in the settlement equals $(D_i^n)'$,
since this objective touches the minimum from above. All its
promise derivatives vanish. The chain rule therefore gives
\eqref{a:prooffoc} at each row with final slopes $(D_j^0)'$.
Applying the local calculation successively gives
$(D_i^n)'(y)\ge\theta^\circ$ to the right of $y_i^\circ$
and $(D_i^n)'(y)\le\theta^\circ$ to the left. Absolute
continuity and uniform convergence show that
$C_i(y)-\theta^\circ y$ is nonincreasing on the left and
nondecreasing on the right.

By \eqref{a:onesided} every multiplier on any infinite optimizing
tree now satisfies the weak sign condition at every node.
At $y_i^\circ$ strict support proved in Theorem~\ref{prop:opt}
gives $\theta=\theta^\circ$. If $\delta=0$ elsewhere,
the row calculation forces all child deviations $\delta_j$ to
vanish. Their first-order equations then give $z_j=z_j^\circ$.
Repeating at every descendant would give $y=y_i^\circ$ by
present value. The parent sign is thus strict off the target.
For $b<0$ and $b\ne f_i$, a zero child gap would
require $\delta_j=0$ with $\mu_j-\theta^\circ$ of the same
strict sign as $\delta$, impossible by the convex combination.
This proves \eqref{a:signs}. On compact settlement sets a
positive distance from the target, compactness of the joint
graph bounds $|\delta|$ away from zero.

\subsection{Positive marginal cost at a nonnegative settlement}
\label{a:positiveprice}
Even without a compatible target, every optimum
at $y\ge0$ has $\theta>0$. To see this, $b\ge0$. A child with
$Y_j\le0$ has $b\le S_j<c_j$ and $w_j<1$.
If also $\theta_j\le0$, then
$U'_j+(b-H'_j)\theta_j>0$. For
$b\le H'_j$ this is immediate and otherwise the expression
is at least $d[(1+\chi/\sigma)c_j-b]>0$. Thus when $\theta\le0$
any nonpositive child multiplier requires strictly positive child
settlement.

If $\theta<0$, stop the bounded pricing martingale when it first
becomes nonnegative. On the event of never stopping the settlements
stay positive. A negative limiting multiplier is impossible by
Section~\ref{a:qlimit}. A limit of $-d$ sends $Y$ to $-\infty$.
A negative interior limit gives a limiting wage above one and
strictly negative weighted surpluses and settlements in every
state of the eventual class. The stopped limit is consequently
nonnegative almost surely, contradicting its negative mean.
If $\theta=0$, a negative child would have positive settlement,
just excluded. All child multipliers are then zero. Repetition
forces first-best consumption throughout the future, inconsistent
with $y\ge0$ since all first-best surpluses are negative.
This proves strict positivity.

\subsection{Mean returns and forecast errors}\label{proof:rates}
\textit{Proposition~\ref{a:rates}.}
\begin{proof}
By Proposition~\ref{a:bounds} and stationarity, $\log q_t$ and
$\log\lambda_{t+1}-\log\lambda_t$ are bounded. Truncate each log
promise to $[-m,m]$. The expected difference is zero, and the
absolute difference is bounded by the original one. Dominated
convergence gives $\E^{\nu}\log\mathcal Z_{t+1}=0$ without requiring
integrability of the log level. Euler pricing gives
$r_t=\rdisc-\mathcal D_t-\E_t\log\mathcal Z_{t+1}$.
Taking expectations and applying strict Jensen gives
\eqref{a:rateid} and its equality case.

On a nonstationary plan the change in log marginal utility
can have a nonzero long-run average. But the first equation
of \eqref{a:foc} gives a second way to price the bond,
\[
             q_t=\beta\,\E_t h_{t+1}/h_t .
\]
From date one on, $h_t\asymp\min\{1,\lambda_t\}$ uniformly in
the matrix. Indeed $c_t\asymp f(Y_t/\beta)$ by
Appendix~\ref{a:boundaryP}. At large positive settlements the
growth of $\lambda_t$ is offset by $a-\theta_t$ in
\eqref{a:endpoint}. Elsewhere $a-\theta_t$ is bounded away
from zero by that estimate and compactness in
Proposition~\ref{a:allP}.

The log changes in $h_t$ are therefore bounded, and
$|\log h_T|\le C+\sigma\log(1+T)$ for each fixed start.
The realized average change tends to zero. Replacing each
change by its conditional expectation preserves this limit
almost surely and in $L^1$ by the martingale strong law and
boundedness. This proves \eqref{a:ratepathmain}. For a most
likely successor $k$, put $x_j=h_{t+1,j}/h_{t+1,k}$. Then
\[
 0\le\mathcal D_t^h\le\sum_jP_{ij}(x_j-1-\log x_j)
                     \le C(1-P_{ik})
\]
by the uniform ratio bound and $x_k=1$. The finite-chain
strong law gives \eqref{a:ratelower}. Appendix~\ref{a:proofrates}
constructs the two-state sequence with arbitrarily negative
mean returns.
\end{proof}

\textit{Corollary~\ref{a:certainty}.}
\begin{proof}
At equality the next promise is known. The pricing and physical
probabilities coincide, so the stationary bounded shadow is a
martingale under $\Pp$. Its squared increment has expectation
zero. Thus the shadow stays constant, including on all finite
supported continuations from almost every plan. Equation
\eqref{a:foc} then gives a constant wage. By irreducibility
and present value it is compatible, and the stationary law
conditional on it is the corresponding target law. At a common
wage the promise increases strictly with spending. Hence
spending must be known one period ahead. Conversely, at such
a target the dispersion vanishes.
\end{proof}

\paragraph{Stationary lower bound.}
By stationarity and the bounded log increments of $h_t$,
the truncation argument also gives
$\E^{\nu} r_t=\rdisc-\E^{\nu}\mathcal D_t^h$. The most likely
successor estimate above bounds this dispersion by $Cu(P)$
in expectation and proves \eqref{eq:rateband}.

\subsection{Mean rates at constant taxes}\label{a:proofrates}

To complete Proposition~\ref{a:rates}, fix $\sigma=2,\ \chi=1$,
$\gam=1$ and any $\beta\in(0,1)$. For small $\varepsilon>0$,
take
\[
 (c_L,c_H)=(\varepsilon^5,\varepsilon^7),\qquad
 (\ell_L,\ell_H)=(1,\varepsilon^{-4}),\qquad g_i=\ell_i-c_i.
\]
The common net wage is $\varepsilon^{10}$ and
$z_H/z_L=\varepsilon^{-4}$. The surpluses are
$S_L=\varepsilon^5-\varepsilon^{10}$ and
$S_H=\varepsilon^7-\varepsilon^6$. Set
\[
 P_{HL}=\tfrac12,\quad q_H=\tfrac\beta2(1+\varepsilon^4),\quad
 b=\frac{S_H}{1-q_H},\quad q_L=1-\frac{S_L}{b},\quad
 P_{LH}=\frac{q_L/\beta-1}{\varepsilon^{-4}-1}.
\]
Then $b<0$, $q_L\sim(1-\beta/2)/\varepsilon$ and
$P_{LH}\sim(1-\beta/2)\varepsilon^3/\beta$. Both rows have
full support for sufficiently small $\varepsilon$. The two budgets
and Euler equations hold exactly. Within each economy the
allocation is bounded, so iterating the budgets gives
\eqref{a:target} with common face $b$.
Theorem~\ref{prop:opt} gives a stationary Ramsey law.
Its mass on $L$ is $1/(1+2P_{LH})\to1$ and its mean log return
tends to $-\infty$.

There is also an ordering of mean rates across targets of a fixed
economy. Let $\mathcal D_i(w)=\log(Pz(w))_i-(P\log z(w))_i$.
Implicit differentiation gives
\[
 e_j=\frac{d\log z_j}{d\log w}
   =-\frac{\sigma}{\sigma+\chi c_j/(c_j+g_j)},\qquad
 \frac{d\mathcal D_i}{d\log w}
    =\frac{\operatorname{Cov}^{P_i}(z_j,e_j)}{(Pz)_i}.
\]
At a common wage, an increase in $g_j$ lowers $c_j$ and raises
hours. Thus $z_j$ rises and $e_j$ falls. The covariance is
nonpositive, strictly so when spending differs across supported
children. In an irreducible economy with such a row, the target with
the higher wage has the higher mean log return.

\subsection{An upper bound on issuance}\label{app:issuance}

\begin{proof}[Proof of Proposition~\ref{prop:expbound}]
Consider $s=Y_t/\beta>0$ in \eqref{a:settlement}. Put $h_j(u)=H_j(u^{-\sigma})$,
$D_j(u)=(g_j+u)^{1+\chi}-g_j^{1+\chi}$ and let
$\mathcal A[f]=\E_t\sum_{k\ge1}\beta^{k-1}f_{i_{t+k}}(c_{t+k})$.
Put $R=P(\Id-\beta P)^{-1}$. Then $\mathcal A[h]=s$. By \eqref{a:flow}, fixing $s$ reduces the
continuation problem to minimizing $\mathcal A[D]$.

Choose $c>0$ with $h_*(c)=(1-\beta)s$. As in \eqref{a:explicit},
give every child consumption $c$ and issue $s c^\sigma$.
The new scale $s'_j=(s-h_j(c))/\beta$ is at least $s$. Repeat the
rule. Trial consumption never exceeds $c$, and the increments in $s$
are bounded by $\max_j[h_*(c)-h_j(c)]/\beta$. Thus the trial has
finite cost and vanishing discounted terminal value.

For the optimum write $m_c=\E_t c_{t+1}$. Convexity, nonnegativity
and comparison with the trial give
\[
 D_*(m_c)\le\E_t D_{i_{t+1}}(c_{t+1})\le\mathcal A[D]
 \le [R D(c)]_i\le K_i D_*(c)\le D_*(K_i c).
\]
The last two steps use $D_j'/D_*'\le(g_j/g_*)^{\chi}$, $K_i\ge1$
and $D_*(0)=0$. Hence $\E_t\lambda_{t+1}\ge m_c^{-\sigma}\ge(K_i c)^{-\sigma}$.
By \eqref{a:settlement}, $B_{t+1}\le K_i^\sigma\mathcal S_*(c)/(1-\beta)$.
Maximizing $c-\gam c^{D+1}$ gives the second bound.
\end{proof}

\paragraph{Issuance above the fixed-price benchmark.}
Let $\beta=.951229424500714$, $\sigma=2$, $\chi=2$, $K=930$,
$R=6/11$ and $\gam=R/K^3$. In the order $O,L,M,J$ set
\[
 P=\begin{pmatrix}
 0&1&0&0\\0&0&\alpha&1-\alpha\\0&1&0&0\\1&0&0&0
 \end{pmatrix},\qquad
 c=(1/2,30,1,3),\qquad g_i=K/c_i-c_i .
\]
Every state has $c_i(c_i+g_i)=K$, so $w=R/K$ and
$S_i=c_i-R/c_i$. Put
\[
 b=\frac{900\cdot26}{11\beta},\qquad d=31/11,\qquad
 \alpha=\tfrac98\left(\frac{b-S_L}{900\beta d}-\tfrac19\right).
\]
Here $.903<\alpha<.904$. The due faces $(0,b,d,d)$ obey every
budget. Indeed $q_O b=\beta b/3600=13/22=-S_O$,
$q_Ld=900\beta[\alpha+(1-\alpha)/9]d=b-S_L$,
$S_M+q_M b=5/11+\beta b/900=d$, and $S_J=d$.
Both children of $L$ inherit $d$. The plan is optimal by
Theorem~\ref{prop:opt}, also with free initial consumption
in state $O$ at $B_0=0$ since the sum of discounted $H$ is then
fixed at zero. The chain is irreducible and the issue $b$ recurs
almost surely. Yet
\[
 B_{\rm L}<\frac4{5(1-\beta)}(5\gam)^{-1/4}<2150<2236<b .
\]
The large face issued in $O$ raises only $13/22$. In $L$ the
government covers the remaining liability after taxes by
selling a much smaller face at a price above par.

\section{Initial choices and first-best separation}
\label{app:entry}
We prove the settlement ordering in Section~\ref{sec:entry}
(Theorem~\ref{a:initial}) and the separation result in
Section~\ref{sec:fb} (Proposition~\ref{prop:separator}).

\subsection{The tax cutoff and the relevant branch}
Suppress the current state.
Let $c^*$ solve $w(c)=1$, set $z=c^{-\sigma}$ and let
$B^{\mathrm{tax}}=(1+\chi/\sigma)c^*$. At any free optimum,
\begin{equation}\label{a:threshold}
  U'(z)=(G(c)-B_0)\theta,\quad
  G(c)-U'(z)/a=(1+\chi/\sigma)c w(c),\quad U'(z)+d G(c)=d(1+\chi/\sigma)c .
\end{equation}
If $c<c^*$, then $U'(z)>0$ and $B_0<G(c)$. Indeed at $y\ge0$
use Section~\ref{a:positiveprice}. At $y<0$, $B_0<S(c)<c$.
Having $B_0\ge G(c)$ would imply $U'(z)\le d(B_0-G(c))$,
contradicting the last identity. Thus $\theta>0$ and
$B_0<(1+\chi/\sigma)c w(c)<B^{\mathrm{tax}}$. If $B_0\ge-g$ and $c\ge c^*$, then
$S(c)\le S(c^*)=-g$, since $S$ decreases on this interval.
Hence $y\ge0$ and $\theta>0$. Equality $c=c^*$ requires
$B_0=B^{\mathrm{tax}}$. For $c>c^*$, \eqref{a:threshold} gives $B_0>G(c)$,
and $\theta<a$ implies $B_0>(1+\chi/\sigma)c w(c)>B^{\mathrm{tax}}$. All free optima
therefore obey the thresholds in the paper. For $B_0\ge-g$ the
minimum cost is strictly increasing. Holding any optimal $c$
fixed while slightly decreasing $B_0$ reduces future cost by
\eqref{a:onesided} and the strict positivity of its multiplier.
Continuity implies that on every compact interval of such faces
only the left endpoint can minimize cost.

\subsection{Strict ordering of settlements}
Write $y(c,B_0)=B_0 z-H_i(c^{-\sigma})$ and $y_*=z^*(B^{\mathrm{tax}}+g)>0$.
Its derivative in consumption is $z_c(B_0-G(c))$. At $B_0\le0$
it is strictly increasing onto $\R$. At $B_0>0$ it decreases
and then increases, and the minimum at $G(c)=B_0$ rises strictly
with $B_0$. At $B_0<B^{\mathrm{tax}}$ every optimum lies on the increasing
branch. If in addition $y\ge0$, then $c<c^*$ by
\eqref{a:threshold} and Section~\ref{a:positiveprice}, implying
$y<y(c^*,B_0)<y_*$. At $B_0>B^{\mathrm{tax}}$ every optimum lies on the
decreasing branch with $c>c^*$ and $y>y_*$ by comparison of
the minima. At $B^{\mathrm{tax}}$ the only optimal current choice is $c^*$.

On the selected open branch denote current cost by
$\mathcal U(B_0,y)=U(c(B_0,y))$. Differentiation gives
\[
 c_{B_0}\big|_y=\frac{c}{\sigma(B_0-G(c))},\qquad
 \mathcal U_{B_0}=\frac{N(c)}{B_0-G(c)},\qquad
 N(c)=\frac{\gam c(c+g)^{\chi}-c^{1-\sigma}}{\sigma}.
\]
$N(c)$ is strictly increasing and zero at $c^*$. When $B_0<G(c)$
and $c\le c^*$, the derivative of $\mathcal U_{B_0}$ in $c$ is
strictly negative and $c_y>0$. When $B_0>G(c)$ and $c\ge c^*$
the derivative is positive and $c_y<0$. In both regions
$\mathcal U_{B_0y}<0$. For $B_0<G(c)$, $c>c^*$ and $y\le0$
use $\mathcal U_y=U'(z)/(B_0-G(c))$. Substitution of
$B_0=c-w(c+g)+yc^\sigma$ gives
\begin{equation}\label{a:invderiv}
 \frac{1}{\mathcal U_y}
 = 1+\chi+\sigma(1+g/c)
   +\frac{\chi+\sigma(1+g/c)}{w-1}
   +\frac{\sigma |y|c^{\sigma-1}}{w-1}.
\end{equation}
It is positive and strictly decreasing in $c$ at fixed $y$
since $c w'(c)>\sigma w(c)$. Here $c_{B_0}|_y<0$, so again
$\mathcal U_{yB_0}<0$.

Suppose $B_1<B_2$ on the same side of the threshold have
optimal $y_1\ge y_2$. The indicated branch is smooth throughout
$[B_1,B_2]\times[y_2,y_1]$ by monotonicity of the minimum
settlement where $B_0>0$ and strict interiority of the second
choice. Above the cutoff the smallest consumption in this
rectangle is $c(B_1,y_1)>c^*$. Below the cutoff, if $y_1\ge0$,
the largest is $c(B_1,y_1)<c^*$. Otherwise all settlements
are negative. Hence the strict cross derivative holds throughout.
If $y_1>y_2$, the two optimality inequalities imply
\[
 \mathcal U(B_1,y_1)-\mathcal U(B_1,y_2)
 \le C_i(y_2)-C_i(y_1)
 \le\mathcal U(B_2,y_1)-\mathcal U(B_2,y_2),
\]
contrary to integration of that derivative. Equality of settlements
would require the same $-C_i'(y)$ to equal both current marginal
costs $\mathcal U_y(B_j,y)$, impossible by the strict derivative
and Section~\ref{a:envelope}. Across the cutoff use the strict
comparisons with $y_*$. All initial optimal settlements are
therefore strictly ordered.

At any face the optimal choices are compact and the graph is
closed locally. The open intervals between extreme settlements
at ties are disjoint and each contains a rational number. There
are consequently at most countably many ties. Optimal settlements
approach the minimum at a tie from lower faces and the maximum
from higher faces by ordering and compactness. By the signs of
$c_y$, initial consumption jumps up at a tie below $B^{\mathrm{tax}}$ and down
at a tie above it as the face increases. Away from a tie, compactness
gives continuity in the sense of convergence of every sequence
of optimizing initial choices. If a first best is fiscally possible
on the reachable graph, \eqref{a:signs} with $w^\circ=1$ and
strict ordering place $y$ and thus the sign of $\theta$ on the
corresponding side of the first-best target at all other faces.
Below the positive cutoff $B_0<G(c)$, so the free initial labor
tax has the sign of $\theta$. This gives the additional subsidy
region below the matching first-best face.

\subsection{Separation by a balanced-budget comparison}\label{app:separation}

\begin{proof}[Proof of Proposition~\ref{prop:separator}]
Write $y_i^*=-\beta A(Pz)_i$. Theorem~\ref{a:initial} orders
$Y_0$ relative to $y_{i_0}^*$ because the first best is optimal
at $-A$. Proposition~\ref{a:shape} proves the lower side,
absorption, and propagation of the upper side whenever $Y_t<0$.
Since each $P^n$ is stochastic,
$G_i\ge\beta\Delta/(1-\beta)$ in every state. Thus
\eqref{eq:patientfb} suffices for $G_i\ge K$. It remains to exclude a child at or below its target after
$Y_t\ge0$. Online Appendix~\ref{m:separation} does so under
\eqref{m:barrier}. We give a separate argument using \eqref{eq:balancetest}.

Set $D_i(y)=C_i(y)-ay$. This function is nonincreasing by the
secant bound in Theorem~\ref{a:shadow}. Since $U-aH=(a+d)L$,
$D_i(y)$ minimizes the expected discounted sum of $(a+d)L$
from the next date on subject to settlement $y$. In particular
the first best attains $D_i(y_i^*)$. Zero issues and balanced
budgets in all future periods are feasible at zero settlement.
The solution $c_i^0$ is unique and smaller than $c_i$ because
$H_i$ decreases strictly in consumption from infinity to minus
infinity and $H_i(c_i)=-g_i z_i$. Consequently
\[
 D_i(0)-D_i(y_i^*)\le -(a+d)G_i .
\]

At fixed $Y_t\ge0$, write $u_k$ for child consumptions, and
$b=Y_t/(\beta\E_t u_k^{-\sigma})\ge0$ for the common issue.
If $Y'_j=b u_j^{-\sigma}-H_j(u_j)\le y_j^*<0$ in some
supported state $j$, then $u_j<c_j^0$. Raise $u_j$ to $c_j^0$
and recompute $b$. It weakly rises. At every unchanged child
the settlement weakly rises, so the best attainable $D_k$
cannot rise. At the changed child the new settlement is
nonnegative. Measured at that child, the cost increase today is
\[
 (a+d)[L_j(c_j^0)-L_j(u_j)]<
 (a+d)[L_j(c_j^0)-L_j(0)]\le(a+d)G_j.
\]
Future shifted cost falls by at least this last amount.
Indeed the old cost is at least $D_j(y_j^*)$ and the new
one at most $D_j(0)$. Complete every child with an optimal
fiscal continuation. This strictly reduces the parent's cost
because the parent settlement is unchanged and $P_{i_tj}>0$.
The contradiction proves the upper side by induction. The
same argument starts from a given inherited settlement.
\end{proof}

\Needspace{20\baselineskip}
\paragraph{A case beyond the one-period comparison.}
Take $\sigma=2,\ \chi=1$, $\gam=1/1.001$, $\beta=.999375$,
$A=1.6024$, $c=(1,.999999)$, and $g_i=1.001/c_i^2-c_i$.
All decimals are exact. Each row of $P$ is uniquely determined
by \eqref{eq:fbhole} and the row sum. Substitution gives
$.468<P_{12},P_{21}<.470$ and $.001\le g_i<.001004$.
At $.99968$ the surplus $H_i$ is strictly negative in both
states. Hence $c_i^0+g_i<1.000684$ while $c_i+g_i\ge1.001$.
It follows that
\[
 G_i/\gam\ge1599(1.001^2-1.000684^2)>1.000684^2,
\]
which verifies the new test.

In contrast no trial face in \eqref{m:barrier} can work.
Use the notation there and fix a row $j$. Put
$m=\max_k(c_k+g_k)<1.002$, $v=\max_k|y_k^*|<1.602$,
$r^2=\E_j \tilde c_k^2$. Its second inequality would imply
$c_0^2<m^2-r^2$. Its first inequality and the equations
for the trial promises give
\[
 \frac1{\sqrt{m^2-r^2}}<\frac1{c_0}\le-\psi_j
 =\beta\E_j[|y_k^*|+\gam(\tilde c_k+g_k)^2-1/\tilde c_k]
 \le v+\gam m^2-1/r .
\]
Here $\E_j(1/\tilde c_k)\ge1/r$, and the second inequality of
\eqref{m:barrier} bounds $\E_j(\tilde c_k+g_k)^2$ by $m^2$.
But $1/r+1/\sqrt{m^2-r^2}\ge2\sqrt2/m>v+\gam m^2$.
Thus the two tests together cover strictly more economies
than \eqref{m:barrier} alone.

\paragraph{Limits of both tests.}
Keep $c,g,\gam,\sigma,\chi$ as above but take $\beta=.999$ and
$A=1.0015$. Again solve \eqref{eq:fbhole} row by row. Now
$.749<P_{12},P_{21}<.751$. The same upper bounds on $m$ and
$v$ still exclude \eqref{m:barrier}. Since $H_i(.99965)>0$,
$c_i^0+g_i>1.00065$. Using $c_i+g_i<1.001003$ gives
\[
 G_i/\gam \le 999(1.001003^2-1.00065^2)<.706
      < 1.00065^2-.001004^2 < [L_i(c_i^0)-L_i(0)]/\gam .
\]
These parameters satisfy the first-best budgets while failing
both sufficient tests. Whether a crossing is optimal in this
case remains unresolved.

\Needspace{21\baselineskip}
\subsection{Two targets and first-best separation}\label{app:selectioncheck}

For Proposition~\ref{syn:fixed}, set $\sigma=2,\ \chi=1$ and $\gam=1/2$.
Use the annual discount factor rounded to fifteen decimal places.
\begin{equation}\label{syn:250}
 \begin{aligned}
 \beta&=.951229424500714,\quad g=(1,53/3),\\
 P_{LH}&=\tfrac18(.996/\beta-1),\qquad
 P_{HL}=\tfrac98[1-(1-53/750)/\beta].
 \end{aligned}
\end{equation}
The first-best consumption vector $c=(1,1/3)$ gives
$z=(1,9)$. Thus $q_L=\beta(1+8P_{LH})=.996$ and
$q_H=\beta(1-8P_{HL}/9)=1-53/750$. Both prices satisfy
$250(1-q_i)=g_i$, as required by \eqref{eq:fbhole}. The first-best
face is $-250$. Its settlements are $-250q_i z_i$, giving the
two thresholds $-249$ and $-2091$ for inherited promises.

At a balanced budget $c_i^0(c_i^0+g_i)^2=2$. Substitution gives
$.69<c_L^0<.70$ and $0<c_H^0<.007$. These intervals imply
$K<.95$ and $\Delta>.55$ in \eqref{eq:patientfb}. Hence
$K/(K+\Delta)<.634<\beta$ and \eqref{eq:fbside} holds at every
history. The two-state test in Theorem~\ref{m:binarymain} then
determines which endpoint is selected on each side.
Online Appendix~\ref{m:thirdlevel} verifies the two roots.
The second gives a net wage close to $.03279$ and a face of
approximately $-7.259882$.

\end{document}